\documentclass[reprint,aps,prb,english,nolongbibliography,superscriptaddress]{revtex4-2}
\usepackage[colorlinks=true, urlcolor=blue, linkcolor=blue, citecolor=blue]{hyperref}

\usepackage[utf8]{inputenc}
\usepackage[american,]{babel}
\usepackage[T1]{fontenc}
\usepackage{graphicx,xcolor}
\usepackage{dcolumn}
\usepackage{bm}
\usepackage{dsfont}
\usepackage{bbold}
\usepackage{amsmath,amsthm,amssymb}
\usepackage{hyperref}
\usepackage{braket}
\usepackage{wrapfig}
\usepackage{mathtools}
\usepackage{float}
\usepackage{tabularx}
\usepackage{physics}
\usepackage{soul}

\usepackage{tikz, mathtools,mathrsfs}

\tikzset{
  bdot/.style={draw=black, thin, circle, fill=black, outer sep=0pt, inner sep=0pt, minimum width=0.8mm},
  wdot/.style={draw=black, thin, circle, fill=white, outer sep=0pt, inner sep=0pt, minimum width=0.8mm}}
\newcommand{\hexdots}{\path(1,1.73)node[bdot](A){}(2,0)node[wdot](B){}(1,-1.73)node[bdot](C){}(-1,-1.73)node[wdot](D){}(-2,0)node[bdot](E){}(-1,1.73)node[wdot](F){};}

\newcommand{\plaq}[1]{\tikz[red, baseline=-.5ex, scale=.08]{\hexdots \draw[line width=1.5pt]#1;}}

\newcommand{\plaqx}{\tikz[red, baseline=-.5ex, scale=.08]{
    \hexdots
    \draw[line width=1.5pt](A)--(B)(C)--(D)(E)--(F);
    }
}

\newcommand{\plaqndsw}{\tikz[red, baseline=-.5ex, scale=.08]{
    \hexdots
    \draw[line width=1.5pt][dotted](A)--(B)(B)--(C)(C)--(D)(E)--(F)(F)--(A);
    }
}

\newcommand{\plaqndn}{\tikz[red, baseline=-.5ex, scale=.08]{
    \hexdots
    \draw[line width=1.5pt][dotted](A)--(B)--(C)--(D)--(E)--(F);
    }
}

\newcommand{\plaqdn}{\tikz[red, baseline=-.5ex, scale=.08]{
    \hexdots
    \draw[line width=1.5pt][red](F)--(A);
    \draw[line width=1.5pt][dotted](A)--(B)--(C)--(D)--(E)--(F);
    }
}

\newcommand{\plaqdsw}{\tikz[red, baseline=-.5ex, scale=.08]{
    \hexdots
    \draw[line width=1.5pt][red](D)--(E);
    \draw[line width=1.5pt][dotted](A)--(B)(B)--(C)(C)--(D)(E)--(F)(F)--(A);
    }
}

\newcommand{\plaqdse}{\tikz[red, baseline=-.5ex, scale=.08]{
    \hexdots
    \draw[line width=1.5pt][red](B)--(C);
    \draw[line width=1.5pt][dotted](A)--(B)(B)--(C)(C)--(D)(D)--(E)(E)--(F)(F)--(A);
    }
}

\newcommand{\plaqndse}{\tikz[red, baseline=-.5ex, scale=.08]{
    \hexdots
    \draw[line width=1.5pt][dotted](A)--(B)(C)--(D)(D)--(E)(E)--(F)(F)--(A);
    }
}

\newcommand{\plaqy}{\tikz[red, baseline=-.5ex, scale=.08]{
    \hexdots
    \draw[line width=1.5pt](B)--(C)(D)--(E)(F)--(A);
    }
}

\newcommand{\eg}{\textit{e.g.}}

\newcommand{\PL}{{\rm PL}}

\begin{document}
\title{Interface dynamics in the three-dimensional quantum Ising model}

\author{Aldo Coraggio}
\email[Corresponding author: ]{acoraggi@sissa.it}
\affiliation{SISSA – International School for Advanced Studies, via Bonomea 265, 34136 Trieste, Italy}
\affiliation{INFN Sezione di Trieste – Via Valerio 2, 34127 Trieste, Italy}

\author{Andrea Gambassi}
\affiliation{SISSA – International School for Advanced Studies, via Bonomea 265, 34136 Trieste, Italy}
\affiliation{INFN Sezione di Trieste – Via Valerio 2, 34127 Trieste, Italy}

\author{Alessio Lerose}
\affiliation{Institute for Theoretical Physics, KU Leuven, Celestijnenlaan 200D, 3001 Leuven, Belgium}

\author{Antonello Scardicchio}
\affiliation{The Abdus Salam ICTP – Strada Costiera 11, 34151 Trieste, Italy}
\affiliation{INFN Sezione di Trieste – Via Valerio 2, 34127 Trieste, Italy}

\date{December 18, 2026}

\begin{abstract}
We study the real-time unitary dynamics of interfaces separating 
magnetically ordered domains in the three-dimensional (3D) quantum Ising model. In the 
limit of strong Ising coupling $J$,
the interface surface area is strictly conserved and 
the evolution of a corner-shaped initial configuration is confined to a Krylov subspace
whose basis states are
in one-to-one correspondence with 
3D Young diagrams. This  provides a natural combinatorial framework
and enables large-scale numerical simulations. 
In the
absence of a longitudinal field, we show that the interface moves ballistically, eroding a volume 
$N(t)\sim(gt)^3$ at long times $t$, where $g$ is the transverse field strength. On the other hand, in the presence of a longitudinal
field of strength $h$, interface dynamics are confined to 
a finite spatial region with volume fluctuations of  order 
$N_{\mathrm{conf}} \sim (g/h)^{3}$.  
Within these confined dynamics 
equilibration takes far longer than the characteristic inverse energy scale, suggesting an underlying ergodicity-breaking mechanism.
To elucidate this, we analyze the effective fixed-volume Hamiltonians $\hat{H}_{\mathrm{eff}}^{(n)}$ obtained from the $n$-th order  Schrieffer--Wolff transformation in $g/h$, and demonstrate that  
$\hat{H}_{\mathrm{eff}}^{(4)}$ 
exhibits \textit{strong} Hilbert-space fragmentation. 
Numerical simulations 
at finite $g$ and $h$ confirm  
thermalization 
over time scales
$T_{\mathrm{therm}} \sim  h^{5}/g^{6}$. 
These slow dynamics represent the 3D counterpart of the
localization phenomenon previously identified in one and two spatial dimensions.
\end{abstract}

\maketitle

\section{Introduction}

Crystal melting and the dynamics of interfaces have long been central themes in statistical physics~\cite{Dash1999, okounkov2003quantumcalabiyauclassicalcrystals, Cerf2001, Barabasi_Stanley_1995, HALPINHEALY1995215, Krug01041997, Spohn1993}, providing fundamental insights into nonequilibrium phenomena in classical statistical systems. 
At the macroscopic level, the evolution of interfaces governs processes ranging from solidification~\cite{Langer1980} and melting~\cite{Dash1999}, to crystal
growth~\cite{Burton1951} to thin-film deposition~\cite{Evans2006} and erosion~\cite{Cuerno1995}. 
Despite their apparent simplicity, growing interfaces exhibit rich collective behavior, including scaling laws, universality classes, and complex spatiotemporal fluctuations.
In 
\emph{classical} systems, crystal growth has been extensively studied using lattice models, continuum descriptions, and stochastic growth equations. Paradigmatic examples include the Ising model in its symmetry-broken phase~\cite{Bray_1994, Onuki2007}
and ballistic deposition~\cite{VOLD1959168, PhysRevA.34.5091}, as well as continuum approaches such as the Edwards–Wilkinson~\cite{EWoriginal} and Kardar–Parisi–Zhang equations~\cite{PhysRevLett.56.889, HALPINHEALY1995215, corwin2011kardarparisizhangequationuniversalityclass, Barabasi_Stanley_1995, Krug01041997}.
These models have led to a comprehensive classification of universality classes and have established deep connections with probability theory, random matrices, and integrable systems~\cite{okounkov2003quantumcalabiyauclassicalcrystals, Iqbal_2008,Cerf2001,kenyon2003dimersamoebae, baik1999distributionlengthlongestincreasing, Johansson_2000, PhysRevLett.84.4882}. 

{Quantum effects in interface dynamics were first studied at the boundary between solid and superfluid $^4$He, which supports weakly damped melting--freezing oscillations --- the so-called crystallization waves~\cite{Andreev1978EquilibriumSA,Keshishev1979,uwaha1986,Uwaha1987,Nozieres1987,Balibar2005}.}
{More recently, attention has turned to the coherent dynamics of interfaces in isolated quantum many-body systems, motivated by  quantum-simulation platforms based on ultracold atoms~\cite{ebadi2021quantum,semeghini2021probing,scholl_quantum_2021,leclerc2026one,bornet2026dirac,kiesenhofer2023controlling,guo2024site,haghshenas2026digital,sun2021realization,adler2024observation,karch2026dynamical}; Ref.~\cite{manovitz2025quantum}, in particular, observed coherent interface dynamics in a two-dimensional (2D) synthetic quantum antiferromagnet realized with neutral-atom arrays. The unitary evolution of these systems leads to qualitatively different behavior from that of classical stochastic growth models. So far, theoretical and experimental studies have primarily focused on  interface dynamics in quantum Ising-type magnets in two spatial dimensions~\cite{PhysRevLett.129.120601, PhysRevB.107.024306, PhysRevB.107.024201, 9bsk-x9rw, Pave2025, borla2026microscopicdynamicsfalsevacuum,lerose2024simulating,prakash2026interface}.}
One prominent example of novel emergent non-equilibrium behavior in this setting 
is the \textit{Stark many-body localization} of the effective geometric degrees of freedom describing the interface shape~\cite{PhysRevLett.129.120601, PhysRevB.107.024306}, leading to persistent memory of the initial configuration over parametrically long time scales, with strong consequences on the false-vacuum decay scenario~\cite{coleman} in the strong-coupling limit of quantum magnets and lattice gauge theories (i.e., far away from the continuum field-theory regime).

In this work, we investigate the real-time dynamics of an interface in the three-dimensional (3D) ferromagnetic quantum Ising model in a transverse and  longitudinal field. 
We begin by analyzing the evolution of an interface configuration with the shape of an infinite corner 
(forming the boundaries of an octant) in the limit of strong Ising coupling, where spin flips are only energetically allowed at local corners of the interface. Dynamics are constrained within a  Krylov subspace spanned by configurations that can be mapped to plane partitions, i.e., to 3D Young diagrams. 
This mapping enables a combinatorial description of the interface  configurations  corresponding to the dynamically accessible states, 
which enables efficient numerical simulations based on Krylov-subspace methods~\cite{Brenes_2019}.
We find evidence of ballistic interface motion in the absence of a longitudinal field, leading to unbounded erosion of the initial corner. By contrast, for finite longitudinal fields of either sign, the interface is spatially confined and the erosion saturates at a characteristic length scale set by energy conservation.
Both these behaviors starkly contrast with the corresponding classical stochastic dynamics, where the corner erosion follows a diffusive law in the absence of a longitudinal field, and stops or proceeds ballistically in the presence of a longitudinal field depending on its sign.

Spatial confinement alone, however, does not explain the key property of dynamics: even within the finite accessible region, observables relax 
anomalously slowly.
Using the restoration of mirror symmetry between two lattice axes as a diagnostic of thermalization, we find relaxation times that exceed by several orders of magnitude the naive second-order perturbative estimate $\sim h/g^{2}$.
We trace this
slowness to a hierarchy of destructive interference effects, which we
characterize by constructing the effective Hamiltonian at fixed flipped volume
through a Schrieffer--Wolff transformation~\cite{Bravyi_2011}.
Interface motion at fixed volume turns out to be completely absent at second order and to obey a strict local selection rule
at fourth order. 
{Through this rule, we show that the configuration space breaks up into an exponentially large number of small disconnected clusters, not identified by symmetries and conservation laws. This phenomenon is the hallmark of strong Hilbert-space fragmentation~\cite{Sala2020,Khemani2020,Moudgalya2022,Yoshinaga2022,Hart2022}.} 

Altogether, these results on interface dynamics in the strong Ising-coupling limit suggest an extremely slow evolution of the large true-vacuum bubbles expected to arise from false-vacuum decay in this parameter regime, in stark contrast with the rapid-expansion scenario expected to describe dynamics in the vicinity of the quantum critical point~\cite{coleman}, and in analogy to the corresponding 1D~\cite{lerose2020quasilocalized} and 2D~\cite{PhysRevLett.129.120601,PhysRevB.107.024306} phenomenology.

The remainder of the paper is organized as follows. 
In Sec.~\ref{sec:Model} we introduce the 3D quantum Ising model and discuss the strong-coupling limit in which the domain-wall area is conserved by the evolution, leading to  constrained interface dynamics. 
In Sec.~\ref{sec:Mapping} we describe the mapping between the Krylov subspace generated by the corner initial state and plane partitions, which provides a combinatorial representation of the accessible Hilbert space. 
In Sec.~\ref{sec:SymmetriesH} we discuss the symmetries of the Hamiltonian: the chiral symmetry inherited from the bipartite structure of the 3D Young lattice, which makes the dynamics insensitive to the sign of the longitudinal field, and the permutations of the three coordinate axes, whose restoration in the course of the dynamics is tied to the slow relaxation analyzed in Secs.~\ref{sec:CentralStateDyn} and~\ref{sec:SW}.
In Sec.~\ref{sec:dynamics} we present Krylov-subspace simulations of quantum dynamics, focusing on the ballistic erosion and the emergence of spatial confinement in the absence and presence of a longitudinal field, respectively, and proposing a scaling argument for the volume spanned by the time-evolving interface. 
In Sec.~\ref{sec:SW} we explain the origin of the slow dynamics via a Schrieffer-Wolff transformation. 
Finally, in Sec.~\ref{sec:conclusions} we present a summary of our results and discuss some directions for future research.

\section{The Model}
\label{sec:Model}

We study the 3D quantum Ising model subject to a transverse and a longitudinal magnetic field of strength $g>0$ and $h$, respectively. The Hamiltonian reads
\begin{equation}
\hat{H}_{\text{Ising}} = -J\sum_{\langle a,b \rangle} \hat\sigma^{z}_a \hat\sigma^{z}_b - h\sum_{a} \hat\sigma^{z}_a - g\sum_{a} \hat\sigma^{x}_a \, ,
\label{eq:Ham}
\end{equation}
where $\langle a,b \rangle$ denotes a restriction of the summation to nearest-neighbor pairs of sites of a 3D cubic lattice, while $\hat\sigma^{\mu}_a$, with $\mu\in\{x,y,z\}$ are Pauli matrices acting on the spin at site $a$. We assume ferromagnetic couplings with $J > 0$. 
At zero temperature and with $h = 0$, the system hosts a quantum phase transition from a pair of ferromagnetic ground states (or vacua) with $\langle\hat\sigma^{z}_a  \rangle = \pm m \neq 0$ --- which spontaneously break the $\mathbb{Z}_2$ symmetry of the model --- to a unique paramagnetic ground state with $\langle \hat\sigma^{z}_a  \rangle =0$, upon increasing $g$ beyond a critical 
value $g_c$~\cite{Vojta_2003,Sachdev2011}. 

This continuous transition belongs to the same universality class as the thermal phase transition of the classical Ising model in four spatial dimensions, characterized by mean-field critical exponents (with multiplicative logarithmic corrections)
~\cite{WegnerRiedel1973, Kenna_2006}.

Understanding  quantum dynamics in more than one spatial dimension is notoriously difficult,
due to the scarcity of analytical methods and the limitations of numerical simulations, which are typically restricted to small system sizes. 
Nonetheless, substantial progress can be achieved 
for certain instances of dynamics 
or in suitable limiting regimes of parameter space.
The regime of strong ferromagnetic interaction $J \gg g,|h|$, for example, exhibits rich, nontrivial  dynamics all the way down to zero temperature, due to the possible presence of 
spatially extended magnetic defects --- or interfaces --- separating domains occupied by distinct vacua. 
In 2D, these interfaces are actually lines: for $J\to\infty$ and for a broad class of initial conditions, their dynamics 
can be mapped onto an effective one-dimensional (1D) problem, permitting a rather in-depth analysis \cite{PhysRevLett.129.120601,PhysRevB.107.024306,prakash2026interface}. 
Here, we extend this line of inquiry to 3D, where the constrained dynamics gives rise to a substantially richer and more intricate structure.

In the strong-coupling limit $J\to\infty$ it is natural to study the problem in the basis 
$\{ \otimes_a \ket{s_a} \}$
of classical configurations with $s_a\in\{\uparrow,\downarrow\}$, i.e.,  
the eigenbasis of the $\hat\sigma_a^z$ operators with eigenvalues $\{+,-\}$. 
In fact, at the leading order in $J$, the Hamiltonian in Eq.~\eqref{eq:Ham} is classical, i.e., diagonal, and the excess energy of an excited  configuration is proportional to $2J A$, where $A$ is the total area of the domain walls separating regions of up and down spins in the considered configuration. 
Transitions  induced by a non-vanishing transverse field $g$ between states with different domain-wall area $A$ are energetically suppressed, and 
the domain-wall-area operator
\begin{equation}
\hat D_A = \sum_{\langle a,b\rangle} \frac{1 - \hat\sigma_a^z \hat\sigma_b^z}{2}
\end{equation}
is strictly conserved for $J\to\infty$. 
This conservation law divides the Hilbert space $\mathscr{H}$ into sectors $\mathscr{H}_A$ of fixed domain-wall area,
\begin{equation}
\mathscr{H} = \bigoplus_A \mathscr{H}_A \, ,
\label{eq_J_sectors}
\end{equation}
and the dynamics within each sector is obtained by projecting out the matrix elements of $H_{\rm Ising}$ in Eq.~\eqref{eq:Ham} acting between distinct sectors.
This means that only 
spin flips $\ket{\uparrow_a} \leftrightarrow \ket{\downarrow_a}$ that conserve the total domain-wall area $A$ are allowed. In  the cubic 3D lattice each spin has six neighbors, and thus a spin is allowed to flip only if exactly three of its neighbors are up and three are down. 
There are $\binom{6}{3} = 20$ such configurations out of the total $2^6 = 64$, leading to a constrained Hamiltonian analogous to the celebrated PXP model~\cite{PXP_PhysRevB.98.155134}.
%
%
%
%
%
\begin{figure}[t]
\centering
	\includegraphics [width=0.8\columnwidth]{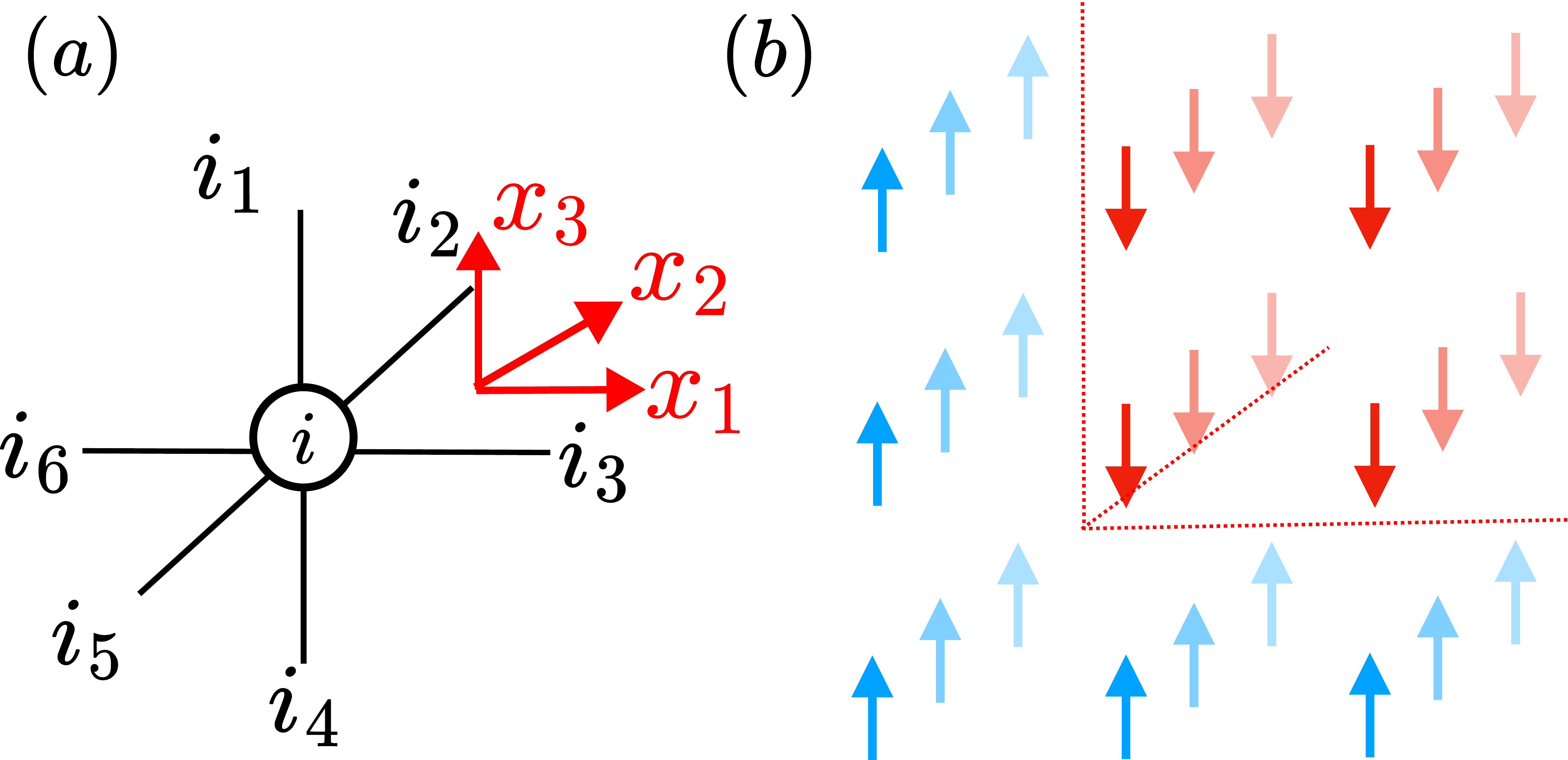}
\caption{(a) Labeling of the six neighbors of the site $i$ which intervene in the effective Hamiltonian $\hat H_{\text{PXP}}$ in Eq.~\eqref{eq:pxp_hamiltonian}. (b) Spin configuration associated with a corner-shaped interface.} 
\label{fig:neighbors_corner}
\end{figure}
%
%
%
%
%
%
%
Labeling the six neighbors of site $i$ as $i_1$ through $i_6$, as depicted in Fig.~\ref{fig:neighbors_corner}(a),
the effective Hamiltonian becomes:
\begin{equation}
\begin{aligned}
\hat H_{\text{PXP}} =&  \sum_A \hat P_A \hat H_{\rm Ising} \hat P_A \\ = &-g \sum_i \Big(
\hat P_{i_1}^\uparrow P_{i_2}^\uparrow \hat P_{i_3}^\uparrow \,\hat\sigma_i^x\, \hat P_{i_4}^\downarrow \hat P_{i_5}^\downarrow \hat P_{i_6}^\downarrow
 \\ & + \hat P_{i_1}^\uparrow \hat P_{i_2}^\uparrow \hat P_{i_3}^\downarrow \,\hat\sigma_i^x\, \hat P_{i_4}^\downarrow \hat P_{i_5}^\downarrow \hat P_{i_6}^\uparrow
+ \dots \Big)  - h \sum_i \hat\sigma_i^z\,,
\end{aligned}
\label{eq:pxp_hamiltonian}
\end{equation}
where $\hat P_A$ projects on $\mathscr{H}_A$ and
\begin{equation}
\hat P_i^\uparrow=\frac{1+\hat\sigma_i^z}{2} \quad\mbox{and}\quad P_i^\downarrow=\frac{1-\hat\sigma_i^z}{2}
\end{equation}
project onto spin-up and spin-down states at site $i$, respectively. The ellipsis in the first sum represents the remaining 18 possible spatial arrangements of three spins up and three spins down among the six nearest neighbors of site $i$. We note that, just like in the analogous 2D setting~\cite{Yoshinaga2022}, the domain-wall area sectors $\mathscr{H}_A$  further fragment in several dynamically disconnected Krylov sectors in the strict $J\to\infty$ limit --- the simplest example being given by the configurations consisting of $N$ isolated flipped spins, which form one-dimensional Krylov sectors within $\mathscr{H}_{A=6N}$.

In this work we will consider the Krylov sector containing the 
configuration with an infinite corner-shaped region with sides parallel to the lattice axes (i.e., an octant) of down spins embedded in an up-spin background, as shown in Fig.~\ref{fig:neighbors_corner}(b). 
This geometry is often used in classical studies of crystal melting~\cite{Bray_1994,Onuki2007,kenyon2003dimersamoebae, kenyon2007heightfluctuationshoneycombdimer, okounkov2003usesrandompartitions, okounkov2000infinitewedgerandompartitions, Cerf2001, Krapivsky2010,Krapivsky_2015, VershikKerov1985, PhysRevLett.108.016102}. 
For definiteness, we assume the octant to correspond to the region of positive $x_1$, $x_2$, and $x_3$ in the  Cartesian system depicted in Fig.~\ref{fig:neighbors_corner}(a), assuming that the origin of the Cartesian system coincides with the lattice site of the spin at the tip of the corner.  Taking into account the constraints, the only spin that is allowed to flip in this configuration under the effect of Eq.~\eqref{eq:pxp_hamiltonian} is the one at the vertex of the octant, which has three neighbors $\ket{\uparrow}$ (in the directions $i_4$, $i_5$, and $i_6$, see Fig.~\ref{fig:neighbors_corner}) and three neighbors $\ket{\downarrow}$ ($i_1$, $i_2$, and $i_3$). 
On flipping that spin, the three spins $\ket{\downarrow}$ which are nearest-neighbors of the flipped one now satisfy the constraint, having three neighbors $\ket{\uparrow}$  still in the directions $i_4$, $i_5$, and $i_6$ and three neighbors $\ket{\downarrow}$ in the remaining ones. Continuing this construction, one immediately realizes that 
only one out of the 20 terms in Eq.~\eqref{eq:pxp_hamiltonian} has a non-trivial action on the configurations that can be dynamically reached from the octant initial state, yielding the simplified Hamiltonian:
\begin{equation}
\hat H_{\text{corner}} = -g \sum_i \hat P_{i_4}^\uparrow \hat P_{i_5}^\uparrow \hat P_{i_6}^\uparrow \hat\sigma_i^x \hat P_{i_1}^\downarrow \hat P_{i_2}^\downarrow \hat P_{i_3}^\downarrow - h \sum_i \hat\sigma_i^z \,.
\label{eq:corner_hamiltonian}
\end{equation}
This simplification is analogous to the one occurring in 
2D~\cite{PhysRevB.107.024306}. 

The transverse-field operator moves the interface by flipping one allowed spin at a time
with amplitude $g$. The
longitudinal-field operator, on the other hand, is diagonal: a configuration with a number $N$ of 
flipped spins relative to the full octant configuration acquires a relative energy $-2hN$.  The dynamically accessible configurations are
therefore organized in ``layers'' labeled by $N=0,1,2,\dots$, 
separated by energy gaps $2h$. The transverse field operator connects certain pairs of states belonging to adjacent layers $N,N\pm1$. For $g \ll h$ this is a
degenerate perturbative problem with expansion parameter $g/2h$.

In the analogous 2D problem studied in Refs.~\cite{PhysRevLett.129.120601,PhysRevB.107.024306}, the mapping onto conventional (planar) Young diagrams naturally led to a description of the interface in terms of a 1D  fermionic chain with hopping amplitude $g$ subject to a linear potential of slope $h$ --- 
the prototypical model of Wannier-Stark localization, whereby the dynamics of each fermion is confined within a region of  $\ell$ sites with $\ell \sim |g/h|$. This 
phenomenon takes place for arbitrarily large ratio $g/h$, and  gives rise to a 
persistent memory in the corresponding interface dynamics, with  periodic revivals of the initial configuration,  with period $T_{\rm 1D} = \pi/h$.
This strict periodicity stems from 
the integrability of the effective free-fermion dynamics, whose single-particle spectrum forms an equally spaced ladder.
As expected, this special spectral structure does not survive in the 3D problem.
Although the interface motion remains spatially confined, it is no longer strictly periodic and does not exhibit exact revivals. Nevertheless, as we show below, for $g \ll h$ the 3D  problem still features a weaker form of ergodicity breaking.

\section{Mapping onto 3D Young Diagrams}
\label{sec:Mapping}
%
%
\begin{figure}[t]
\centering
	\includegraphics [width=0.95\columnwidth]{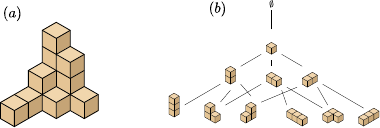}
\caption{(a) Graphical representation of a plane partition. (b) Schematic representation of the 3D Young lattice, in which each diagram in a given row is obtained from a diagram in the preceding row by adding a cube in one of all allowed ways; pairs of diagrams related by such an addition are connected by a link. The empty diagram is indicated by $\emptyset$.}
\label{fig:a_planepartition_example_b_3D_young_lattice}
\end{figure}
%
%
\begin{figure}[t]
\begin{center}
	\includegraphics [width=0.65\columnwidth]{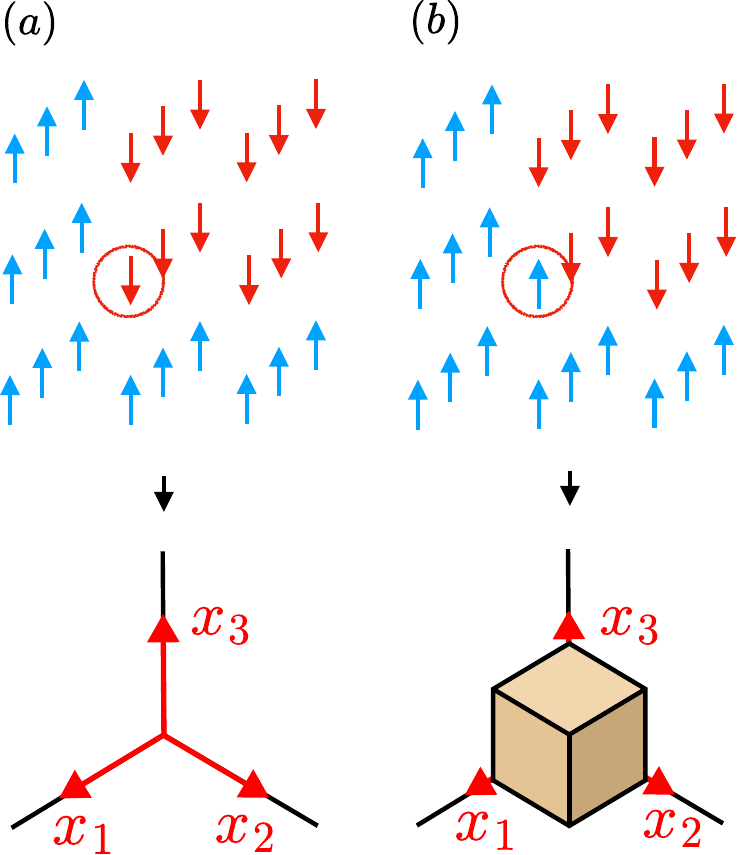}
\end{center}
\caption{(a) The initial state of the lattice, given by the pristine corner,  maps onto the empty diagram $\emptyset$, which corresponds to the plane partition of the number $0$. (b) The state in the Krylov subspace of the pristine corner, in which spin at the tip of the corner is flipped, maps onto the plane partition of the number $1$.}
\label{fig:corner_to_diagrams}
\end{figure}
%
We now describe the mapping between the interface configurations belonging to the Krylov sector containing  
the full octant configuration [Fig.~\ref{fig:a_planepartition_example_b_3D_young_lattice}(b)] and the plane partitions. 

A \emph{plane partition} of an integer $n$ is a 
matrix of non-negative integers $a_{ij}\in \mathbb{N}$ that is non-increasing along both rows and columns and whose entries sum to  $n$, i.e.,
\begin{equation}
\label{eq_plane_partitions}
a_{i+1,j} \leq a_{ij}, \quad a_{i,j+1} \leq a_{ij}, \quad \mbox{with}\quad \sum_{i,j} a_{ij} = n.
\end{equation}
Graphically, plane partitions can be represented as 3D stacks of unit cubes in the positive octant, with a stack of height $a_{ij}$ above each lattice site $(i,j)$, with $i$ and $j$ positive integers. The resulting solids are known as 3D Young diagrams, and the stack heights are non-increasing as one moves away from the corner along either direction of the base plane. An example of 3D Young diagram is provided in Fig.~\ref{fig:a_planepartition_example_b_3D_young_lattice}(a). 
Each such diagram can  be interpreted as a spin configuration, 
by identifying the cubes in the stack with the flipped spins relative to the full octant configuration.
The constraints in Eq.~\eqref{eq_plane_partitions}, which characterize plane partitions, can be seen to correspond exactly to the area-preservation construction for the considered Krylov sector.
The full octant configuration corresponds to the empty corner [indicated by $\emptyset$ in Fig.~\ref{fig:a_planepartition_example_b_3D_young_lattice}(b)], with no flipped spins, as shown in Fig.~\ref{fig:corner_to_diagrams}(a). 
Each allowed spin flip corresponds to adding ($\ket{\downarrow} \mapsto \ket{\uparrow}$) or removing ($\ket{\uparrow} \mapsto \ket{\downarrow}$) a cube from the 3D diagram, preserving the interface area. 
For instance, panel (b) of Fig.~\ref{fig:corner_to_diagrams} shows the spin configuration and corresponding 3D Young diagram obtained by flipping the only allowed spin in the full octant configuration shown in panel (a), namely the spin at the tip of the corner, highlighted by a circle in both panels.

The 3D Young diagrams (equivalently, the plane partitions) can be organized in  layers  with $N=0,1,2,3,\dots$ boxes, as illustrated in Fig.~\ref{fig:a_planepartition_example_b_3D_young_lattice}(b), where $N$ corresponds to the number of flipped spins from the full octant (or flipped volume) in the equivalent 3D spin configuration. The configurations within each layer are obtained by adding a box to those in the previous layer in all possible  ways allowed by the constraints. 
The number of configurations with $N$ flipped spins is thus equal to the number $\PL(N)$ of plane partitions of an integer $N$. This sequence  has the following generating function, first derived by MacMahon~\cite{Stanley_Fomin_1999},
\begin{equation}
G_{\PL}(x) = \sum_{N=0}^{\infty} \PL(N) x^N = \prod_{k=1}^{\infty} \frac{1}{(1 - x^k)^k}.
\label{eq:generating_func_pp}
\end{equation}
Asymptotically for large $N$, the number of plane partitions grows as a stretched exponential with a power of $N$ smaller than one, i.e.,
\begin{equation}
\begin{split}
\PL(N) \sim\; &  \frac{\zeta(3)^{7/36}}{\sqrt{12\pi}} \left(\frac{N}{2}\right)^{-25/36} \\
& \times \exp\left[3 \zeta(3)^{1/3} \left(\frac{N}{2}\right)^{2/3} + \zeta'(-1)\right],
\end{split} 
\label{eq:asymptotic_number_planepartitions}
\end{equation}
where $\zeta$ is the Riemann zeta function. 
In order to simulate the dynamics of the 
interface, we can thus leverage the correspondence between spin configurations in the considered Krylov sector and plane partitions.  Since the number $\PL(N)$ of plane partitions grows as in Eq.~\eqref{eq:asymptotic_number_planepartitions}, i.e., sub-exponentially upon increasing $N$, 
this correspondence offers a natural and computationally convenient way to arrange and truncate the constrained Hilbert space.

The Hamiltonian in Eq.~\eqref{eq:corner_hamiltonian} defines the 
links in the graph of allowed configurations, i.e., the possible transitions. 
By analogy with the standard 2D nomenclature (see, e.g., Ref.~\cite{PhysRevB.107.024201}), we will refer to the graph shown in Fig.~\ref{fig:a_planepartition_example_b_3D_young_lattice}(b) as the \textit{3D Young lattice}.
We can thus reinterpret the interface dynamics as a quantum walk on the 3D Young lattice, with kinetic operator $\hat T$, in the presence of a potential $\hat V$ growing linearly with the distance from the origin. 
Accordingly, Eq.~\eqref{eq:corner_hamiltonian} can be equivalently written as
\begin{equation}
  \hat  H_{\text{corner}} = \hat T + \hat V,
  \label{eq:HcornTV}
\end{equation}
with
\begin{equation}
\label{eq_TVdecomposition}
    \hat T = -g \sum_{\langle D, D' \rangle} \ket{D}\bra{D'} , \qquad
    \hat V = -2h \sum_{D} N_D \ket{D}\bra{D},
\end{equation}
where $\ket{D}$ represents a diagram in the Young lattice; the sum $\langle D, D' \rangle$ runs over pairs of diagrams differing by a single  cube, i.e.,  pairs of configurations differing by a single spin flip, connected by a link in Fig.~\ref{fig:a_planepartition_example_b_3D_young_lattice}(b);
$N_D$ is the number  of cubes (i.e., of flipped spins) in the diagram $\ket{D}$. 
The unitary evolution of an initial interface configuration represented by $\ket{D}$ is mapped onto a wave function 
\begin{equation}
\ket{\psi_D(t)} = {\rm e}^{-i \hat  H_{\rm corner}t}\ket{D}
\label{eq:psi-D}
\end{equation}
on the 3D Young lattice; accordingly, $|\langle D^\prime |\psi_D(t)\rangle|^2$ is the probability that, on imaging the spin lattice at time $t$, the  interface is found to have the shape described by the 3D Young diagram $\ket{D^\prime}$.

The dimension of the Hilbert space explored by this dynamics 
increases sub-exponentially with the maximum number $N_{\rm max}$ of allowed flipped spins. In practice, we push our numerical simulation of the dynamics 
up to $N_{\rm max} = 30$, corresponding to a Hilbert space dimension of 16,555,324. 
\section{Symmetries of the Hamiltonian}
\label{sec:SymmetriesH}

In this Section we discuss the symmetries of the Hamiltonian~\eqref{eq:HcornTV} and their implications for the spectral and dynamical properties observed in the 
simulations.
The 3D Young lattice 
is bipartite, as each link in $\hat T$ connects two  diagrams with different parity, defined by the operator
\begin{equation}
    \hat\Gamma \ket{D} = (-1)^{N_D} \ket{D}\,,
    \label{eq:chiraloperator}
\end{equation}
cf. Fig.~\ref{fig:a_planepartition_example_b_3D_young_lattice}(b).
This bipartite structure implies the existence of a chiral symmetry, as the kinetic term anticommutes with $\hat\Gamma$,
\begin{equation}
    \{ \hat \Gamma, \hat T \} = 0 .
\end{equation}
Consequently, if $\ket{E}$ is an eigenstate of $\hat T$ with eigenvalue $E$, then $\hat\Gamma \ket{E}$ is an eigenstate with eigenvalue $-E$. 
This implies that, in the absence of the longitudinal field ($\hat V=0$),
the energy spectrum of $\hat  H_{\text{corner}} =\hat T$ is reflection-symmetric about zero. This symmetry is explicitly broken by  the potential term $\hat V$.
The energy spectrum is analyzed in more details in Appendix~\ref{app:spectrum}.

Another class of symmetries arises from automorphisms of the plane-partition graph, namely bijections of the vertices of the Young lattice 
that preserve the adjacency relation between the various vertices. 
The most immediate example is the one obtained by permutation of the three coordinate axes,
\begin{equation}
(x_1,x_2,x_3) \mapsto (x_{\sigma(1)},x_{\sigma(2)},x_{\sigma(3)}), 
\quad\mbox{with}\quad \sigma \in S_3 ,
\end{equation}
where $S_3$ is the permutation group of three elements.
In fact, this transformation leaves the  3D Young lattice invariant. Since such permutations preserve the number of cubes in each plane partition, this symmetry commutes with the complete Hamiltonian $\hat H_{\text{corner}}$ in Eq.~\eqref{eq:HcornTV}. 
To probe the possible emergence of long-time memory in the dynamics, we introduce the imbalance operator 
\begin{equation}
    \hat I_{\mathbf{x}} = \frac{\hat\sigma^z_{(x_1,x_2,x_3)}
                              - \hat\sigma^z_{(x_2,x_1,x_3)}}{2} ,
    \label{eq:Imbalance}
\end{equation}
which takes the values $0$ or $\pm1$ on states in the computational basis. 
This operator compares the value of the spin at lattice position  
$\mathbf{x} = (x_1,x_2,x_3)$ with that in the position 
$\mathbf{x}_R = (x_2,x_1,x_3)$ which is obtained by reflecting $\mathbf{x}$ about the vertical plane running along the diagonal of the $(x_1,x_2)$-plane. 
This operator is odd  under the exchange of the axes $x_1$ and $x_2$: $(x_1,x_2,x_3)\to (x_2,x_1,x_3)$.

We can use symmetry considerations to prove that the aspects of the dynamics 
investigated in  Sec.~\ref{sec:dynamics} below 
are insensitive to the sign of the
longitudinal field $h$. 
To this aim, it is convenient to make the longitudinal-field dependence of
$\hat H_{\mathrm{corner}}(h)$ and $\hat V(h)$ explicit. 
Since the parity operator $\hat\Gamma$ anticommutes
with $\hat T$ and commutes with $\hat V(h) = -\hat V(-h)$, we have
\begin{equation}
    \hat\Gamma\, \hat H_{\mathrm{corner}}(h)\, \hat\Gamma
    = -\hat T + \hat V(h) = -\hat H_{\mathrm{corner}}(-h);
\label{eq:h_minus_h}
\end{equation}
this implies that the spectrum of $\hat H_{\mathrm{corner}}(-h)$ 
is obtained by reflecting that of $\hat H_{\mathrm{corner}}(h)$ about zero. 
Consider now the evolution with $\hat H_{\mathrm{corner}}(h)$ of an initial
configuration $\ket{D}$, 
resulting in the state $\ket{\psi_D(t,h)}$.
Using Eqs.~\eqref{eq:h_minus_h} and~\eqref{eq:chiraloperator}, the evolution of the same initial state under $\hat H_{\mathrm{corner}}(-h)$ is given by
\begin{equation}
    \ket{\psi_D(t,-h)} = \hat\Gamma\, e^{i\hat H_{\mathrm{corner}}(h)t}\,
    \hat\Gamma \ket{D} = (-1)^{N_D}\, \hat\Gamma \ket{\psi_D(-t,h)} .
    \label{eq:evol-sym}
\end{equation}
Moreover, $\hat H_{\mathrm{corner}}$ is real in the diagram basis, so that the
backward evolution is the complex conjugate of the forward one, i.e.,
$\ket{\psi_D(-t,h)} = \ket{\psi_D(t,h)}^*$, with the complex conjugation acting
on the components in the diagram basis. Accordingly, Eq.~\eqref{eq:evol-sym} can be written as 
\begin{equation}
    \ket{\psi_D(t,-h)} = (-1)^{N_D}\, \hat\Gamma \ket{\psi_D(t,h)}^*,
\end{equation}
i.e., inverting the sign of the field results in a complex conjugation of the probability amplitude
$\bra{D'}\ket{\psi_D(t,h)}$ to find the interface in the configuration described by $\ket{D'}$, multiplied 
by $(-1)^{N_D+N_{D'}}$. The
probability $|\bra{D'}\ket{\psi_D(t,h)}\lvert^2$ and, in particular, the return probability
$P(t) = |\bra{D}\ket{\psi_D(t,h)}|^2$, are 
therefore invariant under $h\to-h$; the same conclusion holds for the expectation value of any diagonal
observable in the diagram basis, such as the flipped volume $\hat N$,
the imbalance $\hat I_{\mathbf x}$, and the surface $\hat S$ introduced further below in
Sec.~\ref{sec:dynamics}. For this reason, we will  
assume $h\geq 0$ henceforth. ~\footnote{More generally, an observable which is
real in the diagram basis has the same expectation value for $\pm h$ if it
commutes with $\hat\Gamma$, and opposite ones if it anticommutes with it, as
the kinetic energy $\hat T$.}

It is instructive to compare these results with the classical counterpart of the problem, in which the same corner flips occur stochastically, \eg, with Glauber rates~\cite{Glauber1963, Spohn1993}. In this case, the behavior depends crucially on the sign of $h$. 
For $h=0$ the walk on the classical 3D Young lattice 
is unbiased and the corner is eroded diffusively, as
established for the 2D quadrant in Ref.~\cite{Krapivsky_2015}.
If the field $h$ favors the growth of the flipped region, the bath absorbs the energy
$2|h|$ released by each flip, and the corner is eroded
ballistically, with a typical
linear size growing $\propto t$ towards a deterministic limiting shape, as found
in 2D in Ref.~\cite{Rost1981} for the totally asymmetric case,  and numerically in 3D in Ref.~\cite{PhysRevLett.108.016102}, where an analytic form of the shape is also conjectured (see, however, Ref.~\cite{Singh_2012}).
If the field $h$ opposes the growth, instead, the dynamics relaxes to equilibrium with the Boltzmann
distribution $\propto e^{-2\beta|h|N_D}$ on plane partitions, localized at a finite distance from the origin. 
The partition function of the statistical problem is then given by the generating
function in Eq.~\eqref{eq:generating_func_pp} evaluated at $x = e^{-2\beta|h|}$, which converges. The 
average eroded volume is 
$\langle N\rangle = \sum_{k\ge1} k^2 x^k/(1-x^k) \simeq \zeta(3)/[4(\beta|h|)^3]$ for $\beta|h|\ll1$,
and the interface acquires a
deterministic limiting shape of linear size
$\propto (\beta|h|)^{-1}$~\cite{Cerf2001, okounkov2003correlationfunctionschurprocess,
okounkov2003quantumcalabiyauclassicalcrystals}, which can be computed exactly in the limit  $\beta|h|\ll1$.
%
%
%
%
%
This scaling can be understood by a simple free-energy argument. According to
Eq.~\eqref{eq:asymptotic_number_planepartitions}, the number $\Omega(N)$ of diagrams with
volume $N$ grows as $\exp(aN^{2/3})$, with $a = 3\,\zeta(3)^{1/3}/2^{2/3}$. 
Accordingly, the entropy $\Sigma \propto \ln \Omega$ of the interface turns out to be 
proportional to its exposed surface
$S\sim N^{2/3}$. 
Minimizing the free energy $2|h|N - \beta^{-1} a N^{2/3}$ with respect
to $N$ gives $N \simeq (a/3)^3 1/(\beta|h|)^3 = \zeta(3)/[4(\beta|h|)^3]$, which
reproduces the exact result above, including its prefactor. The eroded volume
is thus set by the balance between the energy cost $\propto |h| S^{3/2}$ of
the flipped spins and the entropy $\propto S$ of the interface.
In Sec.~\ref{subsec:scaling} we will present an analogous scaling argument for
the \textit{quantum} dynamics, with the kinetic energy playing the role of the entropy
and the transverse field $g$ that of the temperature.

For later convenience, we further note that the classical and quantum dynamics differ also in how diagrams with
the same volume are connected. In fact, consider two diagrams which differ only by the
displacement of a single cube. They can be connected either by first adding
the cube at its final position and then removing it from its initial one, or
by performing the two moves in the opposite order. In the classical dynamics
both sequences occur with positive probabilities, which add up. In the
quantum dynamics, instead, the two corresponding amplitudes turn out to have opposite
signs (as the intermediate diagram lies above the initial volume in one case
and below it in the other) and they cancel each other. As discussed in
Sec.~\ref{sec:SW}, this cancellation plays a key role for the slow quantum
dynamics, which has no classical counterpart.

\section{Dynamics}
\label{sec:dynamics}
%

\begin{figure*}[t]
\centering
\begin{tabular}{ccc}
 \includegraphics[width=0.33\textwidth]{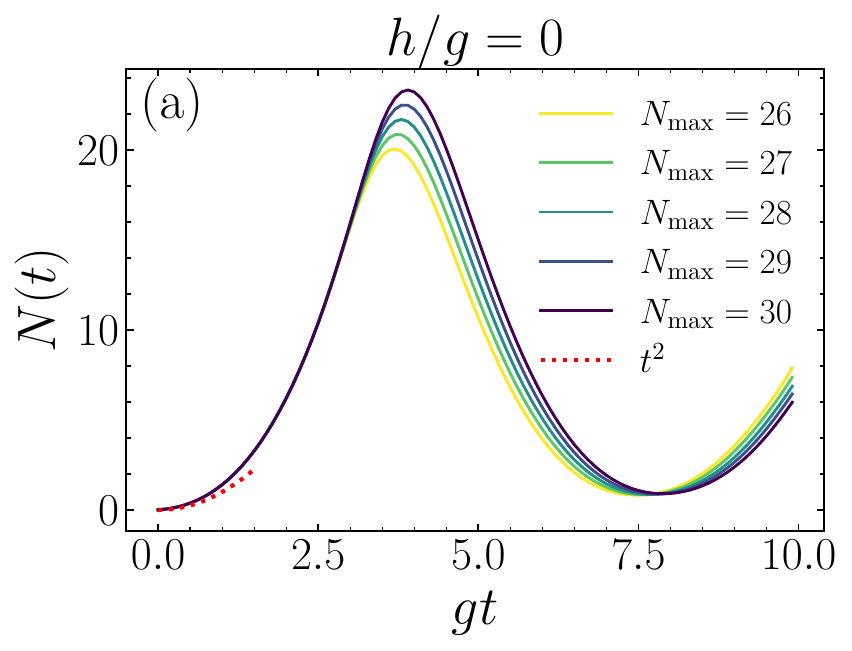} 
  &
  \includegraphics[width=0.33\textwidth]{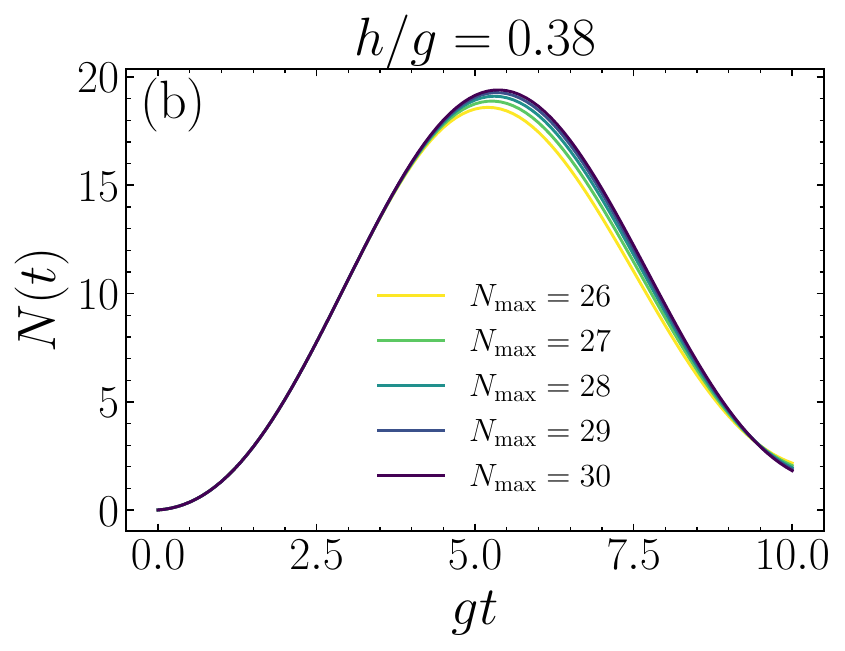}
 &
  \includegraphics[width=0.33\textwidth]{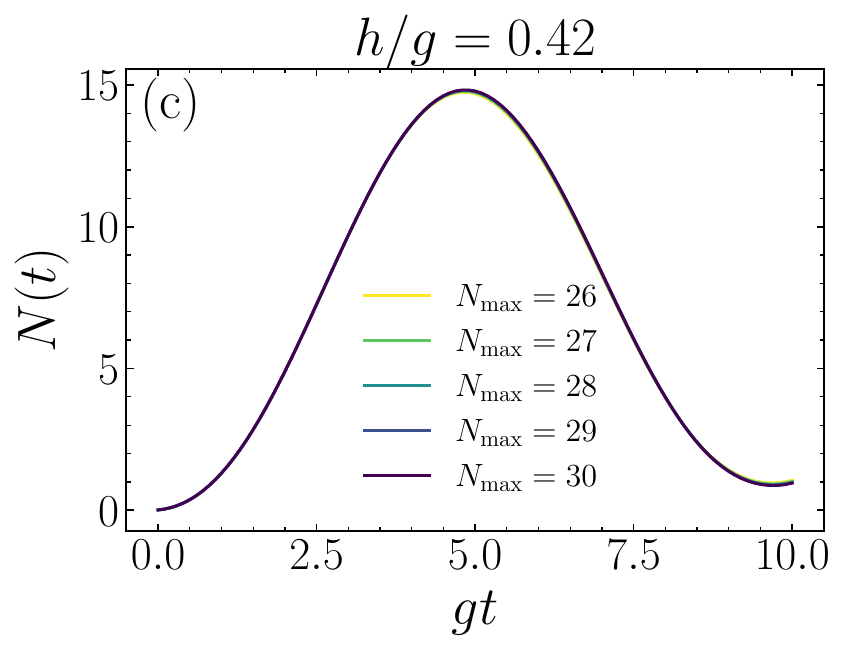}
\end{tabular}
\caption{Evolution of the average number $N(t)$ of flipped spins, starting from the empty corner for (a) $h/g=0$, (b) $h/g=0.38$, and (c) $h/g=0.42$. In panel (a) we observe that $N(t)$ depends significantly on the number $N_{\max}$ of allowed spin flips. Panel (b) shows an intermediate case in which only the curves corresponding to $N_{\text{max}}=29$ and $N_{\text{max}}=30$ overlap and therefore correspond to the thermodynamic limit. In panel (c), instead, the curves of $N(t)$ for various values of $N_{\max}$ ranging from $26$ to $30$ are indistinguishable within the time frame explored numerically.}
\label{fig:dynamicscornerh0h0.42krylov}
\end{figure*}
%
%
%
%
\begin{figure*}[t]
\centering
\begin{tabular}{cc}
  \includegraphics[width=0.45\textwidth]{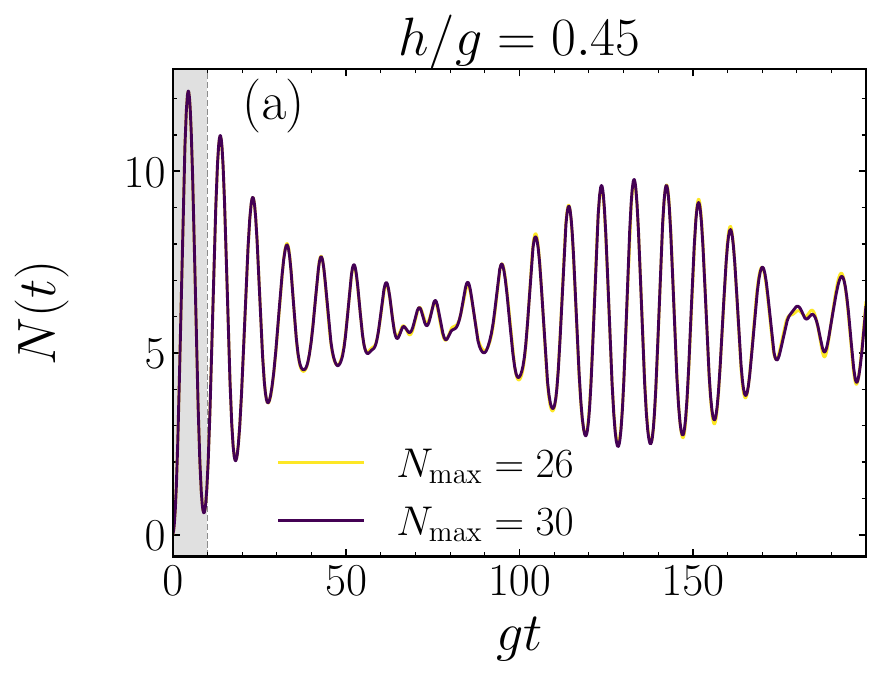}
&  \includegraphics[width=0.45\textwidth]{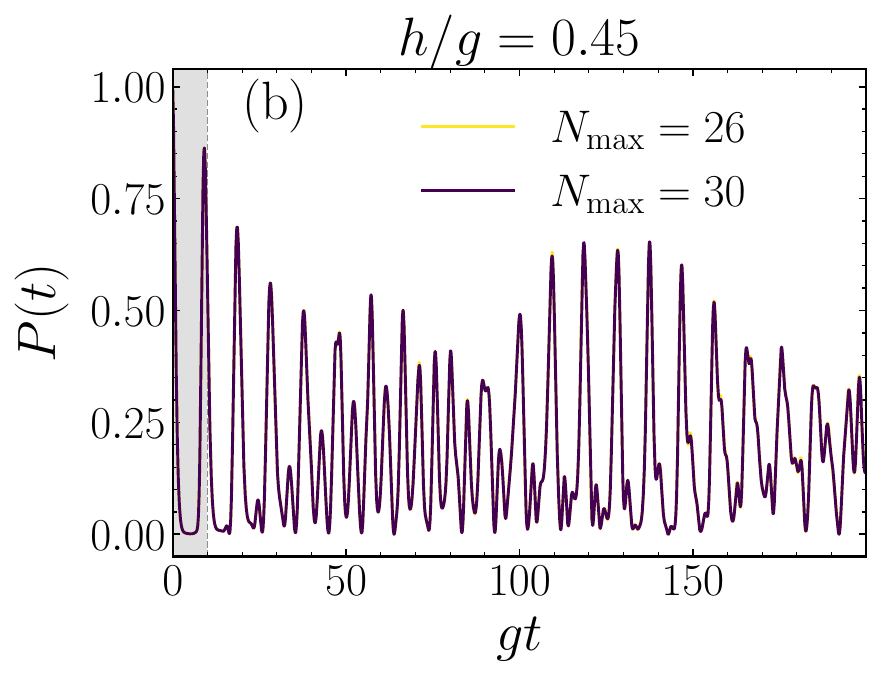}
\end{tabular}
\caption{
Long-time dynamics of (a) the average number $N(t)$ of flipped spins and (b) the return probability $P(t)$ for $h/g=0.45$. The data show convergence with respect to the Hilbert-space truncation cutoff, as all the curves with  $N_{\max}$ ranging between $26$ and $30$ are practically indistinguishable. Accordingly, these curves can be considered as representative of the dynamics of an unbounded corner-shaped interface in the thermodynamic limit.  
The shaded gray area marks the time window shown in Fig.~\ref{fig:dynamicscornerh0h0.42krylov}}
\label{fig:longtimescorner}
\end{figure*}
%
%
%
%
%
As the Hamiltonian projected onto the considered Krylov sector is encoded in a sparse matrix on the 3D Young lattice through Eqs.~\eqref{eq:HcornTV} and \eqref{eq_TVdecomposition},  time evolution can be efficiently computed via Krylov-subspace methods~\cite{Brenes_2019}. 
As initial state $\ket{\psi(0)}$ we initially consider the empty diagram, corresponding to the full-octant interface configuration in the original spin model. 
Numerical computation of dynamics requires introducing a truncation of Hilbert space. Within our mapping, it is natural to consider a cutoff $N_{\max}$ on the  maximum volume of the Young diagrams, i.e., on the maximum number of flipped spins. 
A Krylov subspace of dimesion $N_{\rm max}+1$ turns out to be sufficient to accurately compute dynamics.

We investigate  the evolution of the average number $N(t)$ of flipped spins (or average flipped volume), defined by
\begin{equation}
N(t)  = \bra{\psi(t)} \hat{N} \ket{\psi(t)},
\label{eq:defN}
\end{equation}
and the return probability $P(t)$,
\begin{equation}
P(t) = |\bra{\psi(0)} \ket{\psi(t)}|^2.
\label{eq:def_return_prob}
\end{equation}
The operator $\hat N$ in Eq.~\eqref{eq:defN} is diagonal in the basis $\{ \ket{D}\}$, with
\begin{equation}
\hat N \ket{D}=N_D \ket{D}.
\end{equation}
These observables provide information on the (de)localization 
of the interface. 
The flipped volume $N(t)$, in particular,  tracks the erosion of the octant through the displacement of its interface, encoded in the wave function $\ket{\psi(t)}=\sum_D \psi_D(t) |D\rangle$ on the 3D Young lattice.

\subsection{Confined dynamics}
\label{sec:Dynamics_avgfilppedspins}
We begin by numerically computing $N(t)$ for various values of the longitudinal field $h$, systematically comparing the results obtained for different
 cutoff values $N_{\max}$. Representative results are reported in
Fig.~\ref{fig:dynamicscornerh0h0.42krylov}.
%
\begin{figure*}[t]
\centering
\begin{tabular}{cc}
  \includegraphics[width=0.5\textwidth]{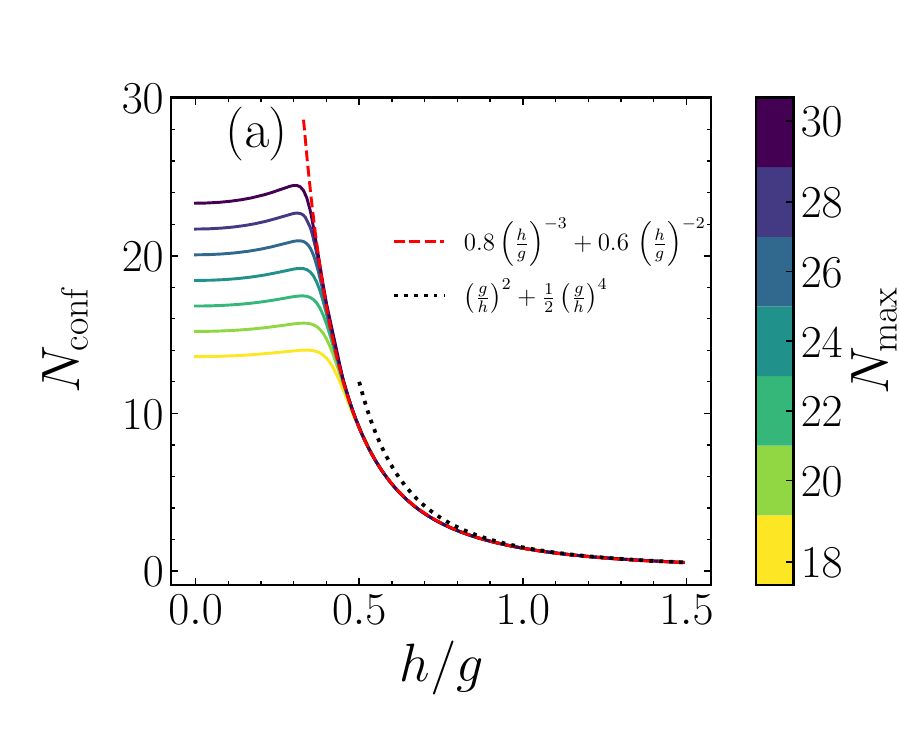}
&  \includegraphics[width=0.5\textwidth]{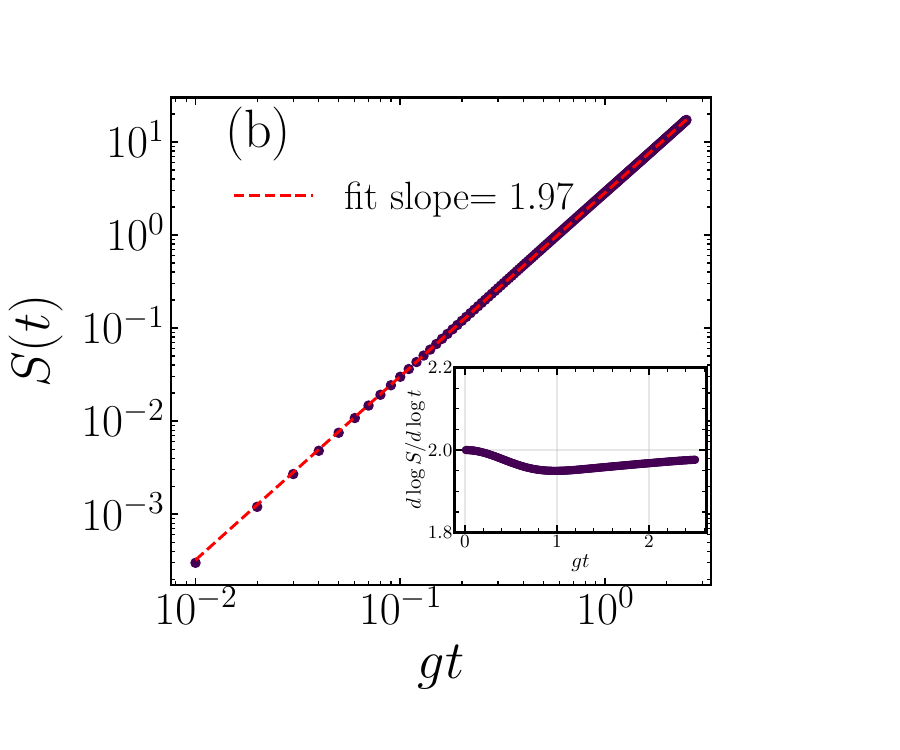}
\end{tabular}
\caption{
(a) Maximum average diagram volume $N_{\rm conf}$ reached by $N(t)$ as a function of $h/g$ and for various system sizes $N_{\max}$ (the value of which is indicated by the colorcode). The red dashed line corresponds to a fit based on the predicted scaling law, with a subleading correction term (see the main text for discussion). The black dashed line, instead, corresponds to the prediction for the same quantity which follows from the perturbation theory corresponding to $h/g \gg 1$. 
(b) Time evolution of the average surface area $S(t)$ shown in  doubly-logarithmic scale, for $h=0$,  $g=1$, and $N_{max}=30$. Fitting this data for $S(t)$ with a power-law dependence on $t$ yields the value 1.97 for the exponent, with the fit indicated by the dashed line.
The inset shows the running scaling exponent $\alpha(t)={\rm d} \log S(t)/{\rm d}\log t$, which starts at 2 at short times, exhibits a slight deviation at intermediate times, and approaches 2 again at long times. %
}
\label{fig:lnpeakvsh_rsurfacetimev}
\end{figure*}
%
%

For $h=0$, the
system evolves under purely kinetic constraints. 
The dynamics thus map to a free quantum walk on the 3D Young lattice, starting from the empy diagram. 
These dynamics can be viewed as the direct quantum-mechanical analog of the classical models of crystal melting, where the stochastic --- rather than coherent --- walk on the 3D Young lattice leads to a well-defined expanding asymptotic shape~\cite{Bray_1994, Onuki2007, Cerf2001, kenyon2003dimersamoebae,
PhysRevLett.108.016102}. For quantum dynamics,
Fig.~\ref{fig:dynamicscornerh0h0.42krylov}(a) shows that the average flipped volume
$N(t)$ grows
until the wave function $\ket{\psi(t)}$ spreads onto the states corresponding to the cutoff $N_{\max}$, 
which prevent its further growth and actually cause its reduction. 
The
short-time growth of $N(t)$ is quadratic (as indicated by the red dashed lines in the figure), 
due to the vanishing of the linear term
$\propto\bra{\psi(0)}[\hat H_{\rm corner},\hat N]\ket{\psi(0)} = 0$, see
Eqs.~\eqref{eq:defN} and \eqref{eq:HcornTV}. 
The maximum value  $N_{\rm conf}$ 
attained by $N(t)$ 
increases with $N_{\rm max}$: this hints at the fact that
the erosion of the corner in the exact evolution (without cutoff, i.e., $N_{\rm max}=\infty$) would proceed indefinitely, as the effective quantum walk 
travels away from the origin and explores ever-farther layers of the Young lattice in 
Fig.~\ref{fig:a_planepartition_example_b_3D_young_lattice}(b). 
Accordingly, the decrease observed in $N(t)$ after the initial increase and its subsequent revivals represent an artifact of the truncation, which causes a ``bounce'' as the wave function hits the boundary of the truncated graph. 

For $h>0$,  the classical energy 
$E = \bra{D} \hat H_{\rm corner}\ket{D} = -2hN_D$, increases linearly (in modulus) with the flipped volume $N_D$, obstructing the exploration of the deeper layers of the 3D Young lattice, as they become increasingly off-resonant. 
Correspondingly, we observe a finite-time ``bounce'' of the flipped volume $N(t)$, which becomes increasingly insensitive to  the cutoff $N_{\rm max}$ as the field strength $h$ increases. 
This is shown, for 
example, in panels (b) and (c) of 
Fig.~\ref{fig:dynamicscornerh0h0.42krylov}, which correspond to $h = 0.38$ and $h = 0.42$, respectively: the curves of $N(t)$ obtained with different values of $N_{\rm max}$ collapse in panel (b) for
$N_{\max} \ge 29$, while in panel (c) they do so already for 
$N_{\max} \ge 26$ and they are almost indistinguishable for all the explored times. 
Within our computer memory restrictions, $h = 0.42$ is the smallest value of the field for which we can observe a collapse of the various curves. 
Thus, for finite longitudinal fields, the interface is found to remain confined in an $h$-dependent but finite vicinity of its initial configuration.

This conclusion is further supported by the behavior of the system observed at longer times, reported in
Fig.~\ref{fig:longtimescorner} for $h=0.45$. Also in this case, both $N(t)$ and the return
probability $P(t)$ turn out to be independent of the cutoff value $N_{\max}$, while  
displaying persistent
oscillations and revivals with no sign of equilibration. 
The return probability $P(t)$ in Fig.~\ref{fig:longtimescorner}(b)
provides the most striking demonstration of this apparent lack of equilibration. 
In fact, in ergodic dynamics $P(t)$ decays, at long times, to
 small values of the order of the inverse Hilbert space dimension. Here, instead, $P(t)$ turns out to be cutoff-independent --- signaling that the effective Hilbert subspace explored by the dynamics remains finite-dimensional, and smaller than that allowed by the simulation --- and it keeps returning to high values of order $0.7$,
with no appreciable decay over the explored
time window.

The  confinement of the interface within a finite volume 
can be quantified via the maximum value $N_{\rm conf}$ attained by $N(t)$. 
The behavior of $N_{\rm conf}$  as a function of $h/g$ for various values of the cutoff $N_{\rm max}$ is  illustrated in Fig.~\ref{fig:lnpeakvsh_rsurfacetimev}(a).
In particular, as anticipated above, the value attained by $N_{\rm conf}$ at small values of $h$ grows with $N_{\rm max}$, while it becomes insensitive to $N_{\rm max}$ at larger values of $h$. This suggests the existence of a well-defined limiting dependency of $N_{\rm conf}$ on $h$ in the exact (untruncated) dynamics, given by the dashed curve in Fig.~\ref{fig:lnpeakvsh_rsurfacetimev}(a). This limiting curve  is well fitted by a functional form that diverges as $\sim h^{-3}$ for $h\to 0$, as reported in the legend.
To the extent that we can  check numerically, this generic confinement is always accompanied by a suppression of equilibration, signaled by the recurrent finite values that $P(t)$ takes.
For large values of $h$, 
the occurrence of confinement can be confirmed
through an alternative truncation of the Hilbert space which retains all
the plane partitions contained in a box of linear size $L$ 
\footnote{In fact, whenever the interface reaches the finite size in our simulation, the precise choice of Hilbert space truncation may influences the qualitative long-time dynamics. For example, for $h=0$,  the late-time behavior is  characterized by persistent size-dependent oscillations with a cutoff on the volume of the accessible, while a relaxation towards an asymptotic value is observed when considering diagrams within a box.
}, as shown in
Appendix~\ref{app:spectrum}. %

In Sec.~\ref{subsec:scaling} below we present a scaling argument for determining the characteristic confinement volume of the interface, in fairly good agreement with numerical results. The origin of the slowness of the confined dynamics is, instead, a separate
question. In Sec.~\ref{sec:CentralStateDyn} we shall show that the observed suppression of equilibration is a general phenomenon for arbitrary initial configurations. Then in Sec.~\ref{sec:SW} we will demonstrate that processes leading to a restoration of ergodicity only generally appear at unusually high (more precisely, sixth) order in the perturbation theory in the ratio $g/h$.

\subsection{Scaling laws}
\label{subsec:scaling}
The confinement phenomenon observed in the previous subsection can be understood via the following dimensional argument, which allows us to determine the scaling behavior of maximum flipped volume $N_{\rm conf}$. 

From Eq.~\eqref{eq:asymptotic_number_planepartitions} we see that the number of plane partitions of an integer $N$ grows $ \propto N^{-25/36}\exp(a N^{2/3})$ as $N$ increases, where $a$ is a positive constant. This is, equivalently, the number of 3D Young diagrams with volume $N$. 
The typical ``exposed surface'' $S(N)$ of such diagrams is expected  to follow the usual scaling relationship between the volume $N$ and surface $S$ of a solid in 3D, i.e., 
to scale as 
\begin{equation}
S(N) \sim N^{2/3}.
\label{eq:SNscal}
\end{equation}
Expressing the counting of diagrams in terms of  $S$ by replacing $N\sim S^{3/2}$, the number of distinct diagrams with a surface $S$ is thus expected to grow as 
\begin{equation}
\propto S^{-25/24} \exp(a' S),
\end{equation}
where $a'$ is a positive constant. Disregarding the sub-leading algebraic correction, this exponential scaling of the number of configurations suggests that the number of effective degrees of freedom involved in the dynamics of the interface is proportional to the exposed surface $S$, 
as if the interface could be described in terms of $M = S / \sigma$ effective fermionic degrees of freedom or two-level systems, with $\sigma = \mathcal{O}(1)$. This correspondence can be made more explicit by mapping the 3D Young diagrams onto dimer coverings of the 2D honeycomb lattice~\cite{kenyon2003dimersamoebae} or hardcore-boson configurations~\cite{Dijkgraaf_2009, Spohn_2006}. For convenience, we recall one of these approaches in Appendix~\ref{app:mapping}, where we also discuss the Hamiltonian mapping.

With reference to the decomposition of $\hat H_{\rm corner}$ in Eq.~\eqref{eq_TVdecomposition},
the  average $T_{\rm conf}$ of the kinetic energy $\hat T$ that the interface can acquire during its dynamics when reaching the state with maximal volume $N_\mathrm{conf}$,  is therefore expected to scale proportionally to the effective number $M$ of fermions associated with its wave function, i.e.,
\begin{equation}
T_{\mathrm{conf}} \propto g M \propto g S,
\label{eq:Tscal}
\end{equation}
where $g$ is the hopping amplitude. 
In contrast, the average $V$ of the potential energy $\hat V$ of a configuration, associated with the longitudinal magnetic field $h$,  scales with the volume $\propto S^{3/2}$ of the associated 3D Young diagram. Accordingly, the average potential energy associated to the same state scales as
\begin{equation}
V_\text{conf} \propto h S^{3/2}.
\label{eq:Vscal}
\end{equation}
For the initial configuration with the empty corner one has $T(0)=V(0)=0$. 
At later times, the interface growth changes the average potential energy by an amount $V(t)$, 
which must compensated by a corresponding change in the average kinetic energy $T(t)$ by total energy conservation. 
As the two contributions scale differently with the surface $S$ of the diagram, according to Eqs.~\eqref{eq:Tscal} and \eqref{eq:Vscal}, an indefinite growth of $S$ is incompatible with energy conservation. 
The threshold up to which energetic balance can occur can be estimated from the condition $T_{\mathrm{conf}} \sim V_{\mathrm{conf}}$, which yields
\begin{equation}
S_{\mathrm{conf}} \sim \left(g/h\right)^2 \, ,
\end{equation}
or, alternatively,
\begin{equation}
N_{\mathrm{conf}} \sim S_{\mathrm{conf}}^{3/2} \sim \left(g/h\right)^3.
\label{eq_predictedscaling}
\end{equation}
In Fig.~\ref{fig:lnpeakvsh_rsurfacetimev}(a) we compare this prediction with numerical data. In the parameter range where $N_{\rm conf}$ is independent of the cutoff $N_{\max}$, the behavior of $N_{\rm conf}$ is well described by a functional form consisting of the predicted non-perturbative scaling~\eqref{eq_predictedscaling} proportional to $(g/h)^{3}$ for $h\to0$, plus a subleading correction 
proportional to $(g/h)^{2}$. 
We emphasize that the functional form we extract from Fig.~\ref{fig:lnpeakvsh_rsurfacetimev}(a) is the leading asymptotics of an expansion for $h\to0$; the standard Rayleigh-Schr\"{o}dinger perturbative expansion for $h\to\infty$, which we report in Appendix~\ref{app:RS}, yields $N_{\rm conf} = (g/h)^2+(1/2)(g/h)^4+ \mathcal{O}((g/h)^{6})$ [see Eq.~\eqref{eq:app_Nconf_RS}], giving, in particular, a different coefficient for $(g/h)^{2}$. This  indicates that our numerical data indeed capture the small-$h$ asymptotics, in agreement with the scaling law derived in Eq.~\eqref{eq_predictedscaling}.
We note that, due to numerical limitations, we are unable to access  values of $h$  small enough to make the 
sub-leading correction 
quantitatively negligible.

The growth of the exposed surface $S$
of the diagram, observed for $h=0$, occurs only when the cube is added at the \emph{boundary} $\partial S$ of $S$, 
i.e., where the surface meets the coordinate planes. In fact, a cube added away from $\partial S$ covers three previously exposed faces and exposes three new ones, so that $S$ is unchanged and the surface is merely displaced locally by one lattice spacing. A cube added at $\partial S$, instead, increases $S$ by the number of coordinate planes it touches. 
Consequently, the rate of change of $S$ is expected to be proportional to the extension of the boundary of the surface. On dimensional grounds, the latter is given by  $S^{(d-2)/(d-1)}$ in $d$ spatial dimensions and therefore 
\begin{equation}
\frac{{\rm d} S}{{\rm d}t} \sim S^{(d-2)/(d-1)}.
\end{equation}
Solving this equation, one finds 
\begin{equation}
S\propto t^{d-1}.
\label{eq:S-t-h0}
\end{equation}
In 2D, i.e., for $d=2$, this correctly predicts the ballistic motion of fermions found in the exact solution of interface dynamics in Ref.~\cite{PhysRevLett.129.120601}. In 3D ($d=3$), instead, this equation predicts $S\propto t^2$. 
This is confirmed numerically in Fig.~\ref{fig:lnpeakvsh_rsurfacetimev}(b) with fairly good accuracy. 
In the numerical analysis the surface $S$ of a diagram is defined as the number of faces of its cubes which touch neither another cube nor one of the three coordinate planes bounding the octant, e.g., $S=3$ for a single cube. Equivalently, $S$ is the sum of the areas of the projections of the diagram onto the three coordinate planes. Note that $S$ should not be confused with the area of the domain wall, which is conserved by the dynamics.
A global linear fit of  $S$ 
as a function of $t$ in a doubly-logarithmic scale gives $S(t) \sim t^\alpha$ with $\alpha \simeq 1.97$, indicated by the dashed line in the plot. In the inset of the figure we also show the running exponent $\alpha(t)$, given by the logarithmic derivative of $S(t)$. 
This running exponent equals 2 at short times, since the linear term in the Taylor expansion in $t$ is vanishing.
This can be seen by defining the surface operator $\hat S$:
\begin{equation}
    \hat{S}\ket{D}=S_D\ket{D},
\end{equation}
which renders the surface $S_D$ of the diagram $\ket{D}$.
In fact, it is easy to show that $\bra{\psi(0)}[\hat H_{\rm corner}, \hat S]\ket{\psi(0)} = 0$.
As time progresses, $\alpha(t)$ departs from this value and eventually approaches it again at long times. 

The long-time growth of $S(t)$ for $h=0$ predicted by Eq.~\eqref{eq:S-t-h0} can be used to infer the corresponding growth of $N(t)$: From Eq.~\eqref{eq:SNscal}, one readily finds
\begin{equation}
N(t) \sim [S(t)]^{3/2} \sim t^3.
\end{equation}
This suggests that the initial algebraic increase of $N(t)$ as $t^2$ observed in Sec.~\ref{sec:Dynamics_avgfilppedspins} 
should cross over towards a behavior $\propto t^3$ at longer times. 

In summary, the scaling behaviors discussed above suggest that, for $h=0$, the corner erosion (which is never-ending for an infinite-corner configuration) is characterized by a linear scale $\ell_e(t)$ that grows linearly in time $\ell_e(t) \sim t$, i.e., a ballistic spreading dynamics underlying the behavior of $S(t)\sim \ell^2_e(t)$ and $N(t)\sim \ell^3_e(t)$.

\begin{figure}
\centering
	\includegraphics [width=0.25\columnwidth]{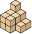}
\caption{
3D Young diagram corresponding to a configuration obtained by flipping 15 spins starting from the empty corner. The expectation value of $\hat H_{\rm corner}$ on this state does not lie near the edge of the spectrum of the truncated Hamiltonian, for any value of $h$. The expectation value of the operator 
$\hat I_{2,1,2}$ (see Eq.~\eqref{eq:Imbalance}) on this state is $1$.
}
\label{fig:istate_14798}
\end{figure}

\begin{figure*}[t]
\centering
\begin{tabular}{cc}
  \includegraphics[width=0.5\textwidth]{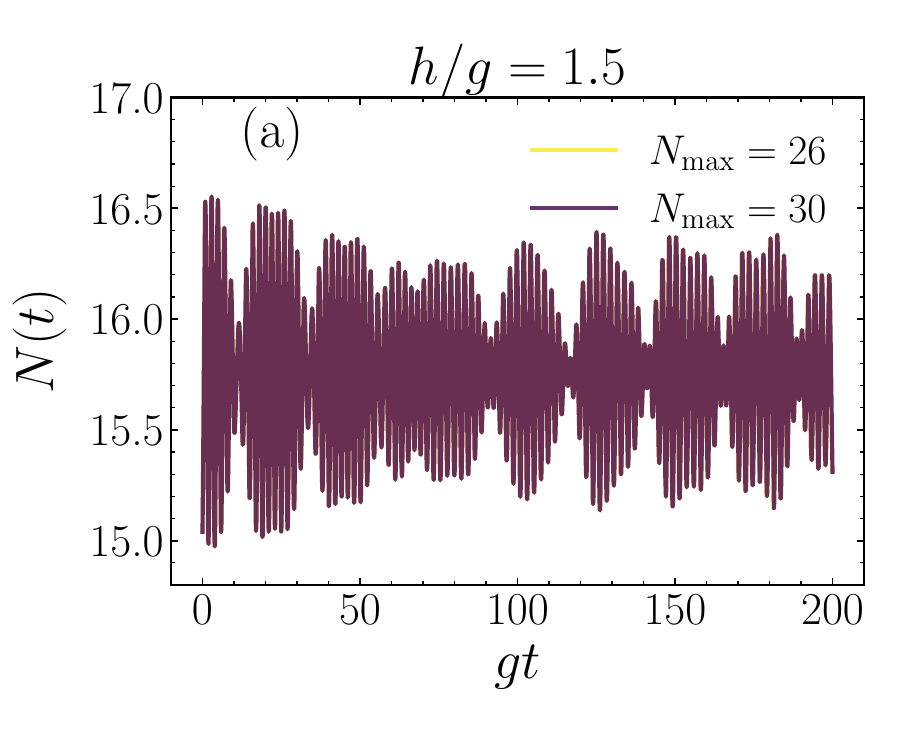}
&  \includegraphics[width=0.5\textwidth]{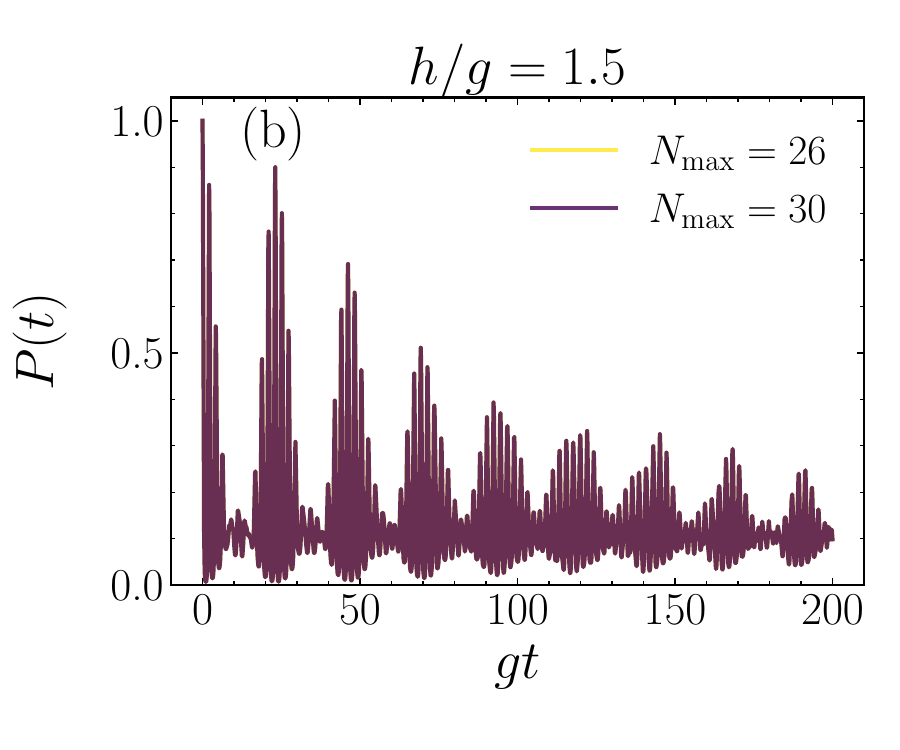}
\end{tabular}
\caption{
Long-time dynamics of (a) the average number $N(t)$ of flipped spins and (b) the return probability $P(t)$, starting from the initial state represented in Fig.~\ref{fig:istate_14798}, for $N_{\max} = 26$ and $30$, and $h/g=1.5$. 
The indistinguishability of the curves obtained for different values of $N_{\max}$ indicates that convergence to the $N_{\max}\to\infty$ limit has been reached, at least over the time range considered here. 
}
\label{fig:NPt_istate14978}
\end{figure*}

\begin{figure*}[tb]
\centering
\begin{tabular}{cc}
  \includegraphics[width=0.5\textwidth]{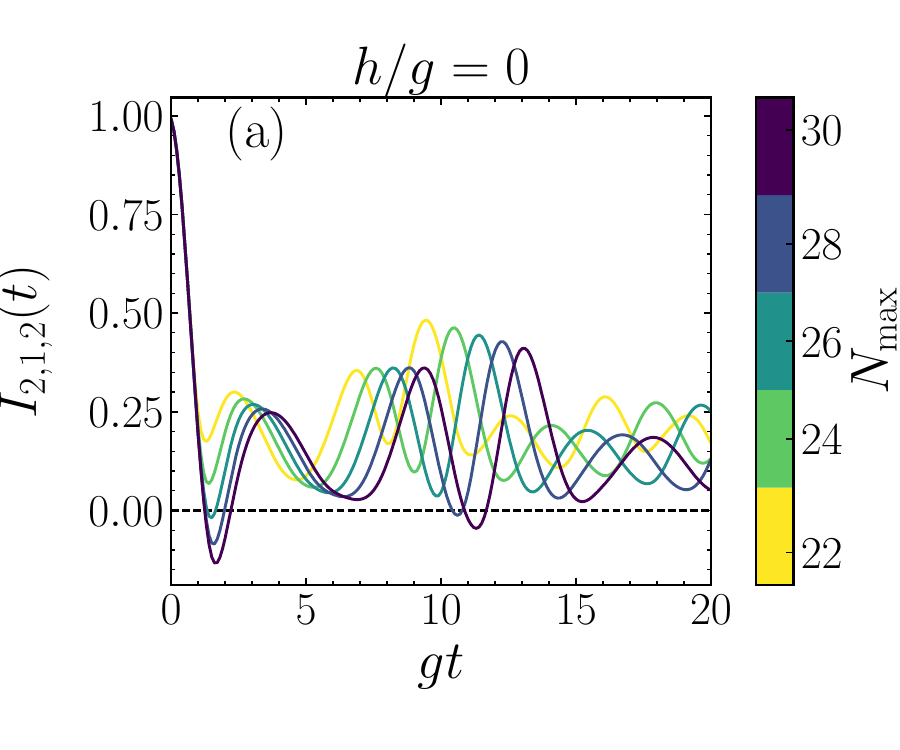}
&  \includegraphics[width=0.5\textwidth]{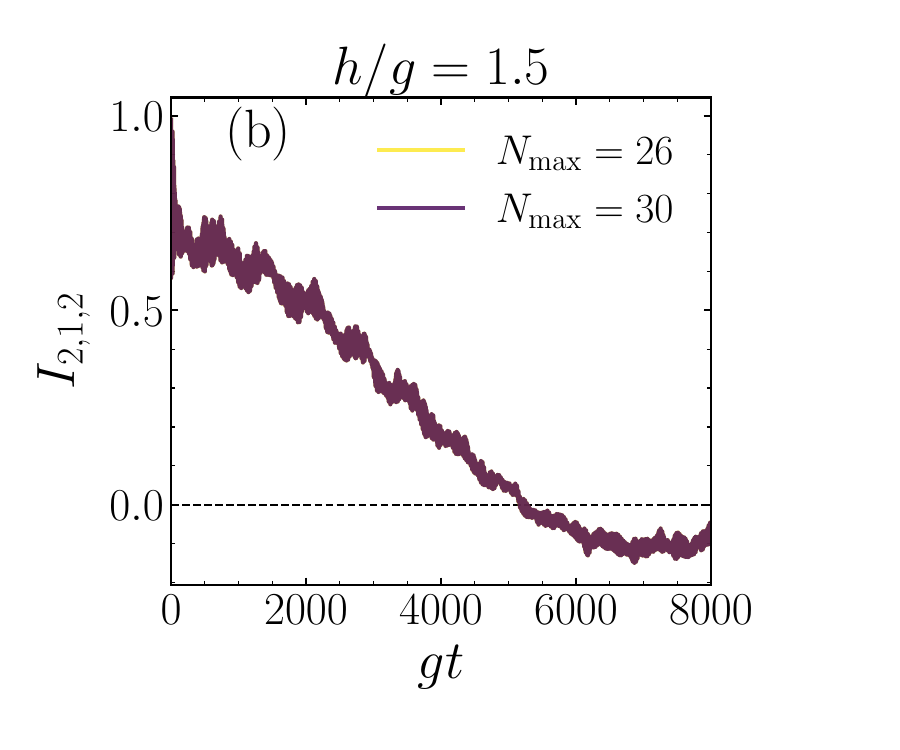}
\end{tabular}
\caption{
Long-time dynamics of the observable $I_{2,1,2}(t)$ (see Eq.~\eqref{eq:Imbalance}) for the initial state in Fig.~\ref{fig:istate_14798}, for (a) $h/g=0$ and (b) $h/g=1.5$, with truncation cutoffs ranging from $N_{\max}=22$ to $30$ as indicated in the legend. In both cases $I_{2,1,2}(t)$ approaches zero at long times, but over very different time scales.
}
\label{fig9}
\end{figure*}

\subsection{Dynamics from generic corner-like configurations}
\label{sec:CentralStateDyn}

In the previous subsections we considered the corner-shaped interface configuration, i.e., the octant, as initial state. 
In the presence of a longitudinal field $h > 0$, this configuration lies close to an edge of the considered Krylov-subspace energy spectrum.~\footnote{Lower or upper edge, depending on the sign of $h$; the discussion applies equally well to both cases.} Anomalous relaxation properties may thus be expected based on the low local density of states.

Crucially, however, the scaling argument we presented in Sec.~\ref{subsec:scaling} does \textit{not} rely on the specific choice of the initial state. Here, we test its robustness by considering  alternative initial configurations with high excitation energy and high local density of states,  
such as the configuration shown in Fig.~\ref{fig:istate_14798}.

We find that the qualitative features of the dynamics observed for the corner-shaped initial state carry over to this more general initial state. In particular, persistent oscillations are observed  in both the average number $N(t)$ of flipped spins (with $N(0)=15$) and in the return probability $P(t)$, as shown in panels (a) and (b) of Fig.~\ref{fig:NPt_istate14978}, for $h=1.5$, respectively.
For this value of the field, the interface
evolving from the empty corner is strongly confined: the fit in
Fig.~\ref{fig:lnpeakvsh_rsurfacetimev}(a) gives
$N_{\rm conf}\simeq 0.5$. Starting from the configuration in
Fig.~\ref{fig:istate_14798}, $N(t)$ oscillates between $15$ and about
$16.5$. The resulting volume fluctuations, of about $1.5$ cubes, are thus of the
same order as $N_{\rm conf}$, although somewhat larger. This is expected,
since the amplitude of these fluctuations is controlled by the number of
local corners of the interface at which a spin can flip: while the empty
corner has a single one, the initial configuration considered here has
several ones. As discussed in Sec.~\ref{sec:SW}, the volume shift is determined
by the excess of sites at which a cube can be added over those at which a
cube can be removed. Accordingly, the interface remains confined to a few
layers of the 3D Young lattice around its initial volume.

These observations raise questions about ergodicity of the dynamics and the validity of the 
eigenstate thermalization hypothesis (ETH). 
We probe thermalization by computing the expectation value of the observable $\hat I_\mathbf{x}$, introduced in Sec.~\ref{sec:SymmetriesH} [see Eq.~\eqref{eq:Imbalance}].
The initial configuration shown in Fig.~\ref{fig:istate_14798}, in particular, has $I_\mathbf x=+ 1$ for $\mathbf x=(2,1,2)$. 
If the symmetry is dynamically restored (as it is expected in case of thermalization),
the expectation value 
\begin{equation} 
I_{\mathbf{x}}(t) = \bra{\psi(t)}\hat I_{\mathbf{x}}\ket{\psi(t)}
\end{equation} 
must approach zero for all $\mathbf x$.
The numerical determination of $I_{\mathbf{x}}(t)$ shown in Fig.~\ref{fig9} actually reveals a more subtle behavior. For $h=0$, the
imbalance $I_{2,1,2}(t)$ in panel (a) decays rapidly towards zero on a short time scale $gt$ of order one, as expected for a growing interface dynamics;
however, no bona fide relaxation time can be
extracted from this curve, due to  
 finite-cutoff effects. The case $h \neq 0$ shown in panel
(b), is characterized by a qualitatively different behavior: the imbalance also decays, witnessing the eventual
restoration of the symmetry, but it does so on a time scale that exceeds by several orders
of magnitude the period of the oscillations of $N(t)$ and $P(t)$, and which is
much longer than the naive perturbative estimate $\sim h/g^2$ of spin-flip dynamics at fixed volume [see Appendix~\ref{app:RS_naive}]. Here the truncation plays no role: the curves obtained for
$N_{\max}=26$ and $30$ coincide, and the flipped volume remains finite
throughout, as shown in Fig.~\ref{fig:NPt_istate14978}(a).

The dynamics at long times does not appear to strictly violate ergodicity: in fact, no
exact conservation law or dynamical constraint prevents the system from reaching the configurations
related to the initial one by a symmetry of the Hamiltonian. This is expected to lead to a restoration of the symmetry while the interface stays confined to the narrow shell of 3D Young lattice layers selected by the longitudinal field. Accordingly, the symmetry restoration and
the dynamical confinement coexist, which points to the occurrence of slow relaxation \emph{within} the effectively finite Hilbert space accessed by dynamics. 
In the next section we
will account for the observed slow relaxation by means
of a Schrieffer--Wolff transformation.

\section{Origin of the slow dynamics}
\label{sec:SW}

The relaxation observed in Sec.~\ref{sec:CentralStateDyn} is far slower than
naively expected. 
A process that leaves and returns to the layer of configurations with
volume $N$ is necessarily of at least second order in the hopping $g$, with a probability amplitude 
$\pm \sim g^{2}/2h$, where $2h$ is the energy gap to the virtual intermediate state in an adjacent layer $N\pm 1$. Thus, naively, the imbalance $I_{\mathbf{x}}(t)$ in Eq.~\eqref{eq:Imbalance} is expected to relax over 
time scales $\sim h/g^{2}$, as discussed in Appendix~\ref{app:RS_naive}
which are of order unity for the field values we consider. We show here
that the discrepancy originates from a hierarchy of destructive interference effects,
which we characterize by constructing the effective Hamiltonian acting within a
layer through a Schrieffer-Wolff transformation~\cite{Bravyi_2011}. 

\subsection{Effective Hamiltonian}
The
derivation of the effective Hamiltonian is reported in Appendix~\ref{app:SW_derivation}. 
For $g \ll h$ 
the effective intra-layer dynamics are 
generated by
\begin{equation}
\hat H_{\rm eff} = \frac{g^{2}}{2h}\sum_{D}\big[a(D)-r(D)\big]\ket{D}\bra{D}
 + \frac{g^{4}}{16h^{3}}\,\hat K + O\!\left(\frac{g^{6}}{h^{5}}\right) ,
\label{eq:Heff_shell}
\end{equation}
where $a(D)$ and $r(D)$ denote, respectively, the number of cubes that can be
added to and removed from $D$ such that the result is still a 3D Young diagram
(i.e., a plane partition), and $\hat K$ is an integer
matrix depending only on the structure of the 3D Young lattice.
To discuss the matrix elements of Eq.~\eqref{eq:Heff_shell}, it is convenient
to regard a diagram as the set of cubes it contains, and define the following operations. Given two diagrams $D$ and
$D'$ we denote by $U$ their union $U \equiv D \cup D'$, i.e., the configuration made of the cubes belonging to
either of them and by $C$ their common part $C\equiv D \cap D'$, which is made of the cubes belonging simultaneously to both. Moroever, 
we denote by $D\cup \{x\}$ the diagram obtained by adding to $D$ a cube at position
$x$. Note that both $U$ and $C$ are 3D Young diagrams: if the height of
the stacks does not increase upon moving away from the corner in neither $D$ nor $D'$, the same holds for the configurations obtained by taking, column by column, the larger (in $U$)
or the smaller (in $C$) of the corresponding heights in $D$ and $D'$.

This elementary fact is what makes the
second-order term of Eq.~\eqref{eq:Heff_shell} diagonal.
Indeed, consider two equal-volume diagrams $D$ and $D'$ differing by
the displacement of a single cube, from the position $x$ 
to the position 
$x'$ ($\neq x$),
so that $U$ 
contains cubes at both positions $x$ and $x'$ while $C$ 
contains none of the two. 
At the second order, two virtual
processes connect $D = C \cup\{x\}$ and $D' = C\cup\{x'\}$: in the first process  the cube at $x'$ 
is first added to $D$ and then the one at
$x$ 
is removed, going through the higher-volume configuration $D\cup\{x'\} = U$ and thus carrying the energy
denominator $+2h$ deriving from the second-order perturbation theory (see App.~\ref{app:diag-2nd}). 
In the second process, instead, the removal of the cube at $x$ 
precedes the addition of that at $x'$, 
going through the lower-volume configuration $D/\{x\} = C$  and thus carrying the energy
denominator $-2h$. These two processes always come into pairs, because the two
intermediate configurations $U$ and $C$ exist for any $D$ and $D'$, and the amplitudes of their contributions in perturbation theory are always equal and opposite, cacelling each other. 
Diagrams differing by more than one cube displacement are only (potentially) connected at higher order. 

The net effect of the  perturbation  at the second order is thus the introduction of an additional potential energy within each fixed-volume layer, taking a few integer values in units of
$g^{2}/2h$. Let us denoted by $N_B$ the number of cubes in the layer. Assuming $N_B = 15$, for instance, $a-r$ ranges from $1$ to $5$. It is
interesting to note a difference with the 2D case: the condition
$a(D)-r(D)=\text{const}$ defines a differential poset~\cite{Stanley1988}, and the
2D Young lattice satisfies it with $a(D)-r(D)=1$, so that in 2D this term is a constant within each layer. In practice, this derives from the combinatorial fact that the number of ways to add a box  to a 2D Young diagram exceeds the number of ways to remove one by exactly $1$. This is not the case in 3D. 

Non-trivial quantum dynamics may thus appear only at the fourth order in perturbation theory. The effective fourth-order Hamiltonian obeys a strict
local rule, derived in Appendix~\ref{app:SW_rule}. 
Diagrams $D$ and $D'$ which differ by two positions of two cubes (i.e., $D = C\cup \{x,y\}$ and $D' = C\cup \{x',y'\}$ with distinct $x$, $y$, $x'$, and $y'$) are actually 
never connected, although four-step perturbative paths joining them do exist: similarly to the second-order analysis, their
contributions cancel out exactly (see App.~\ref{app:move-2-cubes}). 

\begin{figure*}[tb]
\centering
\begin{tabular}{cc}
  \includegraphics[width=0.3\textwidth]{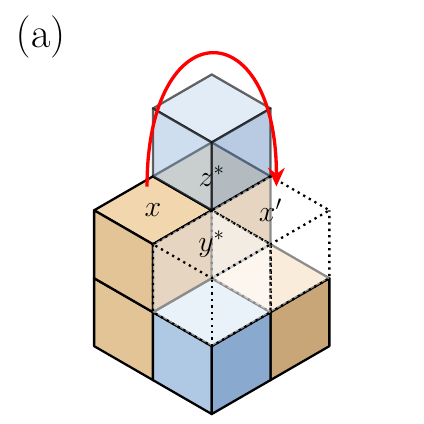}
&  \includegraphics[width=0.5\textwidth]{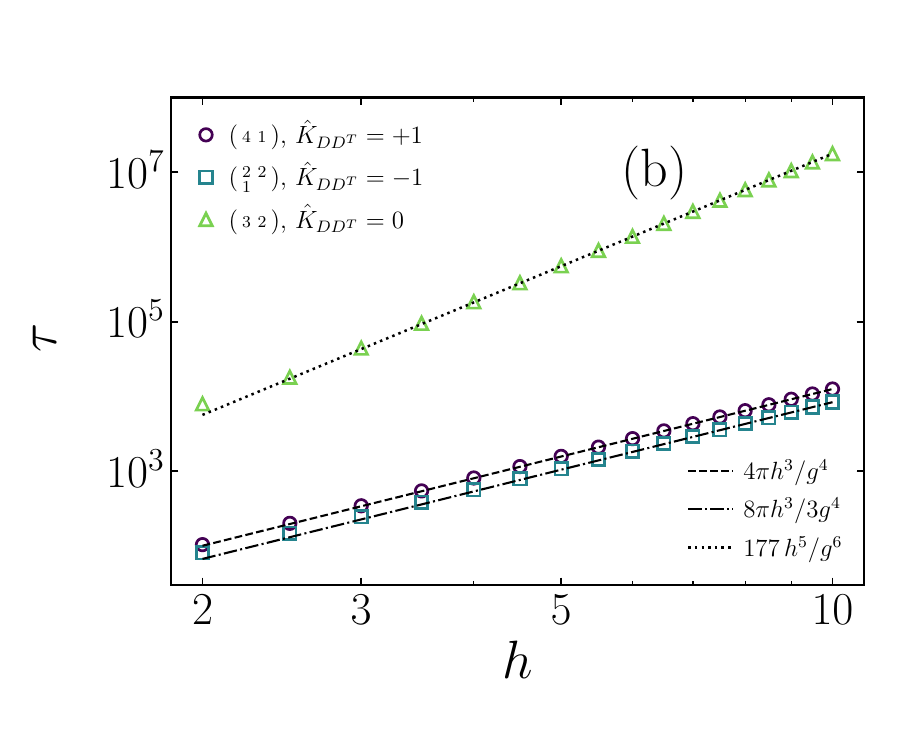} 
\end{tabular}
\caption{
(a) Illustration of  non-vanishing fourth-order processes which results in the displacement of a cube from position $x$ to position $x'$. The cube $x$ crosses the
diagonal of a unit square, whose remaining corners are denoted by $z^*$ and $y^*$. 
The amplitude of the process is $g^{4}/16h^{3}$ with sign $+$ ($-$) if $y^*$ can (cannot) be added when both $x$ and $x'$ are
occupied and $z^*$ cannot (can) be removed when both $x$ and $x'$ are empty; 
any other condition or rearrangement, including displacements to more
distant sites and simultaneous displacements of two cubes, has  vanishing
amplitude. 
(b) Tunnelling time $\tau$ between a diagram $D$ and its mirror image $D^{T}$ under the exchange of two axes, from exact diagonalization of the Hamiltonian~\eqref{eq:HcornTV} with $g=1$, $N_B=5$ and $N_{\max}=11$. Each diagram is labelled by its heights $a_{ij}$, see Eq.~\eqref{eq_plane_partitions}, so that $D^{T}$ corresponds to $a_{ij}\to a_{ji}$, and by $\hat K_{DD^{T}}=\bra{D^{T}}\hat K\ket{D}$, see Eq.~\eqref{eq:Heff_shell}. We set $\tau=\pi/2\Delta$, where $\Delta$ is the splitting between the even and the odd eigenstates with the largest overlap with $\ket{D}\pm\ket{D^{T}}$. For $\hat K_{DD^{T}}=+1$, $D$ and $D^{T}$ are coupled only to each other, and $\tau$ approaches Eq.~\eqref{eq:tau4} (dashed line). For $\hat K_{DD^{T}}=-1$, both are also coupled, with the same amplitude, to the symmetric diagram $\left(\begin{smallmatrix}2&1\\1&1\end{smallmatrix}\right)$, which reduces $\tau$ to $8\pi h^{3}/3g^{4}$ (dash-dotted line). Both lines are obtained analytically from the effective Hamiltonian~\eqref{eq:Heff_shell}. For $\hat K_{DD^{T}}=0$, the coupling appears only at sixth order and $\tau\propto h^{5}/g^6$. The dotted line, $177\,h^{5}/g^{6}$, is fitted to the numerical data.
}
\label{fig12}
\end{figure*}

If $D'$ is obtained from $D$
by displacing a single cube from $x$ 
to $x'$, 
the matrix element $\hat K_{DD'}$
vanishes unless
\begin{equation}
x - x' = e_i - e_j , \quad\mbox{with}\quad i \neq j ,
\label{eq:rule}
\end{equation}
where $e_i$ indicates the unit vector along the $i$-th spatial direction.
This requires that the cubes at the initial and final positions $x$ and $x'$ have a common edge. On the plane orthogonal to this common edge, the centers of these cubes are located at the opposite
corners of a unit square which is parallel to one of the three lattice planes.
Of the remaining two corners, one is the closest to the edges of the octant where the 3D Young diagram is built. We refer to it as the inner corner $z^*$, 
which is necessarily occupied by a cube. The remaining corner of the square is necessarily not occupied by a cube and we refer to it as the outer corner $y^*$ (see App.~\ref{app:move-1-cube} for details). 
The amplitude associated with the transition $x\to x'$ is then determined by the configuration of the diagram around $y^*$ and $z^*$. In particular,
it equals $+1$ ($-1$) when a cube can (cannot) be placed
at $y^*$ 
if both $x$ and $x'$ are occupied, while the cube located at $z^*$ 
cannot (can) be removed when both $x$ and $x'$ are empty; the amplitude vanishes in all remaining cases, 
see Fig.~\ref{fig12}(a). 
We verified the rule by enumerating all
four-step paths on the Young lattice for every layer with $2 \le N_B \le 29$,
the largest one containing $3{,}759{,}612$ diagrams, finding no exception to this rule.

\subsection{Hilbert space fragmentation}
\label{sec:HSF}
{Only a small minority of pairs of diagrams are perturbatively connected at the fourth order (e.g., for $N_B=15$, only $5.4\%$ of
the pairs are connected by a single-cube displacement). 
To quantify the fragmentation of the effective Hamiltonian $\hat H_{\rm eff}$ in Eq.~\eqref{eq:Heff_shell}, we note that the coordinates $x=(x_1,x_2,x_3)$ and $x'=(x_1',x_2',x_3')$ of the cube before and after its displacement have to satisfy the condition in Eq.~\eqref{eq:rule}, 
which leaves the sum $x_1+x_2+x_3$ of its coordinates unchanged, i.e., $x_1+x_2+x_3=x_1'+x_2'+x_3'$. The number $n_s$ of cubes  with $x_1+x_2+x_3=s$ in a diagram is therefore conserved by the effective Hamiltonian~\eqref{eq:Heff_shell} up to the fourth order, for each value of $s$. We refer to $\{n_s\}$ as the \emph{profile} of that diagram. This conservation law is not a symmetry of $\hat H_{\rm corner}$, but it emerges within a layer, similar to the conservation of the dipole moment in strongly tilted lattices~\cite{Sala2020,Khemani2020}.}

In addition, the second-order term in Eq.~\eqref{eq:Heff_shell} 
changes the energy of 
diagrams with different values of $a(D)-r(D)$ by at least $g^{2}/(2h)$, which is much larger than the amplitude $g^{4}/(16h^{3})$ of the move possibly connecting them. 
On time scales of order $h^{3}/g^{4}$, the dynamics thus proceeds only via \emph{resonant} moves, i.e., via transitions $\ket{D}\to \ket{D'}$  
with $\hat K_{DD'}\neq0$ and $a(D)-r(D)=a(D')-r(D')$. We call \emph{sector} $\cal{S}$ 
the set of $|\cal{S}|$ diagrams of a layer with the same profile (as defined above) 
and the same value of $a-r$, and \emph{cluster} a set of diagrams connected to each other by resonant moves. Diagrams in different sectors are never connected. Accordingly the possible Hilbert space fragmentation depends on how the size and number of clusters within each sector scales with the size of the sector it belongs to.
As indicators of fragmentation we consider: (i) the fraction $f_{\rm iso}$ of isolated diagrams in a layer, i.e., the number of diagrams with no resonant moves, which thus form a cluster by themselves, divided by the total number of diagrams in that layer; (ii) the ratio $D_{\max}/|\mathcal{S}_{\max}|$, where $\mathcal{S}_{\max}$ is the largest sector of the layer and $D_{\max}$ the number of diagrams in its largest cluster. Upon increasing the system size $N_B$, this ratio
vanishes in the case of strong fragmentation, while it tends to $1$ in the case of weak fragmentation~\cite{Sala2020,Moudgalya2022}.
The clusters are identified as the connected components of the graph whose vertices are the diagrams with $N_B$ cubes and whose edges are the allowed resonant moves between them. The clusters are determined via a  union--find algorithm~\cite{Tarjan1975}. 
\begin{figure}[tb]
\centering
\includegraphics[width=0.9\columnwidth]{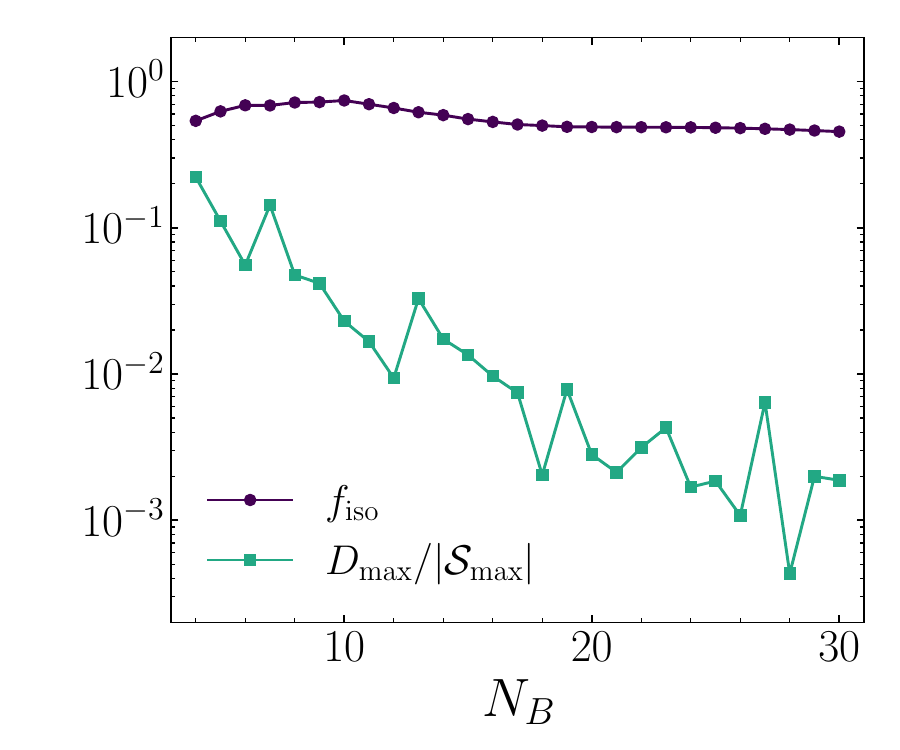}
\caption{Fragmentation of the layers with $4\le N_B\le30$ cubes under the resonant moves generated by the effective Hamiltonian~\eqref{eq:Heff_shell}. Circles correspond to the fraction $f_{\rm iso}$ of isolated diagrams, while squares to the ratio $D_{\max}/|\cal{S}_{\max}|$ 
between the number $D_{\max}$ of diagrams in the largest cluster belonging to the larges sector $\cal{S}_{\max}$ and the size $|\cal{S}_{\max}|$ of the latter.
}
\label{fig:hsf}
\end{figure}

Both quantities are shown in Fig.~\ref{fig:hsf}. The fraction $f_{\rm iso}$ of isolated diagrams decreases slowly upon increasing $N_B$ for $N_B\ge10$ and it is still $\simeq 0.45$ for $N_B=30$. The ratio $D_{\max}/|\cal{S}_{\max}|$, instead, decreases from $0.22$ for $N_B=4$ to less than $10^{-2}$ for $N_B\ge16$: for $N_B=30$, the largest sector contains $110{,}253$ diagrams, and its largest cluster only $207$. These behaviors are consistent with the occurrence of strong Hilbert-space fragmentation, although for $N_B\ge18$ the ratio fluctuates and we cannot reliably determine its eventual scaling as a function of $N_B$. Some of the smaller sectors are, instead, almost completely connected: for $N_B=27$, for example, a cluster of $2{,}931$ diagrams covers $0.99$ of its sector.

{On time scales of order $h^{3}/g^{4}$, a diagram $D$ can thus evolve only within its cluster, and the mirror symmetry can be restored only if this cluster contains also the mirror image $D^{T}$. Since the 3D Young lattice is connected, we expect higher-order processes to eventually reconnect the clusters, in agreement with the decay of the imbalance~\eqref{eq:Imbalance} at long times, see Fig.~\ref{fig9}(b).}

\subsection{Emerging time scales}
The time scale over which the imbalance in Eq.~\eqref{eq:Imbalance} decays is therefore set by the
energy gaps between pairs of eigenstates of opposite parity which overlap with
the initial configuration, and these gaps are precisely the off-diagonal
matrix elements of $\hat H_{\rm eff}$ discussed above. 
The simplest instance, which
fixes the scale, is that of a diagram $D$ whose mirror image $D^{T}$ is reached
via a single non-vanishing matrix element $V = \bra{D}\hat H_{\rm eff}\ket{D^{T}}$: the
combinations $(\ket{D}\pm\ket{D^{T}})/\sqrt{2}$ are then eigenstates of the Hamiltonian 
and the corresponding eigenvalues are split by
$2|V|$; accordingly, the system oscillates coherently between these two configurations,
with $I(t) = \cos(2|V|t)$. 
We define the tunneling time $\tau$ as the first
time at which the imbalance vanishes, i.e., $I(\tau)=0$, with 
\begin{equation}
\tau = \frac{\pi}{4|V|} .
\label{eq:taudef}
\end{equation}
At time $t=\tau$ the system is equally
likely to be found in the two mirror configurations.
For a pair coupled directly by an allowed move, the matrix element of the
fourth-order term in Eq.~\eqref{eq:Heff_shell} is
$V_{DD'} = \big[g^{4}/(16h^{3})\big]\,\hat K_{DD'}$.
Since $\hat K_{DD'}=\pm1$ for every allowed move
[see Eq.~\eqref{eq:app_rulefinal}], $|V| = g^{4}/(16h^{3})$ is independent of
the pair. Only its sign depends on the neighbourhood of the displaced cube.
Therefore
\begin{equation}
\tau = \frac{4\pi h^{3}}{g^{4}}.
\label{eq:tau4}
\end{equation}
When the fourth-order amplitude vanishes, instead, the coupling may appear (at least) at
the sixth order $\propto g^6/h^5$ 
and $\tau$ acquires (at least) two additional powers of $h/g$. 
When the path of allowed moves required to reach the mirror diagram is longer, 
several energy gaps  contribute in determining the evolution of the system and the imbalance does not necessarily vanish at a sharply defined time. However, the time scale over which it decays is
still the one at which the corresponding matrix elements appear. 
In the exact
dynamics the same definition applies, with $2|V|$ replaced by the energy gap
$\Delta$ between the two exact energy eigenstates (even and odd under the exchange of
the axes), which have the largest overlap with the pair, so that
$\tau = \pi/(2\Delta)$. Both behaviors are confirmed by exact diagonalization of
the complete Hamiltonian~\eqref{eq:HcornTV}, see Fig.~\ref{fig12}(b): the diagrams
coupled at fourth order follow Eq.~\eqref{eq:tau4}, while an isolated diagram in $\hat K$, for which the fourth-order
effective Hamiltonian predicts no tunneling at all, is found to tunnel with
$\tau \sim\,h^{5}/g^{6}$.
The slow restoration of the symmetry observed in
Sec.~\ref{sec:CentralStateDyn} is thus not due to any exact conservation law,
but to nearly complete destructive interference between perturbative processes, suppressing coherent dynamics entirely at the second order and almost entirely
at fourth order, yielding time scales of order $h^{3}/g^{4}$ and,
where even these processes interfere destructively, $h^{5}/g^{6}$, or $(1/g)(h/g)^n$ with $n>6$.

\section{Summary and outlook}
\label{sec:conclusions}

In this paper we studied the unitary dynamics of 
interfaces in the
3D quantum Ising model in the strong-coupling limit, where the
domain-wall area is conserved and the dynamics is constrained to flip spins which are located 
at the local corners of the interface. 
In this regime, the Krylov sector originating from a
 corner-shaped initial configuration admits a combinatorial description: its basis
states are in one-to-one correspondence with plane partitions, i.e.,
with 3D Young diagrams, and the dynamics reduces to a quantum walk on the
associated 3D Young lattice in the presence of a potential which grows linearly with the
volume of the diagram, with a slope set by the longitudinal field $h$.

Our Krylov-subspace numerical simulations of the dynamics show two qualitatively distinct behaviors. 
In the absence of a longitudinal field, the corner-shaped domain is eroded
indefinitely and the
 number  of flipped spins $N(t)$ grows, limited only by the truncation of the
accessible Hilbert space. For $h \neq 0$, instead, large flipped volumes are
energetically suppressed and the evolution remains confined within a finite region
of configuration space: $N(t)$ 
saturates at values insensitive to the
truncation cutoff, and the return probability keeps returning to large
values, with no appreciable decay  over long times. We rationalized this behavior with a dimensional
argument based on the growth of the number of plane partitions: balancing the
kinetic scale $T \sim gS$ against the potential $V \sim hS^{3/2}$ gives a
characteristic surface $S_{\rm conf} \sim (g/h)^2$, and therefore a peak volume
$N_{\rm conf} \sim (g/h)^3$, in fairly good agreement with the numerical data. The
same argument accounts for the growth law $S(t) \propto t^2$ observed at $h=0$.

Spatial confinement of the interface, however, does not by itself explain the observed lack of equilibration at long times. 
We have traced this phenomenon back to a hierarchy of
destructive interference effects, described  by an effective Hamiltonian obtained through a 
Schrieffer-Wolff transformation order-by-order in the perturbation $g^2/h$. 
{At second order, the effective Hamiltonian of the interface in the 3D Young lattice is exactly diagonal, and non-trivial quantum dynamics first appear at fourth order in perturbation theory. These dynamics obey a strict local constraint: a cube can move only across the diagonal of a unit square, with an amplitude $0$ or $\pm g^4/16h^3$ determined by the local configuration of two neighboring sites. As a result, only a small fraction of the pairs of diagrams related by the displacement of a single cube are coupled, and the graph they define breaks up into a large number of small disconnected clusters, many more than the sectors identified by the conservation of the number of cubes on each plane $x_1+x_2+x_3={\rm const}$. The effective dynamics therefore exhibit a strong Hilbert-space fragmentation~\cite{Sala2020,Khemani2020,Moudgalya2022}, which may be lifted by sixth- or  higher-order processes.} Remarkably, strong signatures of this phenomenon persist all the way down to the smallest ratio $h/g\simeq0.45$ we can reliably simulate without incurring finite-cutoff effects, which is far away from the naive perturbative regime $2h \gg g$.

Exact diagonalization
confirms the resulting hierarchy of time scales: when the fourth-order
amplitude is nonzero, the tunneling between
mirror-symmetric configurations of the interface takes a time $4\pi h^3/g^4$ upon increasing $h$,
which the numerics
reproduce. When the fourth-order
amplitude cancels, instead, this time is even longer and scales as 
$\propto h^5/g^6$, as shown in Fig.~\ref{fig12}.

Several questions remain open. The fourth-order dynamics takes place in the
potential landscape generated at second order, and whether the two conspire to
localize the motion further depends on how often diagrams connected by an
allowed cube displacement share the same value of the potential; a systematic study of these
resonances would clarify how much of the observed slowness is due to the
selection rule and how much to the perturbative detuning. It would also be interesting to
determine at which order the clusters left disconnected at the fourth order are
reconnected, and whether the fraction of diagrams which remain isolated stays
finite as the volume of the layer grows. More broadly, the mechanism described
here, i.e., an emergent, perturbative Hilbert-space fragmentation, is
reminiscent of what happens in strongly tilted lattices, and it would be
valuable to understand how general this mechanism is for a generic lattice geometry. 
Finally, we point out the the dynamics of the interface investigated here is potentially accessible to 
 Rydberg-atom quantum simulators, where
the strong-coupling limit is native to the platform, the ratio between transverse and  longitudinal field is largely tunable, and three-dimensional synthetic arrays have already been demonstrated~\cite{barredo2018synthetic}.

\begin{acknowledgments}
We gratefully acknowledge Federico Balducci, Alvise Bastianello and Carlo Vanoni for discussions and contributions at an early stage of this work.
A.L.~is supported by the Flemish Research Foundation (FWO) through an Odysseus Grant (project G0ASY25N).

During the preparation of this manuscript, the authors have made use of AI-based language
models to improve the clarity of parts of the text,   to support the writing of numerical
codes, and to generate some of the schematic figures. All AI-assisted material was reviewed by the authors, who retain full responsibility for the manuscript.
\end{acknowledgments}
\clearpage
\onecolumngrid
\appendix

\section{Spectrum}
\label{app:spectrum}

Krylov-subspace methods approximate the unitary evolution without
diagonalizing the Hamiltonian, and therefore allow one to access the dynamics of the system 
in far larger Hilbert spaces than those accessible to exact diagonalization. 
The energy spectrum of the truncated Hamiltonian, however, provides complementary information on interface dynamics.
In this Appendix we analyze eigenvalues and eigenvectors, comparing different truncation schemes.

For the truncation of the Hilbert space based on the volume of the 3D Young lattices, employed in the main text,
we will consider $11 \le N_{\max} \le 14$, corresponding to Hilbert spaces of
dimension ranging from $1{,}983$ to $10{,}114$.
A different natural truncation of the constrained interface Hilbert space --- which we will refer to as boxed truncation --- consists in retaining all the 3D Young diagrams which fit inside a parallelepiped, such as the $L\times L\times L$ cube. Rather than bounding solely the flipped volume, this truncation bounds also the linear extension of the interface along each of the three
axes. 
The corresponding plane
partitions are commonly referred to as \emph{boxed plane partitions}; their
number is known in closed form, and the associated generating function is
written in close analogy with Eq.~\eqref{eq:generating_func_pp}  
(see Ref.~\cite{MacMahon1896}):
\begin{equation}
G_{\text{BPL}}(x) = \sum_{|\pi| \in \mathcal{B}(L)} x^{|\pi|} = \prod_{i=1}^{L} \prod_{j=1}^{L} \frac{1 - x^{i+j+L-1}}{1 - x^{i+j-1}},
\end{equation}
where $\mathcal{B}(L)$ denotes the set of all plane partitions that fit inside a $L \times L \times L$ cube.
\begin{table}[tb]
    \centering
    \begin{tabular}{ll}
   \hline
    $L$ & $\text{BPL}(L)$  \\
    \hline
        0 & 1 \\
        1 & 2\\
        2 & 20\\
        3 & 980\\
        4 & 232,848\\
        5 & 267,227,532\\
    \hline
    \end{tabular}
    \caption{Number of plane partitions contained in a cubic box of size $L\times L\times L$, as a function of its linear size $L$.}
    \label{tab:boxed_plane_partition_number}
\end{table}
Table \ref{tab:boxed_plane_partition_number} lists the number of such boxed plane partitions upon increasing $L$.
{Physically, this truncation corresponds to Dirichlet boundary conditions for the 2D interface: its 1D boundary is pinned to the closed path $(0,0,L)\to(0,L,L)\to(0,L,0)\to(L,L,0)\to(L,0,0)\to(L,0,L)\to(0,0,L)$, formed by the six edges of the $L\times L\times L$ box which touch neither the origin nor the opposite corner $(L,L,L)$. For example, the pristine corner and the completely filled box correspond to the interfaces made of the three faces of the box which meet at $(0,0,0)$ and at $(L,L,L)$, respectively. Projected on the plane orthogonal to $(1,1,1)$, this path is a regular hexagon of side $L$, and the interface configurations correspond to the lozenge tilings of this hexagon, see App.~\ref{app:mapping}.}

The volume-based truncation appears preferable for our
purposes for two reasons. The first one is practical: the extremely rapid growth of the number of boxed plane partitions with  
$L$, from $980$ for $L=3$ to $232{,}848$ for $L=4$ and
$267{,}227{,}532$ for $L=5$, prevents us from gradually varying  the Hilbert space dimension, making  a finite-$L$ scaling analysis hardly possible within the boxed truncation; the finite-$N_{\rm max}$ scaling analysis within the volume-based truncation is, instead, much more accessible. 
For this reason, we
will restrict our  spectral analysis to $L=3$ within the boxed scheme. The second reason is physical: for finite longitudinal field, the scaling argument of Sec.~\ref{subsec:scaling} implies
that the dynamics of the interface remains confined to configurations with volume very close to that of the initial state;  
in other words, the flipped volume is an approximate emergent conservation law. Accordiongly, a volume-based truncation is suited to retain all the dynamically relevant configurations. 
%

\subsection{Spectrum in the absence of a longitudinal field}
\label{app:spectrum_h0}

\begin{figure*}[t]
\centering
\begin{tabular}{cc}
  \includegraphics[width=0.5\textwidth]{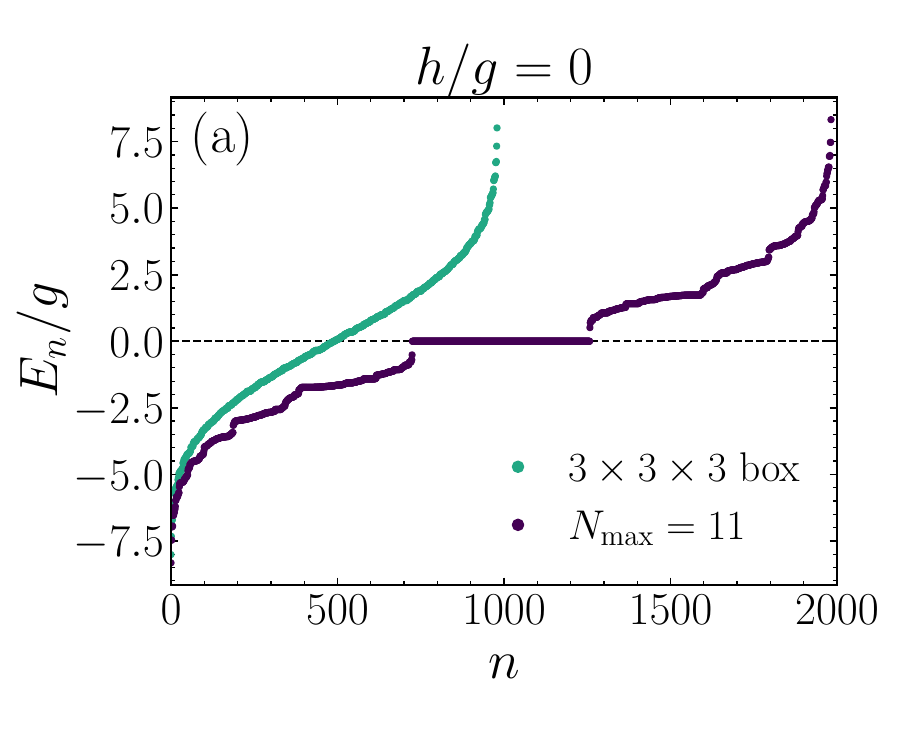}
&  \includegraphics[width=0.5\textwidth]{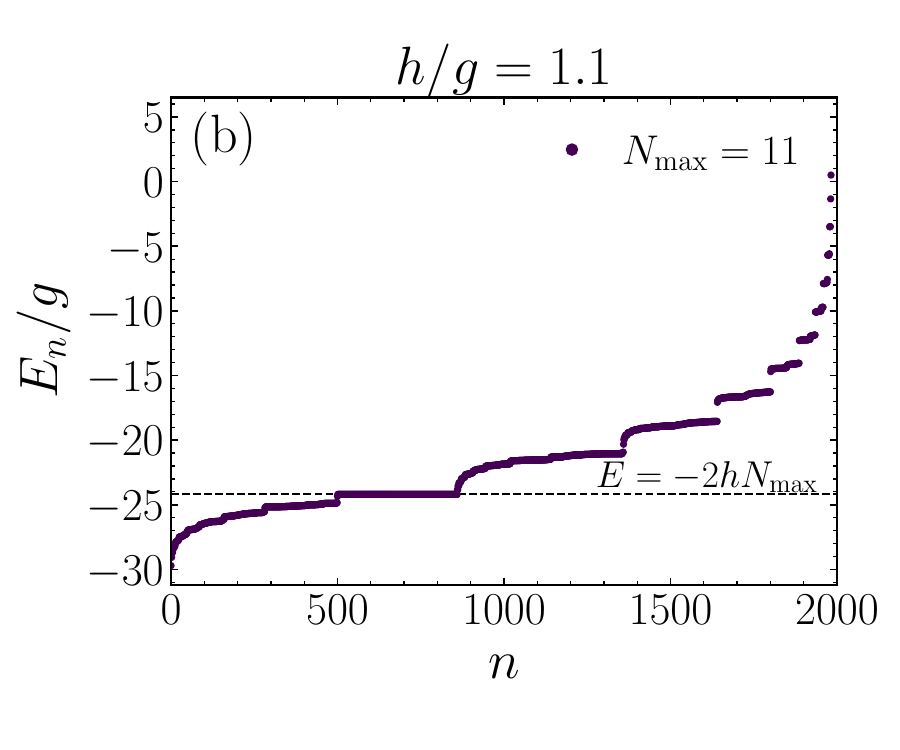}
\end{tabular}
\caption{(a) Spectrum of the finite-size Hamiltonian in Eq.~\eqref{eq:corner_hamiltonian}, for $h/g=0$, 
obtained by using  different truncation schemes. The green circular markers correspond to the boxed truncation with $L=3$, i.e., an interface with boundary pinned on a $3\times 3\times 3$ box, while blue circular markers refer to the volume-based truncation with $N_{\max}=11$. In the latter case, a large flat band emerges at $E=0$. (b) Energy spectrum of $\hat H_{\rm corner}$ for $h/g=1.1$, with the Hilbert
space truncated at $N_{\max}=11$ ($1983$ diagrams); the eigenvalues $E_n$ are
shown in increasing order. The plateau at $501\le n\le 859$ consists of
$359=\PL(11)-\PL(10)$ exactly degenerate states with energy $E=-2hN_{\max}$
(dashed line). These states are supported on the last layer and annihilated by
$\hat U^{\dagger}$, see Eq.~\eqref{eq:kernel_eigenvalue}.}
\label{fig:spectrum}
\end{figure*}

We first consider the case $h=0$, the spectrum of which turns out to be symmetric under $E\to-E$ for both truncation schemes. 
Indeed, for $h=0$ the Hamiltonian~\eqref{eq:HcornTV} reduces to the
kinetic term, i.e., $\hat H_{\mathrm{corner}}=\hat T$, which anticommutes with the
operator $\hat\Gamma$ introduced in Sec.~\ref{sec:SymmetriesH}. Since
$\hat\Gamma$ is diagonal in the basis of diagrams, this chiral symmetry survives
any truncation of the Hilbert space to a subset of diagrams, so that every
eigenstate $|\psi\rangle$ with energy $E$ has a partner $\hat\Gamma|\psi\rangle$
with energy $-E$ in the (trucnated) Hilbert space.
With the volume-based truncation, the spectrum exhibits a broad, nearly flat band centered around
zero energy, as shown by the {purple} dark symbols in Fig.~\ref{fig:spectrum}{(a)}. This feature, however, is absent with 
the boxed truncation, as shown by the green symbols in the same figure.
The difference originates in the connectivity of the 3D Young lattice.
As discussed in Sec.~\ref{sec:SymmetriesH}, this lattice is bipartite: its
diagrams split into two sublattices $A$ and $B$, containing the diagrams with 
an even and an odd
number of cubes, respectively. The kinetic term  connects only diagrams
belonging to different sublattices. For such a hopping Hamiltonian, the number
of zero-energy states is bounded from below by the sublattice imbalance
$\Delta n = |n_A - n_B|$ (see, e.g., Ref.~\cite{PhysRevB.49.3190}), where
$n_A$ and $n_B$ are the numbers of diagrams in $A$ and $B$ within the
truncated Hilbert space.
The volume-based truncation makes this imbalance large, because the number of diagrams in the lattice layers 
increases rapidly upon increasing $N_{\max}$ and the topmost one is not compensated by the lower ones: for
$N_{\max} = 8$, $10$ and $12$ one finds $\Delta n = 108$, $326$ and $946$ out
of $342$, $1{,}124$ and $3{,}462$ diagrams, respectively. 
Exact
diagonalization returns precisely $\Delta n$ zero modes, i.e., the bound is
saturated, and these states form the flat band of Fig.~\ref{fig:spectrum}.
The corresponding figures for the boxed truncation are quite different. With $L=3$, the two
sublattices contain exactly $490$ diagrams each, so that $\Delta n = 0$ and the
bound is inconsequential.
Nevertheless, exact diagonalization shows that the kinetic term has a four-dimensional kernel, with two zero modes on each sublattice, since their numbers differ by $n_A-n_B=0$.
These zero modes are not enforced by the permutations of the three axes either, as the sublattice imbalance vanishes in each of their symmetry sectors. The zero modes which exceed the bound $\Delta n$ mentioned above 
also appear for $L=4$ ($408$, against $\Delta n=400$), whereas for $L=2$ the bound is saturated; we have not identified their origin.
%
%

\begin{figure*}[t]
\centering
\begin{tabular}{cc}
  \includegraphics[width=0.48\textwidth]{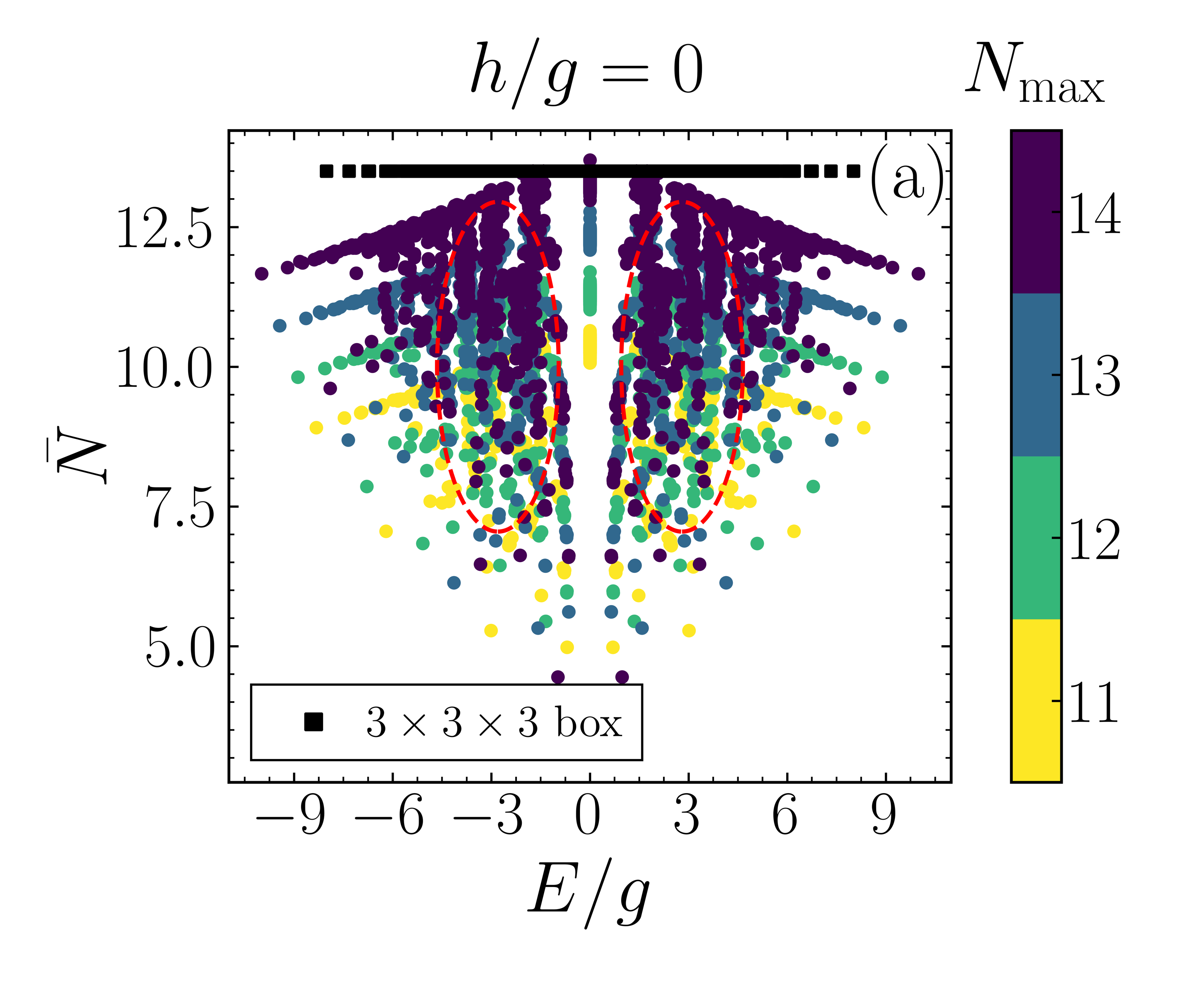}
 & \includegraphics[width=0.5\textwidth]{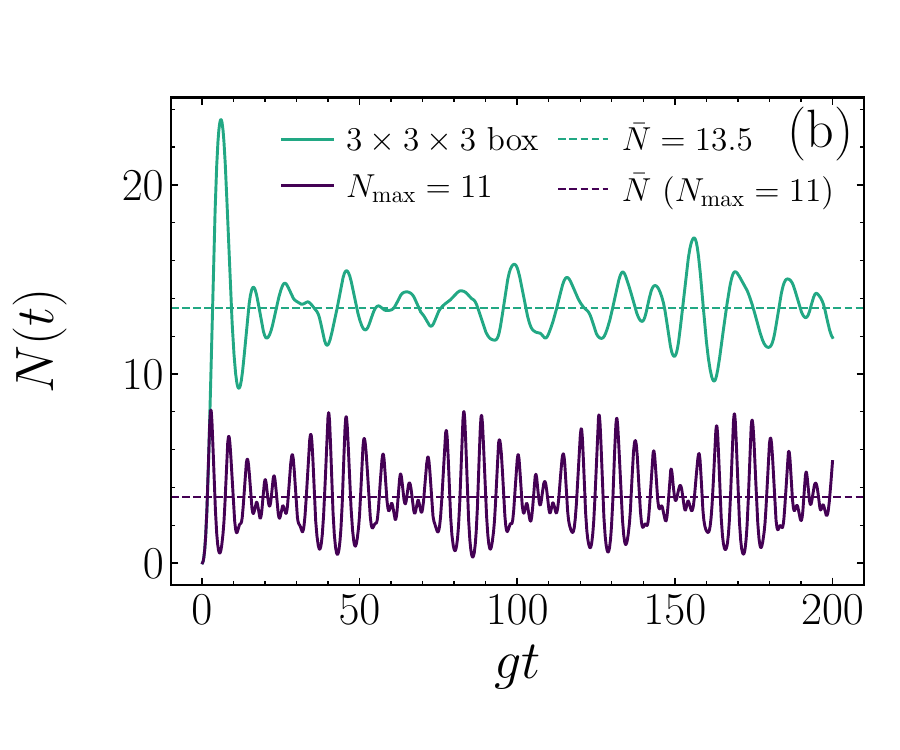}
\end{tabular}
\caption{(a) Average number $\bar N$ 
of flipped spins evaluated on the eigenstates of the Hamiltonian as a function of the energy $E$ with $h=0$. Circular markers correspond to the truncation scheme with fixed maximum number $N_{\max}$ of allowed spin flips, where $N_{\max}$ ranges from 11 to 14. 
Square markers, instead, refer to the truncation in which all plane partitions within a $3 \times 3 \times 3$ box are included. The red dashed lines highlight the scar-like structure that emerges in the spectrum for the first truncation scheme (fixed $N_{\max}$). (b) Long-time evolution of the average number $N(t)$ of flipped spins for a box with $L=3$ and a system where at most $N_{\max}=11$ spin-flips are allowed for $h/g=0$.
}
\label{fig:avn_vse_time_ev}
\end{figure*}

%
Figure~\ref{fig:avn_vse_time_ev}(a) shows the average number $\bar N =\bra{E} \hat N \ket{E}$
of flipped spins evaluated on each eigenstate $\ket{E}$ of the Hamiltonian, as a function
of its energy $E$, for the two truncation schemes and various values of $N_{\rm max}$.  Within the volume-based truncation, indicated by circular markers 
in the plot, $\bar N$  is not a smooth function of $E$: the eigenstates
arrange themselves along distinct branches, encircled in red in the figure 
--- a
structure which is reminiscent of quantum many-body scars~\cite{Serbyn2021, Moudgalya2022}. However, this structure originates here from the truncation of the Hilbert space, and should not be
interpreted as evidence for genuine quantum many-body scars in the thermodynamic limit.

Within the boxed truncation, instead, $\bar N$ turns out to be independent of the
energy, taking the constant value $L^3/2 = 13.5$ for every eigenstate, as shown by the
upper line of square markers in Fig.~\ref{fig:avn_vse_time_ev}(a). This follows from a
symmetry specific to this scheme. Let $\Pi$ be the map that replaces
a diagram with the complement of the region it occupies within the cube, read
from the opposite corner, i.e.\ the composition of the complement with the
inversion $x_i \to L-1-x_i$ of the three axes $x_1$, $x_2$, and $x_3$, see Fig.~\ref{fig:neighbors_corner}. 
$\Pi$ is an
involution on the set of boxed plane partitions. Clearly, $\Pi$ preserves the adjacency of the lattice and thus it commutes
with the kinetic term (i.e., with the Hamiltonian for $h=0$ considered here), 
while it transforms the volume operator as
\begin{equation}
\Pi\, \hat N\, \Pi = L^{3} - \hat N .
\label{eq:complementation}
\end{equation}
Every common eigenstate of the kinetic term and $\Pi$ thus
obeys $\bar N = L^3 - \bar N$, i.e.\
$\bar N = L^3/2$. We emphasize that this symmetry is distinct from the $\mathbb{Z}_2$ symmetry of the spin model in Eq.~\eqref{eq:Ham}: for example, it exchanges
the empty corner with the completely filled cube. 
and it exists only for this particular choice of truncation of the diagrams.
The spectral differences discussed above manifest themselves in the dynamics.
While the short-time evolution is  insensitive to the choice of
truncation scheme,  the long-time behavior depends qualitatively on the scheme
employed, as shown in Fig.~\ref{fig:avn_vse_time_ev}(b) for the corner-shaped initial configuration. Within the boxed
truncation, after an initial transient, the  flipped averaged volume $N(t)$ (see Eq.~\eqref{eq:defN})
settles on quasiperiodic temporal fluctuations around $N_\infty = 13.5$. This average value is not
accidental: in fact, the infinite-time average of $N(t)$ is expected to be given by the value $\bar N$ that $\hat N$ has on the diagonal ensemble, which is fixed to $L^3/2$ by
the symmetry in Eq.~\eqref{eq:complementation} discussed above.
The amplitude of the residual temporal fluctuations is set by the number of eigenstates $\ket{E}$ over which the
initial state $\ket{\psi_0}$ is spread, i.e., by $d_{\rm eff}=\big(\sum_E|\langle E|\psi_0\rangle|^4\big)^{-1}\simeq 41$. In particular, this amplitude is of order $\delta N/\sqrt{d_{\rm eff}}\simeq 1$~\cite{Riemman2008,Short2012},,
where $\delta N\simeq 6$ is the typical fluctuation of $N$ within a single eigenstate,
consistent with what is observed in Fig.~\ref{fig:avn_vse_time_ev}(b). 
Within the volume-based truncation, instead, coherent beatings persist up to the longest time reached in our simulations. 
Correspondingly, the average number of flipped spins fluctuates around the average of $\hat N$ in the diagonal ensemble, which turns out to be $4.08$,  well
below the ergodic value $9.76$ 
associated with a uniform exploration of the truncated Hilbert space, i.e., after averaging with equal weight over all the diagrams with flipped volume $N\le 11$. 

The reason is that, from the diagonalization of the Hamiltonian (which can be easily done numerically for these system sizes), 
it turns out that the empty corner is concentrated on very few
eigenstates: two of them, with energies $\pm 0.512\,g$, 
already carry $77\%$ of
its weight. Accordingly, the temporal evolution of the system is close to that of a two-level system, withn no 
appreciable dephasing. It is worth noting that the oscillations observed here in $N(t)$ are not affected by the presence of the spurious  flat band discussed in App.~\ref{app:spectrum_h0}:
all the $\Delta n$ zero-energy states are supported on the  
sub-lattice (of the 3D Young lattice), which $N_{\max}=11$ belongs,  i.e. the
one made up of diagrams with odd volume, whereas the empty corner belongs to the sub-lattice of the diagrams with even volume, so that their overlap vanishes. 

Both these behaviors are  artifacts of the considered finite geometries and, while physically meaningful,
they should not be related to the never-ending interface growth dynamics in the thermodynamic limit. 
In the next subsection we discuss how the spectrum is modified by  the presence of a nonzero longitudinal field $h$.

\subsection{Spectrum with a longitudinal field}
\label{sec:spectrum_h}

In the presence of $h\neq 0$, the volume-based truncation produces a second spectral feature, present for \emph{every} value of $h$: a highly degenerate level at energy $E=-2hN_{\max}$, with degeneracy $\PL(N_{\max})-\PL(N_{\max}-1)$ (e.g.\ $359$ out of $1983$ states for $N_{\max}=11$). The corresponding eigenstates are supported on the last layer, $N=N_{\max}$, and are an artifact of the truncation. Since they make up a sizeable fraction of the spectrum, they must be identified and excluded before the spectrum is used to infer the physics of the untruncated system.

Let $\hat U$ be the operator which adds a cube in all the allowed ways to a 3D Young diagram, so that $\hat H_{\rm corner}$ in Eq.~\eqref{eq:HcornTV}  can be alternatively written as
$\hat H_{\rm corner} = -g(\hat U+\hat U^\dagger) - 2h\hat N$;
the truncation based on the volume of the diagram can 
be implemented by setting $\hat U = 0$
on the last
layer, $n_D = N_{\max}$, whose diagrams have no image in the next one.
A state $\ket{\psi}$ of that layer is therefore annihilated by $\hat U$. In addition, let us note that the restriction of $\hat U^\dagger$ to the layer of flipped volume $N_{\max}$ maps a space of dimension $\PL(N_{\max})$ to a space of smaller dimension $\PL(N_{\max}-1)$. Accordingly, the dimension of the kernel of $\hat U^\dagger$ is $\PL(N_{\max})-\operatorname{rank}\hat U|_{N_{\max}} \ge \PL(N_{\max})-\PL(N_{\max}-1)$. Consider now a state $\ket{\psi}$ living in the layer with $N_B=N_{\max}$ and belonging to this kernel, i.e.,
\begin{equation}
\label{eq:condU-BC}
\hat U^{\dagger}\ket{\psi}=0,    
\end{equation}
which equivalently satisfies
\begin{equation}
\hat H_{\rm corner}\ket{\psi} = -2h\,N_{\max}\ket{\psi};
\label{eq:kernel_eigenvalue}
\end{equation}
this means that $\ket{\psi}$ is an  \emph{exact} eigenstate of $\hat H_{\rm corner}$ for any $g$ and $h$. Writing
$\ket{\psi}=\sum_D c_D\ket{D}$, the condition in Eq.~\eqref{eq:condU-BC} 
amounts at one linear constraint
for each diagram $D'$ of the layer below, i.e., 
\begin{equation}
\sum_{x\in\mathrm{Add}(D')} c_{D'\cup \{x\}}=0 \,,
\end{equation}
where $\mathrm{Add}(D')$ is the set of all the cubes that can be added to the diagram $D'$.
Exact diagonalization shows that this is indeed the case for all the
values of $N_{\max}\leq 14$. Indeed the numerical diagonalization shows that the degeneracy of the energy level with 
$E=-2hN_{\max}$ is given exactly by $\PL(N_{\max})-\PL(N_{\max}-1)$, see Fig.~\ref{fig:spectrum}(b).

As an illustration, for $N_{\max}=11$ and $h=1.1$ the spectrum contains $359$
eigenvalues (out of $1983$)  which coincide, to machine precision, with $-2hN_{\max} = -24.2$; their number agrees with the prediction $\PL(11)-\PL(10) = 859-500 = 359$ discussed above. 
Note that this energy level is not located at the
edge of the spectrum, which for these parameters extends from $-29.71$ to
$0.51$, and it is surrounded by other degenerate clusters of much smaller
multiplicity; what distinguishes it is that its position is an exact multiple
of $h$, with no correction at any order in $g$, as it must be for states which
are annihilated by the hopping term. By changing $h$, the corresponding energy level changes to
$-2hN_{\max}$ but the degeneracy of the level is unchanged.

It is instructive to compare this degenerate band  with the zero-energy states discussed in
App.~\ref{app:spectrum_h0}. For $h=0$ and $N_{\max}=8$ the sub-lattice imbalance
is $\Delta n = |225-117| = 108$, and exactly $108$ zero-energy states are found
numerically. Upon switching on the longitudinal field these $108$ states do not
remain degenerate: only the $74$ of them which are supported entirely within
the topmost layer continue to satisfy Eq.~\eqref{eq:kernel_eigenvalue} and stay
exactly degenerate, whereas the remaining $34$, which have weight on several
layers, are split by the potential term. The band observed at $h=0$ is
therefore not rigidly displaced by the longitudinal field; rather, a
well-defined portion of it survives as a single, exactly degenerate level,
which moves towards the lower edge of the spectrum upon increasing $h$.

\section{Mapping on a dimer model}
\label{app:mapping}

\begin{figure}[tb]
\centering
	\includegraphics [width=0.45\columnwidth]{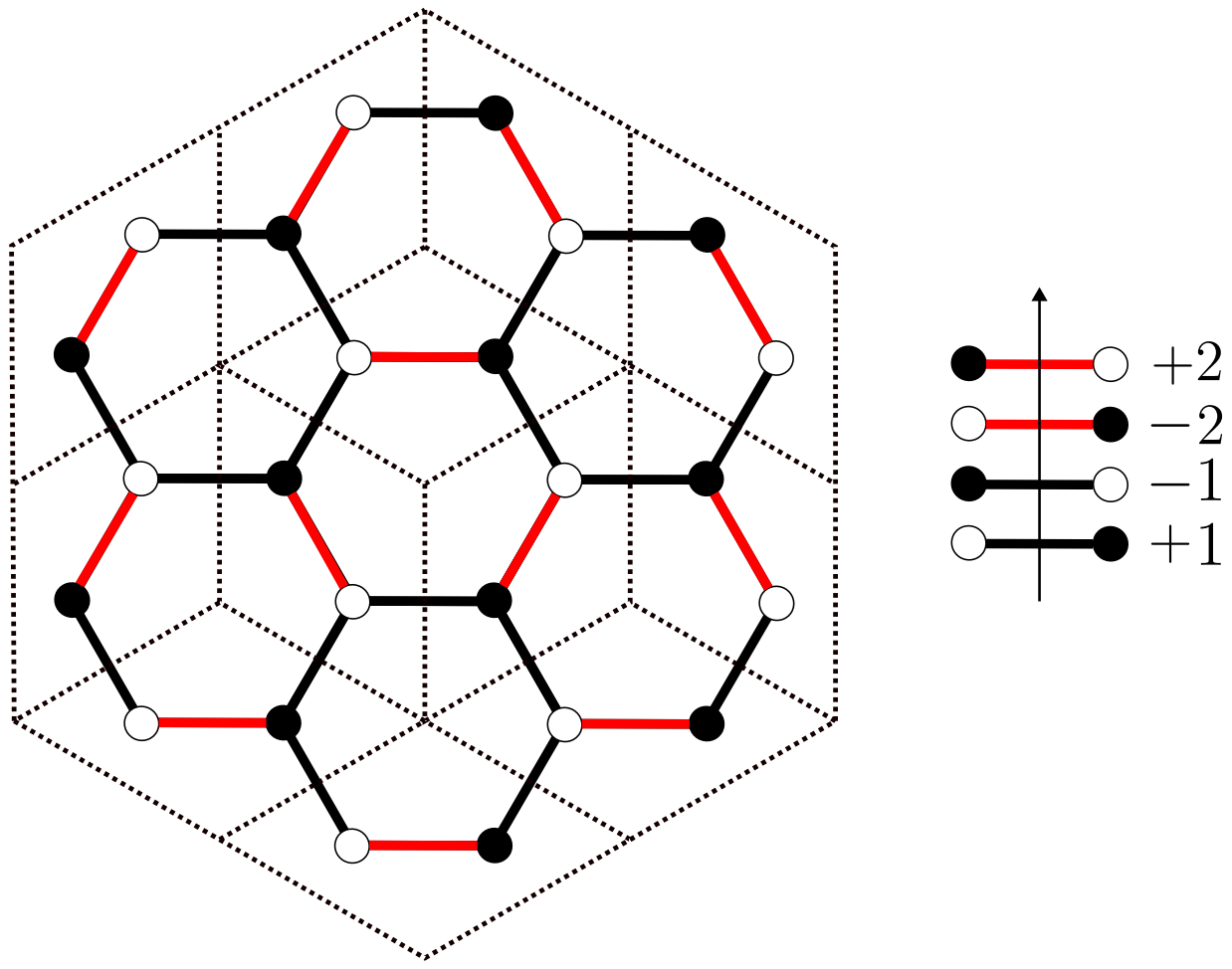}
\caption{Dimer configuration corresponding to the plane partition with a single box. The lozenge tiling of the partition is drawn with dotted lines. As explained in the text, the dimer covering is obtained by placing a dimer (red) along the long diagonal of each lozenge of the tiling. The remaining (black) bonds are obtained by connecting the extremes of each dimer to the nearest-neighboring ones. 
The scheme on the right shows how the height changes when a bond, with (red) or without (black) a dimer, is crossed in the direction of the arrow (see the main text for further details). The sign of the change depends on whether the black or the white sites assigned to the two sublattices of the bipartition of the graph lies on the left. In this example, only the central plaquette has been rotated, and its height has changed by $+3$.
}
\label{fig_drawing}
\end{figure}

A dimer is a link between two nearest-neighboring sites. The Hilbert space of a quantum dimer model is obtained by enforcing that every site in the lattice forms a dimer with one and only one of its nearest neighbors \cite{lacroix2011introduction}. The configurations that satisfy this constraint are called perfect matchings. Quantum dimer models have been studied extensively in the literature 
since they show a wide variety of interesting physical phenomena, such as topological order, spin liquid phases, and deconfined fractional excitations  \cite{lacroix2011introduction, PhysRevLett.61.2376,  moessner2008quantumdimermodels, Schlittler_2017, PhysRevB.64.144416}.

A plane partition, which is in one-to-one correspondence with a 
a corner-like configuration of the interface, i.e. a state in the Krylov subspace of the uneroded corner
in the three-dimensional quantum Ising model, can be mapped onto a perfect matching on the honeycomb lattice.

First, we draw the plane partition on a two-dimensional plane with the three axes which form an angle of $120^\circ$. In this way, we essentially map the plane partition into a tiling of a (large) hexagon with rhombs, as in Fig.~\ref{fig_drawing}.
To each rhomb we can associate a dimer as follows. Each rhomb is the union of two adjacent unit triangles, one pointing up and one pointing down, which share its short diagonal; hence the rhombi tile a portion of a triangular lattice. The dual of this triangular lattice is a honeycomb lattice, obtained by placing a site at the center of each triangle and connecting the sites of triangles which share a side. Since up- and down-pointing triangles are always adjacent to each other, the honeycomb lattice is bipartite, with the two sublattices corresponding to the two orientations of the triangles (black and white circles in Fig.~\ref{fig_drawing}). The two sites belonging to the same rhomb are connected by a bond which lies on the central part of its long diagonal. If we draw a dimer (red line) on this bond for every rhomb, we obtain a perfect matching on the honeycomb lattice: since each triangle belongs to exactly one rhomb, every site is covered by exactly one dimer, i.e., we obtain a perfect matching,
which is in a one-to-one correspondence with the plane partition \cite{Dijkgraaf_2009}. 

Since the addition of a cube to the diagram of the plane partition corresponds to rotating an exhagonal plaquette around its center, the flipping term in the Hamiltonian, proportional to $g$, can be alternatively written as
\begin{equation}
\mathcal{H}_g=-g\sum_{\text{plaquettes}}\Big(\ket{\plaqy}\bra{\plaqx}+\ket{\plaqx}\bra{\plaqy}\Big).
\label{app:Hg-dimer}
\end{equation}
The term proportional to $h$ is proportional to the total number of flipped spins. To keep track of this number one needs to define the height function on the plaquettes in the honeycomb dimer model \cite{Dijkgraaf_2009, kenyon2007heightfluctuationshoneycombdimer, Cohn_2000}. 
This can be done by exploiting the 
fact that the honeycomb lattice is bipartite, i.e., that it divides the lattice into two sublattices, and each site in one set being connected to one and only one site in the other. 
According to this division, given a dimer configuration, we color a site either black or white. Neighboring pairs on the hexagonal lattice are always made by a white and a black site. They can either be linked by a dimer or not. 
In the dimer configuration $\mu$, we associate to each plaquette a height  through the height function $H_{\mu}(\boldsymbol{y})$, where $\boldsymbol{y}$ is the coordinate of the plaquette, which can be written as 
\begin{equation}
    \boldsymbol{y}= n_1 \boldsymbol{e}_1+n_2 \boldsymbol{e}_2,
    \label{app:eq-coord-plaq}
\end{equation}
with
\begin{equation}
    \boldsymbol{e}_1=\left(-\cos\frac{\pi}{6}, -\sin\frac{\pi}{6} \right) \quad\mbox{and}\quad
    \boldsymbol{e}_2=\left(\cos\frac{\pi}{6}, -\sin\frac{\pi}{6} \right).
\label{eq:definition_basisvector}
\end{equation}
Let $\boldsymbol{x}$ and $\boldsymbol{y}$ be the coordinates of two neighboring plaquettes. Let $e$ be the edge we have to cross to go from $\boldsymbol{x}$ to $\boldsymbol{y}$, we say that $e \in \mu$ if a dimer is present on this edge.  The difference between the height function evaluated in the two plaquettes is
\begin{equation}
    H_{\mu}(x)-H_{\mu}(y)=
    \begin{cases}
     \pm 2\quad &\text{if }e  \in \mu\,, \\
     \mp 1\quad &\text{if }e  \notin \mu\,. \\
    \end{cases}
\label{eq:def_heightfuncdifference}
\end{equation}
The actual sign of the contribution is determined as indicated on the right of Fig.~\ref{fig_drawing} and it depends on the color of the sites at the two extremes of the bond under consideration. 
The height function is always defined modulo a constant.
The term proportional to $h$ in the three-dimensional quantum Ising Hamiltonian is mapped into:
\begin{equation}
 \mathcal{H}_h=-2h  \sum_{\boldsymbol{y}} \frac{1}{3} \left[ H_\mu(\boldsymbol{y})-H_0(\boldsymbol{y})\right]\,,
\end{equation}
where $H_0(\boldsymbol{y})$ is the height function of the empty space; the
constant term $-2h/3\sum_{\boldsymbol{y}} H_0(y)$ in the Hamiltonian is inconsequential and can therefore be discarded.

Let us consider a perfect matching on an $N\times M$ hexagonal lattice. Let the coordinate of each plaquette on the dual triangular lattice be of the form in Eq.~\eqref{app:eq-coord-plaq} with
\begin{equation}
    n_1=0,\dots,M-1\quad\mbox{and}\quad n_2=0,\dots,N-1.
\end{equation}
If one chooses a plaquette as a reference for the height function in the lattice one must never rotate that plaquette. 
For this reason, it is more convenient to imagine that there is a fictitious plaquette at position $\boldsymbol{y}=-\boldsymbol{e}_1-\boldsymbol{e}_2$, assigning the height $H=0$ to it, and let all the paths start from that plaquette. This fixes the arbitrary constant in the definition of the height function. We choose an arbitrary set of $MN$ paths reaching every plaquette of the lattice. 
We count how many paths cross each bond, weighting it according to Eq.~\eqref{eq:def_heightfuncdifference}. 
The Hamiltonian we obtain is 
\begin{equation}
\begin{split}
\mathcal{H}_h =&-\frac{2h}{3} \sum_{n_2=0}^{N-1}  M(N-1-n_2) \left[ \mathcal{P}(\plaqndse, \boldsymbol{y}=n_2 \boldsymbol{e}_2)-2\mathcal{P}(\plaqdse, \boldsymbol{y}=n_2 \boldsymbol{e}_2) \right] \\
&-\frac{2h}{3}\sum_{n_2=0}^{N-1} \sum_{n_1=0}^{M-2} (M-1-n_1) \left[ \mathcal{P}(\plaqndsw, \boldsymbol{y}=n_1 \boldsymbol{e}_1+n_2 \boldsymbol{e}_2)-2\mathcal{P}(\plaqdsw, \boldsymbol{y}=n_1 \boldsymbol{e}_1+n_2 \boldsymbol{e}_2) \right] \\
&-\frac{2h}{3} MN \left[-\mathcal{P}(\plaqndn, \boldsymbol{y}=0)+2\mathcal{P}(\plaqdn, \boldsymbol{y}=0  \right)]\,,
\end{split}
\label{eq:define_hamiltonianh}
\end{equation}
where $\mathcal{P}(\plaqdse,\boldsymbol{y})$ is the projector onto the dimer configurations in which the ``south-east'' bond of the plaquette at $\boldsymbol{y}$ is occupied by a dimer. In terms of the states of that plaquette, i.e., of the occupations of its six bonds, it reads
\begin{equation}
\begin{split}
\mathcal{P}(\plaqdse,\boldsymbol{y})=\Big(&\ket{\plaq{(B)--(C)}}\bra{\plaq{(B)--(C)}}
+\ket{\plaq{(B)--(C)(D)--(E)}}\bra{\plaq{(B)--(C)(D)--(E)}}
+\ket{\plaq{(B)--(C)(E)--(F)}}\bra{\plaq{(B)--(C)(E)--(F)}}\\
&+\ket{\plaq{(B)--(C)(F)--(A)}}\bra{\plaq{(B)--(C)(F)--(A)}}
+\ket{\plaqy}\bra{\plaqy}\Big)_{\boldsymbol{y}}\,,
\end{split}
\label{app:P-SE}
\end{equation}
where each term projects onto the configurations in which the bonds of the plaquette at $\boldsymbol{y}$ covered by a dimer are exactly those drawn, the remaining sites of the plaquette being covered by dimers on external bonds, and acts as the identity on the rest of the lattice. These are all the possible states of the plaquette with a dimer on its south-east bond. Hence, $\mathcal{P}(\plaqdse,\boldsymbol{y})$ is simply the dimer occupation number of that bond, while $\mathcal{P}(\plaqndse,\boldsymbol{y})=1-\mathcal{P}(\plaqdse,\boldsymbol{y})$. In particular, the flippable state $\ket{\plaqy}$ of Eq.~\eqref{app:Hg-dimer} contributes to $\mathcal{P}(\plaqdse,\boldsymbol{y})$, and $\ket{\plaqx}$ to $\mathcal{P}(\plaqndse,\boldsymbol{y})$.
The remaining $\mathcal {P}$'s in the equation above are defined analogously.  

We can rewrite the Hamiltonian,  putting the origin on the other side of the lattice with respect to the plaquette where the paths start,  with the coordinate shift $M-1-n_1 \to n_1$ and $N-1-n_2 \to n_2$. This yields the expression
\begin{equation}
\begin{split}
\mathcal{H}_h =&-\frac{2h}{3} \sum_{n_2=0}^{N-1}\sum_{n_1=0}^{M-1}  n_2 \left[ \mathcal{P}(\plaqndse, \boldsymbol{y}=n_2 \boldsymbol{e}_2)-2\mathcal{P}(\plaqdse, \boldsymbol{y}=n_2 \boldsymbol{e}_2) \right] \\
&-\frac{2h}{3}\sum_{n_2=0}^{N-1} \sum_{n_1=0}^{M-1} n_1 \left[ \mathcal{P}(\plaqndsw, \boldsymbol{y}=n_1 \boldsymbol{e}_1+n_2 \boldsymbol{e}_2)-2\mathcal{P}(\plaqdsw, \boldsymbol{y}=n_1 \boldsymbol{e}_1+n_2 \boldsymbol{e}_2) \right] \\
&-\frac{2h}{3} \sum_{n_2=0}^{N-1}\sum_{n_1=0}^{M-1}\left[-\mathcal{P}(\plaqndn, \boldsymbol{y}=0)+2\mathcal{P}(\plaqdn, \boldsymbol{y}=0  \right).
\end{split}
\label{eq:define_hamiltonianh}
\end{equation}    
In terms of Eqs.~\eqref{app:Hg-dimer} and \eqref{eq:define_hamiltonianh}, the Hamiltonian is given by
\begin{equation}
\mathcal{H}_{\text{dimer}}=\mathcal{H}_g+\mathcal{H}_h\,.
\end{equation}
This can be compared with the prototypical Rokhsar--Kivelson~\cite{PhysRevLett.61.2376,PhysRevB.64.144416}
of quantum dimer models
\begin{equation}
\mathcal{H}_{\text{RK}}= 
t\sum_{\text{plaquettes}}\Big(\ket{\plaqy}\bra{\plaqx}+\ket{\plaqx}\bra{\plaqy}\Big)+
V\sum_{\text{plaquettes}}\Big(\ket{\plaqy}\bra{\plaqy}+\ket{\plaqx}\bra{\plaqx}\Big).
\end{equation}
While the kinetic term is the same once we identify $-g\leftrightarrow t$, the potential term is different: here we only need to count the flippable plaquettes (which is the number of flippable spins in the original model). The phase diagram of the quantum dimer model on the honeycomb lattice has been studied in Refs.~\cite{moessner2008quantumdimermodels,Schlittler_2017} exploiting the mapping of the quantum dimer model onto the two-dimensional quantum Ising model on a triangular lattice, using quantum Monte Carlo methods. 

Two alternative mappings of plane partitions onto two-dimensional systems are worth mentioning: the representation in terms of vicious walkers of Ref.~\cite{Spohn_2006} and the mapping used in Ref.~\cite{Dijkgraaf_2009}. In both, the plane partition is decomposed into a sequence of slices, each of which is an ordinary Young diagram whose boundary is encoded as a configuration of hard-core particles on a one-dimensional chain. Considering the slice index as a discrete time, the three-dimensional interface becomes an ensemble of vicious walkers, i.e., non-intersecting world lines of hard-core bosons (equivalently, free fermions) on a two-dimensional square lattice. These world lines are the paths running through two of the three types of rhombs of the tiling introduced above, so that both mappings are in one-to-one correspondence with the dimer coverings described in this Appendix.

Since the mapping is exact, $\mathcal{H}_{\text{dimer}}$ has the same spectrum and generates the same dynamics as the Hamiltonian in Eq.~\eqref{eq:HcornTV}. This also holds for the truncated Hilbert spaces used in our numerics, provided the lattice is large enough to contain all diagrams with at most $N_{\max}$ cubes. All the results of this work therefore apply unchanged to a quantum dimer model on the honeycomb lattice. Its kinetic term is that of $\mathcal{H}_{\text{RK}}$, but its potential term $\mathcal{H}_h$ is proportional to the volume of the diagram. The mapping also makes the role of the surface more transparent. Each exposed face of a 3D Young diagram is a lozenge of the tiling, i.e., a dimer. The exposed surface $S$ of Eq.~\eqref{eq:SNscal} is therefore the area of the region of the honeycomb lattice where the dimer covering differs from that of the empty corner.

\section{Perturbative estimates of the volume and time scales}
\label{app:RS}

In this appendix we derive the perturbative estimates, for $g\ll h$, of the
various relevant scales of the dynamics mentioned in the main text, i.e., of the confinement
volume $N_{\rm conf}$ discussed in Sec.~\ref{subsec:scaling}, of the period of the
oscillations of $N(t)$, and of the time scale $\sim h/g^2$ over which
the second-order perturbation theory would predict the relaxation of the
imbalance, see Secs.~\ref{sec:CentralStateDyn} and~\ref{sec:SW}.
We write $\hat H_{\rm corner}$ as in Eq.~\eqref{eq:HcornTV} and we treat 
the hopping term $\hat T$ as a perturbation of the potential term $\hat V=-2h\hat N$. 
According to Eq.~\eqref{eq_TVdecomposition}, the unperturbed energy of a diagram containing 
$N$ cubes is $-2hN$, so that consecutive layers of the 3D Young lattice are
separated by the energy gap $2h$, while every nonvanishing matrix element of
$\hat T$, which connects diagrams in adjacent layers of the 3D Young lattice, equals $-g$. The
expansion parameter to quantify the effect of $g\neq 0$ is therefore the ratio
\begin{equation}
\lambda = \frac{g}{2h}
\label{eq:app_lambda}
\end{equation}
between the hopping amplitude and the gap.

As discussed in Sec.~\ref{sec:SymmetriesH}, the empty diagram $\ket{\emptyset}$ is invariant under the permutations of the three axes, which commute with $\hat H_{\rm corner}$. Accordingly, the evolved state
$\ket{\psi(t)}=e^{-i\hat H_{\rm corner}t}\ket{\emptyset}$ remains invariant
under these permutations at all times. The layers with zero, one, and two cubes contain a
single invariant state each: $\ket{\emptyset}$, the diagram $\ket{1}$ made of
a single cube, and
\begin{equation}
\ket{2} = \frac{1}{\sqrt{3}}\sum_{i=1}^{3}\ket{2_i},
\end{equation}
where $\ket{2_i}$ is the diagram with only two cubes stacked along the axis $i$.
Since a cube can be added to $\ket{1}$ in the three directions,
Eq.~\eqref{eq_TVdecomposition} gives
\begin{equation}
\hat T\ket{\emptyset} = -g\ket{1}, \qquad
\hat T\ket{1} = -g\ket{\emptyset} - \sqrt{3}\,g\ket{2} .
\label{eq:app_RS_T}
\end{equation}
The flipped volume in Eq.~\eqref{eq:defN} can be written as
\begin{equation}
N(t)=\sum_m m\,P_m(t),
\label{app:eq-defN}
\end{equation}
where $P_m(t)$ is the probability of finding $m$ cubes at time $t$;
in particular $P_1=|a_1|^2$ and $P_2=|a_2|^2$, where
$a_m=\langle m | \psi(t)\rangle$. Since $\hat T$ adds or removes one cube at a time,
the amplitude on any diagram with $m$ cubes can be nonzero only at order $\lambda^n$ with $n\geq m$ and $P_m=O(\lambda^{2m})$.
Moreover, a path on the 3D Young lattice  ending on layer $m$ contains $m$ more steps up than down, so
the corrections to $a_m$ come in powers of $\lambda^{m+2k}$ with $k$ positive integer:
$a_1=c_1\lambda+c_3\lambda^3+O(\lambda^5)$ and
$a_2=d_2\lambda^2+O(\lambda^4)$. 
These expressions for $a_1$ and $a_2$ yield
$P_1=|c_1|^2\lambda^2+2\,\mathrm{Re}(c_1^*c_3)\lambda^4+O(\lambda^6)$,
$P_2=|d_2|^2\lambda^4+O(\lambda^6)$, and $P_m=O(\lambda^{6})$ for $m\ge3$.
Accordingly, to calculate $N(t)$ up to order $\lambda^4$ one needs to determine $a_1$ up to order $\lambda^3$ and
$a_2$ up to order $\lambda^2$. Processes involving diagrams with three cubes
modify these amplitudes only at orders $\lambda^5$ (path
$\emptyset\to1\to2\to3\to2\to1$) and $\lambda^4$ (path
$\emptyset\to1\to2\to3\to2$), respectively, and thus they contribute to $N(t)$ only at
order $\lambda^6$. 
This means that, at the order of interest, the dynamics is effectively 
generated by the three-level Hamiltonian
\begin{equation}
\hat H_3 = -2h\big(\ket{1}\bra{1} + 2\ket{2}\bra{2}\big)
 - g\big(\ket{\emptyset}\bra{1} + \sqrt{3}\ket{1}\bra{2} + \mathrm{h.c.}\big) ,
\label{eq:app_H3}
\end{equation}
obtained by restricting Eq.~\eqref{eq_TVdecomposition} to the three states
above and using Eq.~\eqref{eq:app_RS_T}.

\subsection{Rayleigh--Schr\"odinger eigenstates}

The unperturbed ($\lambda =0$) energy levels of $\hat H_3$ are $\{0, -2h, -4h\}$ and they are nondegenerate,
so the perturbed eigenstates can be computed with the standard (non-degenerate) Rayleigh--Schr\"odinger
perturbation theory in $\hat T$. We denote by $\ket{\phi_k}$, 
with
$k=0,1,2$, the eigenstate continuously connected to $\ket{k}$ for
$\lambda\to0$ (with $\ket{0}\equiv\ket{\emptyset}$), with the intermediate
normalization 
$\langle k|\phi_k\rangle =1$, 
and by $E_k=-2hk+\Delta E_k$ its
energy. Projecting 
$(\hat H_3-E_k)\ket{\phi_k}=0$ 
onto $\bra{k}$ and
onto $\bra{m}$ with $m\neq k$ gives
\begin{equation}
\Delta E_k = \bra{k}\hat T\ket{\phi_k} \quad\mbox{and}\quad
\phi_k(m) = \frac{\bra{m}\hat T\ket{\phi_k}
 - \Delta E_k\,\phi_k(m)}{2h\,(m-k)} ,
\label{eq:app_RS_eq}
\end{equation}
with 
$\phi_k(m)=\langle m\ket{\phi_k}$, while
the matrix elements of
$\hat T$ can be read off from Eq.~\eqref{eq:app_H3}. 
Equation~\eqref{eq:app_RS_eq} can be solved iteratively order by order in $\lambda$. We indicate with $\Delta E_k^{(n)}$ and 
$\phi_k^{(n)}(m)$
these quantities computed at order $O(\lambda^n)$.

At order $O(\lambda)$, for $k=0$, Eq.~\eqref{eq:app_RS_eq} gives
\begin{equation}
    \Delta E_0^{(1)}=\bra{0}\hat T\ket{0}=0,\qquad 
     \phi_0^{(1)}(1) =-\lambda,\quad\mbox{and}\quad  \phi^{(1)}_0(m)=0\quad \mbox{for} \quad m\geq 2.
\end{equation}
At order $O(\lambda^2)$, for $k=0$:
\begin{equation}
    \Delta E_0^{(2)}=\bra{0}\hat T(\ket{0}-\lambda\ket{1})=(-g)(-\lambda)=\frac{g^2}{2h},\quad \phi_0^{(2)}(2)=\frac{\sqrt{3}}{2}\lambda^2,\quad\mbox{and}\quad \phi^{(2)}_0(m)=0\quad\mbox{for}\quad m\geq 3\,,
\end{equation}
while $\phi_0(1)$ gets no correction at $O(\lambda^2)$.
Inserting these expressions back into Eq.~\eqref{eq:app_RS_eq}
with $m=1$, at $O(\lambda^3)$ one finds:
\begin{equation}
\phi_0^{(3)}(1) = \frac{-g-\sqrt3\,g\,\phi_0^{(2)}(2)
 -\Delta E_0^{(2)}\,\phi_0^{(1)}(1)}{2h}
 = -\lambda-\tfrac32\lambda^3+\lambda^3 = -\lambda-\tfrac12\lambda^3 .
 \label{app:eq-phi01}
\end{equation}
Accordingly, at order $n$,
we can write $\ket{\phi_0} = \sum_{m} \phi_0^{(n)}(m)\ket{m}$, 
i.e., for $n=3$
\begin{equation}
    \ket{\phi_0} = \ket{0}-\left(\lambda+\frac{\lambda^3}{2}\right)\ket{1}+\frac{\sqrt{3}}{2}\lambda^2\ket{2}+O(\lambda^4)\,.
\end{equation}
Since $\langle \phi_0\ket{\phi_0}=1+\lambda^2+O(\lambda^4)$, the
normalized eigenstate is
$\ket{\psi_0}=(1-\lambda^2/2)\ket{\phi_0}+O(\lambda^4)$, and the
third-order term of $\phi_0(1)$ in Eq.~\eqref{app:eq-phi01} cancels:
$(-\lambda-\lambda^3/2)(1-\lambda^2/2)=-\lambda+O(\lambda^5)$.

At $O(\lambda)$,  for $k=1$, Eq.~\eqref{eq:app_RS_eq} gives
\begin{equation}
    \phi_1^{(1)}(0)=\lambda,\quad \phi_1^{(1)}(2)=-\sqrt3\,\lambda,\quad\mbox{and}\quad \phi_1(m)=0\quad\mbox{for}\quad m\geq 3.
\end{equation}
The energy gets corrections at $O(\lambda^2)$:
\begin{equation}
    \Delta E_1^{(2)}=-g\phi_1^{(1)}(0)-\sqrt3\,g\,\phi^{(1)}_1(2)=2g\lambda 
=\frac{g^2}{h}.
\end{equation}
At $O(\lambda^3)$ we get
\begin{equation}
    \phi_1^{(3)}(0)=\lambda+\frac{\Delta E_1^{(2)}}{2h}\phi_1^{(1)}(0)=\lambda+2\lambda^3.
\label{app:eq-phi130}    
\end{equation}
Thus 
\begin{equation}
    \ket{\phi_1}=\ket{1}+\lambda\ket{0}-\sqrt{3}\lambda \ket{2}+O(\lambda^3).
\end{equation}
The norm is
$1+\lambda^2+3\lambda^2+O(\lambda^4)$, so that
$\ket{\psi_1}=(1-2\lambda^2)\ket{\phi_1}+O(\lambda^4)$, and again the
third-order term in Eq.~\eqref{app:eq-phi130} cancels: $(\lambda+2\lambda^3)(1-2\lambda^2)=\lambda+O(\lambda^5)$.
At $O(\lambda)$,  for $k=2$, one has 
\begin{equation}
\phi^{(1)}_2(1)=\sqrt3\,\lambda,    
\end{equation}
while at $O(\lambda^2)$
 \begin{equation}
\phi_2^{(2)}(0)=\frac{g}{4h}\,\phi_2(1)=\tfrac{\sqrt3}{2}\lambda^2.     
\end{equation}

Collecting the previous expressions for the various coefficients one finds
$E_0 = g^2/2h + O(g^4/h^3)$, $E_1 = -2h + g^2/h + O(g^4/h^3)$, and
\begin{equation}
\begin{aligned}
\langle 0\ket{\psi_0} &= 1 - \tfrac{1}{2}\lambda^2 , &
\langle 1\ket{\psi_0} &= -\lambda , &
\langle 2\ket{\psi_0} &= \tfrac{\sqrt{3}}{2}\lambda^2 , \\
\langle 0\ket{\psi_1} &= \lambda , &
\langle 1\ket{\psi_1} &= 1 - 2\lambda^2 , &
\langle 2 \ket{\psi_1} &= -\sqrt{3}\,\lambda , \\
\langle 0\ket{\psi_2} &= \tfrac{\sqrt{3}}{2}\lambda^2 , &
\langle 1\ket{\psi_2} &= \sqrt{3}\,\lambda , & &
\end{aligned}
\label{eq:app_RS_components}
\end{equation}
where the omitted terms are of relative order $\lambda^2$ or higher and, as we
show below, they do not contribute to $N_{\rm conf}$ up to order $\lambda^4$. All
the components are real, since $\hat H_3$ is real.

\subsection{Period of the oscillations and confinement volume}

Expanding the intial state $\ket{0}$ on the eigenstates of $\hat H_3$, the evolved
state $\ket{\psi(t)}$ has components
\begin{equation}
a_m(t)=\bra{m}\ket{\psi(t)} = \sum_{k=0}^{2} \bra{m}\ket{\psi_k}\bra{\psi_k}\ket{0}\,
e^{-iE_k t} .
\label{eq:app_am}
\end{equation}
Using the expression in Eq.~\eqref{eq:app_RS_components}, the previous equation at the leading order yields
$a_1=-\lambda\,e^{-iE_0t}+\lambda\,e^{-iE_1t}+O(\lambda^3)$, while
$P_m=O(\lambda^4)$ for $m\ge2$, so that Eq.~\eqref{app:eq-defN} yields
\begin{equation}
N(t) = 4\lambda^2 \sin^2\!\big((E_0 - E_1)t/2\big) + O(\lambda^4) .
\label{eq:app_Nt_leading}
\end{equation}
Accordingly, the flipped volume oscillates with period
$2\pi/(E_0-E_1)\simeq\pi/h$ and is maximal at
$t^*=\pi/(E_0-E_1)\simeq\pi/2h$. By Eq.~\eqref{eq:app_RS_components},
the $k=2$ term of Eq.~\eqref{eq:app_am} is $O(\lambda^3)$ in $a_1$ and
$O(\lambda^2)$ in $a_2$, so this correction affects $N$ only at order
$\lambda^6$.  
Accordingly, up to a global phase $e^{-iE_0t^*}$, the state of the system at the time $t^*$ in which $N(t)$ is maximum is
$\ket{\psi(t^*)}=\ket{\phi}+O(\lambda^3)$, where
\begin{equation}
\ket{\phi} = \sum_{k=0}^{2} (-1)^k \ket{\psi_k}\bra{\psi_k}\ket{0},
\label{eq:app_phi}
\end{equation}
which is obtained from Eq.~\eqref{eq:app_am} by replacing each phase
$e^{-i(E_k-E_0)t^*}$ with $(-1)^k$. The neglected terms affect $N$ only at
order $\lambda^6$, so that
\begin{equation}
N_{\rm conf} = \bra{\phi}\hat N\ket{\phi} + O(\lambda^6)
 = |\bra{1}\ket{\phi}|^2 + 2\,|\bra{2}\ket{\phi}|^2 + O(\lambda^6) ,
\label{eq:app_Nconf_phi}
\end{equation}
where we used Eq.~\eqref{app:eq-defN} and the fact that $P_{m\ge3}=O(\lambda^6)$. 
As discussed above, for calculating Eq.~\eqref{eq:app_Nconf_phi} one needs to know 
$\bra{1}\ket{\phi}$ up to order $\lambda^3$ and $\bra{2}\ket{\phi}$ up to
order $\lambda^2$. Each term of Eq.~\eqref{eq:app_phi} is a product of two
components listed in Eq.~\eqref{eq:app_RS_components}, which are real, so
that $\bra{\psi_k}\ket{0}=\bra{0}\ket{\psi_k}$; these
components are known to the required accuracy, since the third-order terms
of $\bra{1}\ket{\psi_0}$ and $\bra{0}\ket{\psi_1}$ vanish. Writing
the terms $k=0,1,2$ in this order, substituting Eq.~\eqref{eq:app_RS_components} in 
Eq.~\eqref{eq:app_phi}, we find 
\begin{equation}
\begin{aligned}
\bra{1}\ket{\phi} &= (-\lambda)\Big(1 - \tfrac{\lambda^2}{2}\Big)
 - \big(1 - 2\lambda^2\big)\,\lambda
 + \sqrt{3}\,\lambda\cdot\tfrac{\sqrt{3}}{2}\lambda^2
 = -2\lambda + 4\lambda^3 + O(\lambda^5), \\
\bra{2}\ket{\phi} &= \tfrac{\sqrt{3}}{2}\lambda^2\cdot 1
 - \big(-\sqrt{3}\,\lambda\big)\,\lambda
 + 1\cdot\tfrac{\sqrt{3}}{2}\lambda^2
 = 2\sqrt{3}\,\lambda^2 + O(\lambda^4) .
\end{aligned}
\end{equation}
Inserting these results into Eq.~\eqref{eq:app_Nconf_phi},
$|\bra{1}\ket{\phi}|^2 = 4\lambda^2 - 16\lambda^4$ and
$2|\bra{2}\ket{\phi}|^2 = 24\lambda^4$ up to $O(\lambda^6)$, and therefore,
recalling Eq.~\eqref{eq:app_lambda},
\begin{equation}
N_{\rm conf} = 4\lambda^2 + 8\lambda^4 + O(\lambda^6)
 = \Big(\frac{g}{h}\Big)^2 + \frac{1}{2}\Big(\frac{g}{h}\Big)^4
 + O\Big(\Big(\frac{g}{h}\Big)^6\Big),
\label{eq:app_Nconf_RS}
\end{equation}
i.e., the expression reported in Sec.~\ref{subsec:scaling} of the main text.


\subsection{Dynamics within a layer: an heuristic estimate of its time scale}
\label{app:RS_naive}

The analysis above shows that, for $g\ll h$, the wave function of the system represented on the basis of the 3D Young lattice leaves the
initial layer it belongs to on that lattice 
only with probability $O(\lambda^2)$, via oscillations of
period $\simeq\pi/h$. The same applies to the case in which the initial diagram has a generic volume $N_B$: the weight of the wavefunction on the layer with $N_B\pm m$ cubes is
$O(\lambda^{2m})$. Accordingly, on longer times, the relevant question is how
the wave function moves \emph{within} the layer of volume $N_B$, i.e., among
diagrams with the same volume. This is the kind of ``motion'' which is probed by the imbalance
$\hat I_{\mathbf x}$ in Eq.~\eqref{eq:Imbalance}.

For $N_B\ge2$ the layer contains $\PL(N_B)>1$ diagrams, all with the same
unperturbed energy $-2hN_B$, and the nondegenerate expansion of
Eq.~\eqref{eq:app_RS_eq} cannot be applied. In fact, the second-order coefficient
connecting two diagrams $D\neq D'$ of the same layer would involve the 
vanishing denominator associated with the difference between the (equal) unperturbed energies of $D$ and $D'$. 
This degeneracy is, instead, lifted by considering the 
degenerate perturbation theory: to second order, the dynamics within the
layer is generated by the effective Hamiltonian with matrix elements
\begin{equation}
\bra{D}\hat H^{(2)}_{\rm eff}\ket{D'} = \sum_{E}
\frac{\bra{D}\hat T\ket{E}\bra{E}\hat T\ket{D'}}{-2hN_B-(-2hN_E)} ,
\label{eq:app_H2_naive}
\end{equation}
where $E$ runs over the diagrams with $N_E=N_B\pm1$ cubes; this expression is
derived systematically in App.~\ref{app:SW_derivation}, see
Eq.~\eqref{eq:app_H2}. Each term of the sum corresponds to a two-step path
$D'\to E\to D$ on the Young lattice; its numerator is
$(-g)^2=g^2$ by Eq.~\eqref{eq_TVdecomposition}, and its denominator is $+2h$
if $E$ lies in the layer above and $-2h$ if it lies in the layer below that of $D'$ and $D$. 
Hence
\begin{equation}
\bra{D}\hat H^{(2)}_{\rm eff}\ket{D'} = \frac{g^2}{2h}
\big[n_+(D,D')-n_-(D,D')\big] ,
\label{eq:app_H2_paths}
\end{equation}
where $n_\pm(D,D')$ is the number of diagrams in the layer $N_B\pm1$ adjacent
to both $D$ and $D'$ on the Young lattice. 
For $D=D'$, $n_+$ and $n_-$ coincide with the numbers $a(D)$ and
$r(D)$ of cubes that can be added to and removed from $D$, which gives the
first term of Eq.~\eqref{eq:Heff_shell}.
According to Eq.~\eqref{eq:app_H2_paths},
$\hat H^{(2)}_{\rm eff}$ is given by the factor $g^2/(2h)$ multiplied by 
an integer matrix with entries of
order one. Unless the paths through the upper and the lower layer cancel, its
off-diagonal elements are therefore of order $g^2/(2h)$, as are the differences between
its diagonal ones, so that $g^2/(2h)$ is the only energy scale of the motion
within the layer. As a result, all the time scales associated with this kind of inter-layer dynamics,  including that of
the restoration of the mirror symmetry, are expected to be set by the inverse of this typical energy scale, i.e., to be of the order $h/g^2$, up to numerical
factors.

\section{Effective Hamiltonian within a layer}
\label{app:SW_derivation}

In this appendix we derive Eq.~\eqref{eq:Heff_shell} of the main text. We write
the Hamiltonian~\eqref{eq:HcornTV} as $\hat H = \hat  H_0 + \hat T$, with
$\hat{H}_0=\hat V = -2h\hat{N}$ diagonal in the plane-partition basis and $\hat T$ the hopping
term. In this appendix we assume $g\ll h$ and add $\hat{T}$ as a perturbation.

We denote by $\hat P$ the projector onto the layer of fixed volume $N_B$ --- $N_B$ is used below to index the corresponding layer --- 
and by $\hat Q = \hat{\mathbb{1}}-\hat P$ its complement. Since $\hat{H}_0=\hat V$ is proportional to the
identity within a layer, $\hat P \hat H_{0} \hat P = E_0 \hat P$ with $E_0 = -2hN_B$, and since the
hopping changes the volume by one unit,
\begin{equation}
\hat{P}\hat{T}\hat{P} = 0 .
\label{eq:app_PTP}
\end{equation}
It is convenient to split $\hat{T}$ into the part $\hat{T}_d = \hat{P}\hat{T}\hat{P}+\hat{Q}\hat{T}\hat{Q} = \hat{Q}\hat{T}\hat{Q}$ which is block diagonal with
respect to $\hat{P}$ and $\hat{Q}$ (in the last equality we used Eq.~\eqref{eq:app_PTP}) 
and the part $\hat{T}_{od}= \hat{P}\hat{T}\hat{Q} + \hat{Q}\hat{T}\hat{P}$ which is block off-diagonal. Products of two block-diagonal or of two block
off-diagonal operators are block diagonal, while mixed products are block
off-diagonal; the same holds for their commutators, and we use these properties 
repeatedly below.

We look for an anti-Hermitian, block off-diagonal generator
$\hat{S} = \hat{S}_1 + \hat{S}_2 + \hat{S}_3 + \dots$, with $\hat{S}_k = O(g^k)$, such that the rotated
Hamiltonian
\begin{equation}
\begin{split}
\hat{H}' = e^{\hat{S}} \hat{H} e^{-\hat{S}} = \hat{H} &+ [\hat{S},\hat{H}] + \tfrac{1}{2!}[\hat{S},[\hat{S},\hat{H}]]+\\
 &+ \tfrac{1}{3!}[\hat{S},[\hat{S},[\hat{S},\hat{H}]]] + \dots
\end{split}
\label{eq:app_BCH}
\end{equation}
is block diagonal order by order in $g$, the effective Hamiltonian of the layer
being $\hat{H}_{\rm eff} = \hat{P} \hat{H}' \hat{P}$.
Each order of this construction requires solving for a block off-diagonal matrix $\hat X$ an equation of the form
\begin{equation}
[\hat{H}_0,\hat X] = \hat Y, 
\label{eq:app-comm}
\end{equation}
with a certain $\hat Y$.
Let us denote by $\ket{a}$ an eigenstate of $\hat{H}_0$ belonging to the
layer, with energy $E_0$, and by $\ket{\alpha}$ one eigenstate outside it, with energy
$E_\alpha$. Since $\hat X$ is block off-diagonal, its only nonvanishing matrix
elements are $\hat X_{a\alpha}$ and $\hat X_{\alpha a}$, and because $\hat{H}_0$ is diagonal in
this basis, the commutator on the l.h.s. of Eq.~\eqref{eq:app-comm} simply multiplies each of them by the corresponding
energy difference; accordingly
\begin{equation}
\big[\hat{H}_0,X\big]_{a\alpha} = \big(E_0-E_\alpha\big)\hat  X_{a\alpha} \quad\mbox{and}\quad
\big[\hat{H}_0,\hat X\big]_{\alpha a} = \big(E_\alpha-E_0\big) \hat X_{\alpha a} .
\end{equation}
Inverting the commutator is therefore nothing but dividing by that difference and Eq.~\eqref{eq:app-comm} is therefore solved by
\begin{equation}
\hat X_{a\alpha} = \frac{\hat Y_{a\alpha}}{E_0-E_\alpha} ,
\qquad
\hat X_{\alpha a} = -\,\frac{\hat Y_{\alpha a}}{E_0-E_\alpha} ,
\label{eq:app_divide}
\end{equation}
%
as long as $E_0-E_\alpha \neq 0$, i.e., if no state outside the layer is degenerate with it.
This is guaranteed here, because the various layers are separated by energy gaps $2hk$ with
$k \geq 1$ and assuming here that $g \ll h$ guarantees that the hopping term $g$ is unable to mix states across the energy gap. 

Equation~\eqref{eq:app_divide} is conveniently written in operator form as
\begin{equation}
\hat X = \frac{\hat{Y}}{E_0-\hat{H}_0}.
\label{eq:app-defR}
\end{equation}
Therefore, we introduce the reduced resolvent
\begin{equation}
\hat R \equiv \frac{\hat{Q}}{E_0-\hat{H}_0}.
\label{eq:app-defR}
\end{equation}
Collecting the terms of order $g$ in
Eq.~\eqref{eq:app_BCH} and requiring their block off-diagonal part to vanish
gives $[\hat{H}_0,\hat{S}_1] = \hat{T}_{od}$, i.e.,
\begin{equation}
\hat{S}_1 = \hat{P} \hat{T} \hat{R} - \hat{R} \hat{T} \hat{P} ,
\label{eq:app_S1}
\end{equation}
while the block-diagonal part gives no contribution to $\hat{H}_{\rm eff}$ because of
Eq.~\eqref{eq:app_PTP}. At second order one finds, using
$[\hat{S}_1,\hat{H}_0] = -\hat{T}_{od}$,
\begin{equation}
\hat{H}'_2 = -[\hat{H}_0,\hat{S}_2] + [\hat{S}_1,\hat{T}_d] + \tfrac12 [\hat{S}_1,\hat{T}_{od}] ,
\end{equation}
whose block off-diagonal part fixes $\hat{S}_2 = \hat{P}\hat{T}\hat{R}\hat{T}\hat{R} - \hat{R}\hat{T}\hat{R}\hat{T}\hat{P}$ and whose
block-diagonal part gives, once projected onto the layer, the second-order effective Hamiltonian
\begin{equation}
\hat{H}^{(2)}_{\rm eff} = \hat{P}\hat{H}'_2\hat{P}= \tfrac12 \hat{P} [\hat{S}_1,\hat{T}_{od}] \hat{P} = \hat{P} \hat{T} \hat{R} \hat{T} \hat{P} \equiv \hat{h}_2 .
\label{eq:app_H2}
\end{equation}
The third order is treated in the same way and gives
$[\hat{H}_0,\hat{S}_3] = [\hat{S}_2,\hat{T}_d] + \tfrac13[\hat{S}_1,[\hat{S}_1,\hat{T}_{od}]]$ together with
$\hat{H}^{(3)}_{\rm eff} = \hat{P}\hat{T}\hat{R}\hat{T}\hat{R}\hat{T}\hat{P}$, which vanishes identically here because a
product of an odd number of hopping terms cannot return to the initial layer. The solution for $\hat{S}_3$ is

\begin{equation}
\begin{aligned}
\hat{S}_3 &=\hat{P}\hat{S}_3 \hat{Q} + \hat{Q}\hat{S}_3 \hat{P}\,, \\
\hat{P} \hat{S}_3 \hat{Q} &= \hat{P}\hat T\hat R\hat T\hat R\hat T\hat R - \tfrac13 \hat m\hat T\hat R - \hat h_2 \hat T\hat R^{2} ,
\\ \hat{Q} \hat{S}_3 \hat{P} &= -\big(\hat{P} \hat{S}_3 \hat{Q}\big)^{\dagger} ,
\label{eq:app_S3}
\end{aligned}
\end{equation}
with
\begin{equation}
\hat m = \hat{P}\,\hat T\hat R^{2}\hat T\,\hat{P},
\label{eq:app_h2m}
\end{equation}
and $\hat h_2$ given in Eq.~\eqref{eq:app_H2}.
Let us note that both $\hat h_2$ and $\hat m$ have nonvanishing matrix elements only in $\hat{P}$.
%
Collecting the terms of order $g^4$ in Eq.~\eqref{eq:app_BCH}, with $\hat H = \hat H_0 + \hat T$, gives
\begin{equation}
\begin{aligned}
\hat H'_4 ={}& [\hat S_4,\hat H_0] + [\hat S_3,\hat T]
 + \tfrac12\big([\hat S_1,[\hat S_3,\hat H_0]] + [\hat S_3,[\hat S_1,\hat H_0]] + [\hat S_2,[\hat S_2,\hat H_0]]\big)
 + \tfrac12\big([\hat S_1,[\hat S_2,\hat T]] + [\hat S_2,[\hat S_1,\hat T]]\big) \\
&+ \tfrac16\big([\hat S_1,[\hat S_1,[\hat S_2,\hat H_0]]] + [\hat S_1,[\hat S_2,[\hat S_1,\hat H_0]]] + [\hat S_2,[\hat S_1,[\hat S_1,\hat H_0]]]\big)
 + \tfrac16[\hat S_1,[\hat S_1,[\hat S_1,\hat T]]]
 + \tfrac1{24}[\hat S_1,[\hat S_1,[\hat S_1,[\hat S_1,\hat H_0]]]] .
\end{aligned}
\label{eq:app_H4full}
\end{equation}
Using the conditions fixed at the lower orders, i.e.,
\begin{equation}
[\hat S_1,\hat H_0] = -\hat T_{od}, \qquad
[\hat S_2,\hat H_0] = -[\hat S_1,\hat T_d], \qquad
[\hat S_3,\hat H_0] = -[\hat S_2,\hat T_d] - \tfrac13[\hat S_1,[\hat S_1,\hat T_{od}]] ,
\end{equation}
and splitting $\hat T = \hat T_d + \hat T_{od}$, Eq.~\eqref{eq:app_H4full} becomes
\begin{equation}
\begin{aligned}
\hat H'_4 ={}& \underbrace{[\hat S_3,\hat T_{od}]
 - \tfrac12[\hat S_3,\hat T_{od}] - \tfrac12[\hat S_1,[\hat S_2,\hat T_d]] - \tfrac12[\hat S_2,[\hat S_1,\hat T_d]] - \tfrac16[\hat S_1,[\hat S_1,[\hat S_1,\hat T_{od}]]]}_{\text{block diagonal}} \\
&+ \underbrace{\tfrac12[\hat S_1,[\hat S_2,\hat T_d]] + \tfrac12[\hat S_2,[\hat S_1,\hat T_d]]
 + \tfrac16[\hat S_1,[\hat S_1,[\hat S_1,\hat T_{od}]]]
 - \tfrac1{24}[\hat S_1,[\hat S_1,[\hat S_1,\hat T_{od}]]]}_{\text{block diagonal}} \\
&+ \underbrace{[\hat S_4,\hat H_0] + [\hat S_3,\hat T_d]
 + \tfrac13\big([\hat S_1,[\hat S_2,\hat T_{od}]] + [\hat S_2,[\hat S_1,\hat T_{od}]]\big)
 + \tfrac16[\hat S_1,[\hat S_1,[\hat S_1,\hat T_d]]] - \tfrac16[\hat S_1,[\hat S_1,[\hat S_1,\hat T_d]]]}_{\text{block off-diagonal}} .
\end{aligned}
\label{eq:app_H4split}
\end{equation}
The block off-diagonal part vanishes by the choice of $\hat S_4$ and, in any case, it gives no contribution to $\hat H^{(4)}_{\rm eff} = \hat P \hat H'_4 \hat P$. In the block-diagonal part the terms containing $\hat S_2$ cancel pairwise, as do those with coefficient $\pm\tfrac16$, and one is left with
\begin{equation}
\hat{H}^{(4)}_{\rm eff} = \hat{P}\Big(\tfrac12 [\hat{S}_3,\hat T_{od}]
 - \tfrac1{24}[\hat{S}_1,[\hat{S}_1,[\hat{S}_1,\hat T_{od}]]]\Big)\hat{P} .
\label{eq:app_H4comm}
\end{equation}

Introducing the Hermitian
operators $\hat{Z} = [\hat{S}_1,\hat{T}_{od}]$ and $\hat{W} = [\hat{S}_1,\hat{Z}]$, whose blocks are $\hat{P}\hat{Z}\hat{P} = 2\hat{h}_2$ (see Eq.~\eqref{eq:app_H2}),
$\hat{Q}\hat{Z}\hat{Q} = -\hat{R}\hat{T}\hat{P}T\hat{Q} - \hat{Q}\hat{T}\hat{P}\hat{T}\hat{R}$and $\hat{P}\hat{W}\hat{Q} = -\hat{m}\,\hat{P}\hat{T}\hat{Q} - 3\hat{h}_2\,\hat{P}\hat{T}\hat{R}$, (see the definition of $S_1$ in Eq.~\eqref{eq:app_S1}).
One finds
$\hat{P}[\hat{S}_1,\hat{W}]\hat{P} = -4\{\hat{m},\hat{h}_2\}$ for the second term of Eq.~\eqref{eq:app_H4comm},
and $\hat{P}\hat{S}_3\hat{Q} = \hat{P}\hat{T}\hat{R}\hat{T}\hat{R}\hat{T}\hat{R} - \tfrac13 \hat{m}\,\hat{P}\hat{T}\hat{R} - \hat{h}_2\,\hat{P}\hat{T}\hat{R}^2$, hence
$\tfrac12 \hat{P}[\hat{S}_3,T_{od}]\hat{P} = \hat{P}\hat{T}\hat{R}\hat{T}\hat{R}\hat{T}\hat{R}\hat{T}\hat{P} - \tfrac23\{\hat{m},\hat{h}_2\}$, for the first one.
Adding the two,
\begin{equation}
\hat{H}^{(4)}_{\rm eff} = \hat{P} \hat{T}\hat{R}\hat{T}\hat{R}\hat{T}\hat{R}\hat{T}\hat{P}
 - \frac12\left\{ \hat{m} , \hat{h}_2 \right\}\, .
\label{eq:app_H4final}
\end{equation}
The first term in this equation describes the virtual excursions which leave the layer and
return to it only at the end, the intermediate resolvents $R$'s containing $\hat{Q}$; 
The second term subtracts the processes which are not genuinely of fourth
order in the sense that they involve a second-order excursion out of the layer which retutns to it, followed by an independent one within the layer or vice versa. 

According to the analysis above, the effective Hamiltonian $\hat{H}_{\rm eff}$ within the layer due to virtual processes outside it, reduces to $\hat{H}^{(2)}_{\rm eff} + \hat{H}^{(4)}_{\rm eff} + O(g^6)$ where $\hat{H}^{(2)}_{\rm eff}$ is given in Eq.~\eqref{eq:app_H2} and $H^{(4)}_{\rm eff}$ in Eq.~\eqref{eq:app_H4final}. Now we specialize these expressions for the 
three-dimensional Young lattice, where a layer is indexed by the volume of each of the diagrams belonging to it. 
With $E_0 - E(N_B\pm k) = \pm2hk$ (where $E(N_B\pm k)$ is the eigenvalue of $\hat{H}_0$ on the layer $N_B\pm k$) 
one has, from Eq.~\eqref{eq:app-defR}, 
$\hat R_{a\alpha} = \pm 1/(2h)$ and $\hat R_{a \alpha}^2 = 1/(4h^2)$, with $\hat R^k_{a\alpha}=\bra{a}\hat R^k \ket{\alpha}$, with $\ket{a}$ in the layer $N_B$ and $\ket{\alpha}$ in the layer $N_{B}\pm1$, 
while $\hat R_{a\alpha} = \pm 1/(4h)$ if $\ket{\alpha}$ is in the layer layer $N_B\pm2$. 
Denoting by $\hat T_{m,n}$ 
the adjacency
matrix (with entries 0 or 1) 
between the layers $n$ and $m$ of the Young lattice 
and by $\hat{P}_n$ the projector onto layer $n$, one has
$\hat{P}_m \hat T \hat{P}_n = -g\hat T_{m,n}$; similarly, it is convenient to introduce the integer matrices
\begin{equation}
\begin{aligned}
\hat A &= \hat T_{n,n+1}\hat T_{n+1,n} , \\
\hat B &= \hat T_{n,n-1}\hat T_{n-1,n} , \\
\hat\Lambda_U &= \hat T_{n,n+1}\hat T_{n+1,n+2}\hat T_{n+2,n+1}\hat T_{n+1,n} ,
&\quad\\
\hat\Lambda_L &= \hat T_{n,n-1}\hat T_{n-1,n-2}\hat T_{n-2,n-1}\hat T_{n-1,n} ,
\end{aligned}
\label{eq:app_eq-def-ABL}
\end{equation}
which simply count the paths of the type indicated by the ordered sequence of indexes of the matrices involved in these products. 
From Eqs.~\eqref{eq:app_H2} and \eqref{eq:app_h2m}
one can write
\begin{equation}
\hat h_2 = (g^2/2h)(\hat A - \hat B)\quad \mathrm{and} \quad\hat m = (g^2/4h^2)(\hat A+\hat B).
\label{eq:app_h2maspaths}
\end{equation} 
%
Denoting by $a(D)$ and $r(D)$ the numbers of cubes which can be added to and removed from a diagram $D$, respectively, the expression of $\hat h_2$ in Eq.~\eqref{eq:app_h2maspaths} shows that $\hat H^{(2)}_\mathrm{eff}=\hat h_2$ reproduces the first term of Eq.~\eqref{eq:Heff_shell}.
Similarly, the fourth-order Hamiltonian $\hat H^{(4)}_{\mathrm{eff}}$ in Eq.~\eqref{eq:app_H4final} can be written in terms of the matrices defined in Eq.~\eqref{eq:app_eq-def-ABL}, i.e., 
\begin{equation}
    \hat{P} \hat{T}\hat{R}\hat{T}\hat{R}\hat{T}\hat{R}\hat{T}\hat{P}=\left(\frac{g^4}{16h^3}\right)\left(\hat\Lambda_U -
\hat\Lambda_L\right)\,,\qquad\left\{ \hat{m} , \hat{h}_2 \right\}=\left(\frac{g^4}{4h^3}\right)\left(\hat A^2-\hat B^2\right)\,.
\end{equation}
Therefore, the expression of the integer matrix $\hat K$ in Eq.~\eqref{eq:Heff_shell} which reproduces $H^{(4)}_{\mathrm{eff}}$ is
\begin{equation}
\hat K = \hat\Lambda_U - \hat\Lambda_L - 2\big(\hat A^2 - \hat B^2\big) .
\label{eq:app_Kdef}
\end{equation}
Equivalently, the matrix element $\hat K_{DD'}$ of $\hat K$ between the diagrams $D$ and $D'$ 
is the number of four-step paths from diagram $D$ to diagram $D'$ on the
Young lattice, counted with weight $+1$ 
for paths consisting of two additions followed by two removals, $-1$ for two removals followed by two additions, $-2$ for alternating additions and removals starting with an addition, and $+2$ for the corresponding alternating paths starting with a removal.

Two remarks are in order. First, the dependence of $H^{(4)}_\mathrm{eff}$ on the coupling constants $g$ and $h$ enters only through the prefactors, 
so that $\hat K$ and $\hat A - \hat B$ are properties of the
lattice alone, and they are unaffected by the truncation done here on the Hilber space  as long as
$N_{\max}\ge N_B+2$. 
Second, the effective Hamiltonian is not unique, as it depends on the choice of the generator. Our choice, the canonical Schrieffer--Wolff one, takes $\hat S$ block off-diagonal; any other choice differs from it by a further unitary rotation $e^{\hat W}$ acting within the shell, with anti-Hermitian $\hat W = O(g^2/h^2)$. Such a rotation leaves the spectrum unchanged and adds $[\hat W,\hat H^{(2)}_{\rm eff}]$ to the fourth-order term. Since $\hat H^{(2)}_{\rm eff}$ is diagonal, with entries $\varepsilon_D = (g^2/2h)\,[a(D)-r(D)]$, the added term has matrix elements
\begin{equation}
\bra{D}[\hat W,\hat H^{(2)}_{\rm eff}]\ket{D'} = \big(\varepsilon_{D'}-\varepsilon_D\big)\, W_{DD'} ,
\end{equation}
which vanish whenever $a(D)-r(D) = a(D')-r(D')$. The fourth-order matrix elements between diagrams with equal $a-r$ are therefore the same for every choice of the generator. These are the resonant ones, which control the tunneling between mirror diagrams discussed in Sec.~\ref{sec:SW}. The matrix elements between diagrams with different $a-r$, instead, depend on the choice of the generator and can even be removed altogether by taking $W_{DD'} = \bra{D}\hat H^{(4)}_{\rm eff}\ket{D'}/(\varepsilon_D-\varepsilon_{D'})$, which is of order $g^2/h^2$.

\section{Matrix elements of the fourth-order term}
\label{app:SW_rule}

We now evaluate the matrix element $\hat K_{DD'}$ of $\hat K$ between two diagrams $D \neq D'$ and derive the selection rule
quoted in Eq.~\eqref{eq:rule} and illustrated in Fig.~\ref{fig12}(a).

\subsection{Plane partitions as order ideals}
\label{app:subsec-ideals} 

It is convenient to identify a diagram with the set of cubes which form it, i.e., 
$D \subset \mathbb{N}^3$, where each cube is identified by a point in $\mathbb{N}^3$. For example, to the cube $x$ centered in $(x_1,x_2,x_3)$ one can assign the point $(\lfloor x_1\rfloor,\lfloor x_2\rfloor,\lfloor x_3\rfloor)$.
This set is naturally equipped with the partial order $x\le y$ between two cubes $x = (x_1,x_2,x_3)$ and $y = (y_1,y_2,y_3)$ if $x_i \le y_i$ for $i\in\{1,2,3\}$. A finite set $D$ of points in $\mathbb{N}^3$ is a plane partition 
when
it is an \emph{order ideal}~\cite{Stanley_Fomin_1999}: if $y$ belongs to $D$ 
and $x \le y$, then also $x$
belongs to $D$. 
Equivalently, every cube $x$ of the diagram has its
lower neighbour $x - e_i$ in the diagram, for $i\in\{1,2,3\}$ if $x_i>0$, where $e_i$ is the unit vector along the $i$-th direction. The following four elementary
consequences of this fact will be used further below. For short, we refer to a plane partition as a ``diagram''.
\begin{itemize}
\item[(i)] Unions ($\cup$) and intersections ($\cap$) of diagrams are diagrams.
\item[(ii)] A cube $x \notin D$ can be added to the diagram $D$ so as to obtain a new diagram only when all the cubes smaller or equal than $x$
belong to $D$. The set of cubes which can be added to the diagram $D$ are denoted by $\mathrm{Add}(D)$  and we write $x \in \mathrm{Add}(D)$; a cube $x \in D$ can be
removed when it is maximal in $D$, i.e., when there is no cube $y\in D$ such that $x\le y$. 
In practice, this means that none of its upper neighbours $x + e_i$ with $i\in\{1,2,3\}$
belongs to $D$. The set of cubes which can be removed from the diagram $D$  are denoted by 
$\mathrm{Rem}(D)$ and we write $x \in \mathrm{Rem}(D)$. The cardinalities of $\mathrm{Add}(D)$ and $\mathrm{Rem}(D)$ are denoted by $a(D) = |\mathrm{Add}(D)|$ and $r(D) = |\mathrm{Rem}(D)|$, respectively.
\item[(iii)] Two diagrams $D$ and $D'$ of equal volume $n$ with $|D\cap D'| = n-1$ can be
obtained one from the another by moving 
a single cube. In fact, one can write $D = C\cup\{x\}$ and
$D' = C\cup\{x'\}$ with $C \equiv D\cap D'$, and $U \equiv D\cup D' = C\cup\{x,x'\}$.
By property (i) above, both $C$ and $U$ are diagrams, so that $x$ is removable from $D$
and $x'$ can be added to it.
\item[(iv)] Every element of $D\setminus D'$ (i.e., which belongs to $D$ but not to $D'$) is  incomparable with any element
of $D'\setminus D$. In fact, consider two cubes $x\in D\setminus D'$ and $y\in D'\setminus D$ and assume that $x\le y$: this would imply that $x$ belongs to $D'$ because $D'$ is an ideal, which contradicts the original assumption. In
particular the cubes $x$ and $x'$ at point (iii) are incomparable.
\end{itemize}

\subsection{Second order and the terms $\hat A^2-\hat B^2$}
\label{app:diag-2nd}

\begin{figure}
\centering
	\includegraphics [width=0.35\columnwidth]{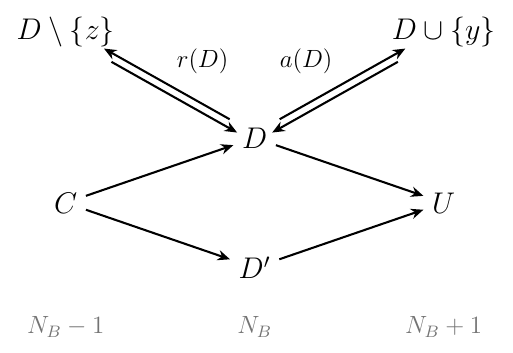}
\caption{Second-order processes within the layer of volume $N_B$. Top: the
excursions $D\to D\setminus\{z\}\to D$ and $D\to D\cup\{y\}\to D$, with $z$ and
$y$ running over the $r(D)$ removable and the $a(D)$ addable cubes, give the
diagonal element $(g^2/2h)\,[a(D)-r(D)]$. Bottom: two diagrams $D$ and $D'$
differing by the displacement of a single cube are connected only through
$U=D\cup D'$ and $C=D\cap D'$; the two paths carry opposite energy denominators
and cancel, so that the off-diagonal element vanishes.}
\label{fig:app_secondorderpaths}
\end{figure}

For $D\neq D'$, both of volume $n$, the matrix product in Eq.~\eqref{eq:app_eq-def-ABL} reads
\begin{equation}
\hat A_{DD'} = \sum_{E} (\hat T_{n,n+1})_{DE}\,(\hat T_{n+1,n})_{ED'} ,
\qquad
\hat B_{DD'} = \sum_{F} (\hat T_{n,n-1})_{DF}\,(\hat T_{n-1,n})_{FD'} ,
\end{equation}
where $E$ and $F$ run over the diagrams of volume $n+1$ and $n-1$, respectively. Since $(\hat T_{n,n+1})_{DE} = 1$ if $E$ is obtained from $D$ by adding a cube (i.e., if $D\subset E$) and $0$ otherwise, each term of the first sum equals $1$ if $E$ contains both $D$ and $D'$ and $0$ otherwise. Accordingly, $\hat A_{DD'}$ counts the diagrams of volume $n+1$ containing both $D$ and $D'$, and, in the same way, $\hat B_{DD'}$ counts the diagrams of volume $n-1$ contained in both.
Both matrix elements vanish unless $|D\cap D'| \ge n-1$,  and for a
one-cube move the only candidates are $U$ and $C$ introduced at point (iii) above, which are diagrams by (i). Accordingly, $\hat A_{DD'} = \hat B_{DD'} = 1$, which results into the cancellation responsible for the vanishing of the second-order hopping (see Eqs.~\eqref{eq:app_H2} and~\eqref{eq:app_h2maspaths}).
Considering, instead, the terms on the diagonal of $\hat A$ and $\hat B$, i.e., $\hat A_{DD}$ and $\hat B_{DD}$, respectively, one has 
$\hat A_{DD} = a(D)$ and $\hat B_{DD} = r(D)$ from the very defintions of these operators (see Eq.~\eqref{eq:app_eq-def-ABL}), 
where $a(D)$ and $r(D)$ were defined in (ii). All the possible second-order hoppings are represented schematically in Fig.~\ref{fig:app_secondorderpaths}.
It is convenient to introduce the adjacency matrix $\hat M$ of the one-cube
moves, $\hat M_{DD'} = 1$ if $|D\cap D'| = n-1$ and zero otherwise, with
$\hat M_{DD}=0$. In summary, we have shown that $\hat A$ and $\hat B$ have the
same off-diagonal part, while they differ only along the diagonal, i.e.,
\begin{equation}
\hat A = \mathrm{diag}(a) + \hat M , \qquad
\hat B = \mathrm{diag}(r) + \hat M,
\label{eq:app_ABM}
\end{equation}
where $\mathrm{diag}(a)_{D,D'} = a(D)$ if $D=D'$ and zero otherwise, with an analogous expression for $\mathrm{diag}(r)_{D,D'}$
Squaring and subtracting these two expressions, the terms quadratic in $\hat M$ cancel and one is left with 
\begin{equation}
\hat A^{2} - \hat B^{2} = \mathrm{diag}\big(a^{2}-r^{2}\big)
 + \mathrm{diag}(a-r)\,\hat M + \hat M\,\mathrm{diag}(a-r) .
\end{equation}
For $D \neq D'$ the first term does not contribute, while the other two are
read off immediately: multiplying by a diagonal matrix on the left weights the
element by its value at $D$, and on the right by its value at $D'$. Accordingly, one finds
\begin{equation}
\big(\hat A^{2}-\hat B^{2}\big)_{DD'} = \hat M_{DD'}
 \Big[ a (D) -r (D) + a(D') -r(D') \Big] .
\label{eq:app_A2B2}
\end{equation}
Equation~\eqref{eq:app_A2B2} gives the contribution of $\hat A^2-\hat B^2$ to $\hat K$ in Eq.~\eqref{eq:app_Kdef}. Because of the factor $\hat M_{DD'}$, it vanishes unless $D$ and $D'$ differ by the displacement of a single cube. It therefore does not contribute to moves of two cubes (Sec.~\ref{app:move-2-cubes}), while it enters Eq.~\eqref{eq:app_grouping} for moves of one cube (Sec.~\ref{app:move-1-cube}).

\subsection{Moves of two cubes}
\label{app:move-2-cubes}

Let us assume now that $D$ and $D'$ differ only by the position of two cubes, i.e., that $|D\cap D'| = n-2$. Using the notation  introduced at point (iii) above, we can write $D = C\cup\{x,y\}$ and
$D' = C\cup\{x',y'\}$. In this case, the term in Eq.~\eqref{eq:app_A2B2} vanishes because
$\hat M_{DD'} = 0$. 

\begin{figure}
\centering
	\includegraphics [width=0.95\columnwidth]{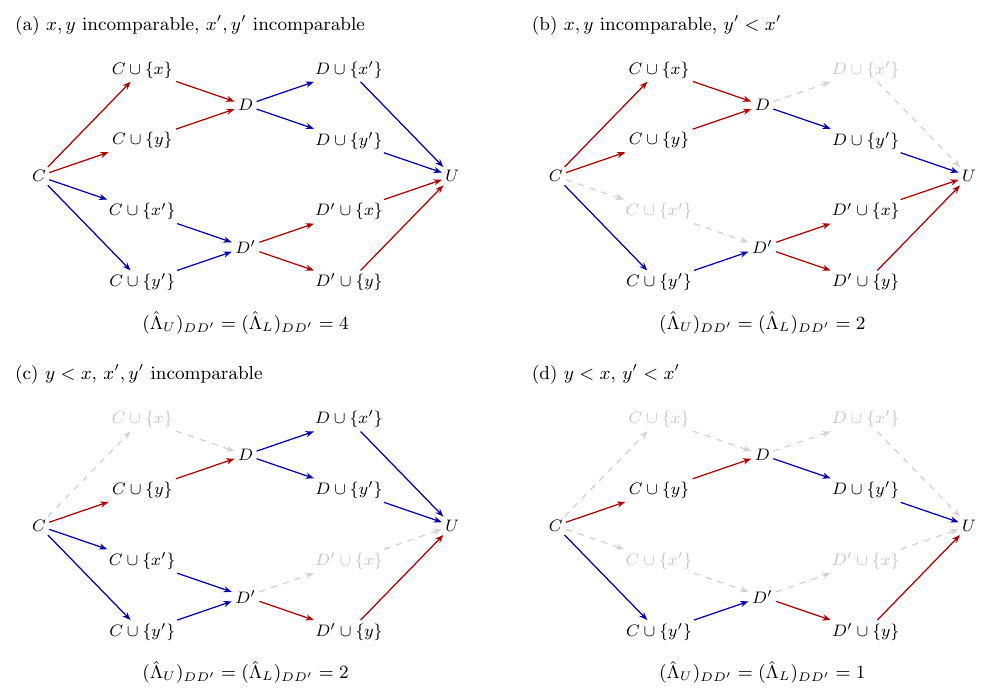}
\caption{Paths of length two on the Young lattice connecting two diagrams $D$ and $D'$ of the same volume, which differ by the positions of two cubes. In particular, the cubes $\{x,y\}$ in diagram $D= C\cup\{x,y\}$ are replaced by the cubes  $\{x',y'\}$ in diagram $D'= C\cup\{x',y'\}$, where $C$ indicates the set of cubes which are shared by the two
diagrams.
In the figure we distinguish the four possible cases concerning the relationship between $x$, $y$, $x'$ and $y'$, with reference to the partial ordering $<$ introduced in the main text of this appendix.
When two cubes are comparable, we label them so that $y<x$ or $y'<x'$. In the diagram, moving along or against an arrow corresponds to adding or removing a single cube, respectively: red arrows act on $x$ or $y$, whereas blue arrows act on $x'$ or $y'$. 
The grey dashed diagrams do not correspond to plane partitions, as occurs for 
$C\cup\{x\}$ and $D'\cup\{x\}$ when $y<x$ or $C\cup\{x'\}$ and $D\cup\{x'\}$ when $y'<x'$. 
For each case in the figure, the number of paths which connect $D$ and $D'$  (i.e., their multiplicity) with an excursion above and below the layer of $D$ and $D'$, corresponding to $D\to U\to D'$ and $D\to C\to D'$, respectively, is the same; accordingly, their contributions to $\hat K_{DD'}$ cancel.}
\label{fig:app_twocubepaths}
\end{figure}

Concerning the excursions, let us first consider $\hat\Lambda_U$ in Eq.~\eqref{eq:app_eq-def-ABL}, which counts paths that start from $D$, add two cubes, and subsequently remove two others to reach $D'$.
The diagram of volume $n+2$ reached halfway along the path contains both $D$ and $D'$ and thus it can only be $U = D\cup D'$ (see point (iii) above). For two diagrams $X\subset Y$ with $|Y| = |X|+2 = m+2$, let us introduce the quantity
\begin{equation}
c(X,Y) = \sum_Z (\hat T_{m,m+1})_{XZ}\,(\hat T_{m+1,m+2})_{ZY}
\end{equation}
which counts the number of intermediate diagrams $Z$ with 
$X\subset Z\subset Y$ and $|Z| = m+1$, i.e., the number of two-steps paths from $X$ to $Y$ on the Young lattice. Since  
$\hat T_{m+1,m} = \hat T_{m,m+1}^{\,T}$, $c(X,Y)$ also counts the two-step paths from $Y$ down to $X$. In terms of $c$, one immediately sees that the elements of $\hat\Lambda_U$ in   Eq.~\eqref{eq:app_eq-def-ABL} can be expressed as 
\begin{equation}
(\hat\Lambda_U)_{DD'} = c(D,U)\,c(D',U) .
\end{equation}
As illustrated schematically in Fig.~\ref{fig:app_twocubepaths}, the candidates for the possible intermediate diagram between $D$ and $U$ are $D\cup\{x'\}$ and $D\cup\{y'\}$. The only cube of $U$ missing from $D\cup\{x'\}$ is $y'$, so that, $U$ being a diagram, $D\cup\{x'\}$ is a diagram unless $y'$ lies below $x'$; likewise, $D\cup\{y'\}$ is a diagram unless $x'$ lies below $y'$. Since $x'$ and $y'$ cannot lie below each other, at least one between $D\cup\{x'\}$ and $D\cup\{y'\}$ is a diagram, which implies 
\begin{equation}
c(D,U) =
\begin{cases}
2 & \text{if $x'$ and $y'$ are incomparable,}\\
1 & \text{if one of them lies below the other.}
\end{cases}
\end{equation}
These two cases are realized by the path $D \to U$ in the two panels on the left and on the right, respectively, of Fig.~\ref{fig:app_twocubepaths}.
In the same way, $\hat\Lambda_L$ in Eq.~\eqref{eq:app_eq-def-ABL} counts the paths 
that start from $D$, remove two cubes, and subsequently add two others to reach $D'$.
These paths pass through a diagram of volume $n-2$ contained in both $D$ and $D'$, which can only be $C$: accordingly, one can write 
\begin{equation} 
(\hat\Lambda_L)_{DD'} = c(C,D)\,c(C,D').
\end{equation}
The candidates for the intermediate diagram between $C$ and $D'$ are $C\cup\{x'\}$ and $C\cup\{y'\}$; the only cube of $D'$ missing from $C\cup\{x'\}$ is again $y'$, so that the same condition as the one discussed above for the path $D \to U$ applies and $c(C,D') = c(D,U)$. These paths are illustrated in Fig.~\ref{fig:app_twocubepaths}, from which the last equality is apparent. 
Exchanging the roles of $D$ and $D'$, one has $c(C,D) = c(D',U)$ (see Fig.~\ref{fig:app_twocubepaths}) and the condition discussed above now involves $x$ and $y$. Accordingly, 
\begin{equation}
    (\hat\Lambda_U)_{DD'} = (\hat\Lambda_L)_{DD'},
\end{equation} 
the two excursions $D \to U \to D'$ and $D\to C \to D'$ cancel in Eq.~\eqref{eq:app_Kdef} leading to
\begin{equation}
\hat K_{DD'} = 0 \qquad\text{whenever}\qquad |D\cap D'| = n-2 .
\end{equation}
%
(We recall that the term in parentheses in Eq.~\eqref{eq:app_Kdef} does not vanish only if $|D\cap D'| \ge  n-1$.)
This is actually the same mechanism as the one operating at the second order and discussed in App.~\ref{app:diag-2nd} above.
There, the two paths from $D$ to $D'$ with a single intermediate step through $U$ in the shell above and through $C$ in the shell below, have the same multiplicity, equal to one, and opposite energy denominators $\pm 2h$, so that they cancel. Here, the excursions above and below the shell have again the same multiplicity, i.e., $c(D,U)\,c(D',U) = c(C,D)\,c(C,D')$, while their three energy denominators 
in the resolvent $\hat R$, defined in Eq.~\eqref{eq:app-defR}
are all positive above and all negative below, so that they enter $\hat K$ in Eq.~\eqref{eq:app_Kdef}, with opposite signs and cancel. The multiplicities coincide because whether one of the two displaced cubes can be added before the other depends only on their relative position, and not on the presence of the other cubes of the diagram. 

This is no longer true for a one-cube move from $D = C\cup\{x\}$ to $D' = C\cup\{x'\}$: as shown below, the excursions above the shell pass through a diagram $U\cup\{z\}$, with $z\in\mathrm{Add}(U)$, and those below it through a diagram $C\setminus\{w\}$, with $w\in\mathrm{Rem}(C)$, and whether $z$ can be added to $D$, or $w$ removed from it, before the displaced cube depends on whether $z$ lies above $x'$, or $w$ below $x$.
Since four steps cannot connect diagrams differing by more than two cubes, only
one-cube moves survive, as anticipated in the main text.

\subsection{Moves of one cube}
\label{app:move-1-cube}

Let $D = C\cup\{x\}$ and $D' = C\cup\{x'\}$. A path that starts from $D$, adds two cubes, and subsequently removes two cubes to reach $D'$ passes through a diagram $F = U\cup\{y\}$ with
$y\in\mathrm{Add}(U)$; the intermediate diagram between $D$ and $F$ is either
$U$, which is always allowed, or $D\cup\{y\}$, which is allowed only if 
$y\in\mathrm{Add}(D)\cap \mathrm{Add}(U)$. 
This means that there are in total $1+\alpha_y(D)$ paths that connect $D$ to $F$, where 
\begin{equation}
\alpha_y(D) = 
\begin{cases}
1 &\quad\mbox{if}\quad y\in\mathrm{Add}(U)\cap\mathrm{Add}(D),\\
0 &\quad\mbox{if}\quad y\in\mathrm{Add}(U)\setminus\mathrm{Add}(D)\,.
\end{cases}
\end{equation}
 By exchanging $D$ with $D'$, one concludes that the number of allowed paths connecting $F$ to $D'$ is given by $1+\alpha_y(D')$ and thus the total number $(\hat\Lambda_U)_{DD'}$ of paths connecting $D$ to $D'$ which go through the possible diagrams of types $F$ (indexed by the cube $y$ added to $U$) is given by 
\begin{equation}
(\hat\Lambda_U)_{DD'} = \sum_{y\in\mathrm{Add}(U)}
 \big[1+\alpha_y(D)\big]\big[1+\alpha_y(D')\big].
 \label{app:eq-Lambda-U-expr}
\end{equation}
The sets $\mathrm{Add}(D)$ and $\mathrm{Add}(U)$ which intervene in the expression above are
actually closely related. For example, $x'$ belongs to the former and not to the latter (since $U$ already contains $x'$),
while any
other $y\in\mathrm{Add}(D)$ with $y\neq x'$ also belongs to $\mathrm{Add}(U)$, because
$U\cup\{y\} = (D\cup\{y\})\cup U$ is a union of the two diagrams $D\cup\{y\}$ and $U$ and therefore is a
diagram. Accordingly, the number of elements $a(D)$ of $\mathrm{Add}(D)$ is given by
\begin{equation}
    a(D) = 1 + \sum_{y\in \mathrm{Add}(U)} \alpha_{y} (D),
    \label{app:eq-a-1cube}
\end{equation} 
where the sum on the r.h.s.~counts the number of cubes which belong to both $\mathrm{Add}(U)$ and  $\mathrm{Add}(D)$; the same expression holds for 
$a(D')$. Equation~\eqref{eq:app_Kdef}  can therefore be written as
\begin{equation}
\hat K_{DD'} = \Big\{(\hat\Lambda_U)_{DD'} - 2\big[a(D)+a(D')\big]\Big\}
 - \Big\{(\hat\Lambda_L)_{DD'} - 2\big[r(D)+r(D')\big]\Big\} ,
\label{eq:app_grouping}
\end{equation}
where the term in Eq.~\eqref{eq:app_A2B2} is split into
its $a$ and $r$ parts, using $\hat M_{DD'}=1$ for a one-cube move. 
The expressions within the two pairs of curly 
brackets are discussed and evaluated separately below: here we note that 
the first one involves only the excursion above the layer, while the second one only those below.

The expression within the first pair of curly bracket in Eq.~\eqref{eq:app_grouping}, can be evaluated by using expression of $a(D)$ and $a(D')$ in Eq.~\eqref{app:eq-a-1cube} and the one of $(\hat\Lambda)_{DD'}$ in Eq.~\eqref{app:eq-Lambda-U-expr}, which involve a common sum on $\mathrm{Add}(U)$, with the result
\begin{equation}
\begin{split}
&(\hat\Lambda_U)_{DD'} - 2\big[a(D)+a(D')\big]
 =\\
 &\qquad = \sum_{y\in\mathrm{Add}(U)}\Big\{[1+\alpha_y(D)][1+\alpha_y(D')]
 - 2\alpha_y(D) - 2\alpha_y(D')\Big\} - 4 \\
 &\qquad = \sum_{y\in\mathrm{Add}(U)}\Big\{[1-\alpha_y(D)][1-\alpha_y(D')]\Big\} - 4 .
\end{split}
\label{app:eq-Lambda-U-expr2}
\end{equation}
The summand in the last expression vanishes unless the cube $y$ can be added to $U$ but neither to $D$ nor to $D'$ and thus the sum counts
the elements of
\begin{equation}
Y = \big\{ y\in\mathrm{Add}(U)\ :\ y\notin\mathrm{Add}(D),\
 y\notin\mathrm{Add}(D') \big\} ;
\label{app:eq-def-Y}
\end{equation}
with this definition of $Y$, the first bracket in Eq.~\eqref{eq:app_grouping} equals $|Y| - 4$.
The only surviving
sites are those which can be added to $U$ but neither to $D$ nor to $D'$,
i.e., those which require both $x$ and $x'$ to be occupied. Such sites are
adjacent to both $x$ and $x'$, so that the amplitude is determined by the
immediate neighbourhood of the displaced cube, independently of the rest of
the diagram; this is the technical counterpart of the statement, made in the
main text, that the fourth-order amplitude is a local quantity.

\begin{figure}[t]
\centering
	\includegraphics [width=0.6\columnwidth]{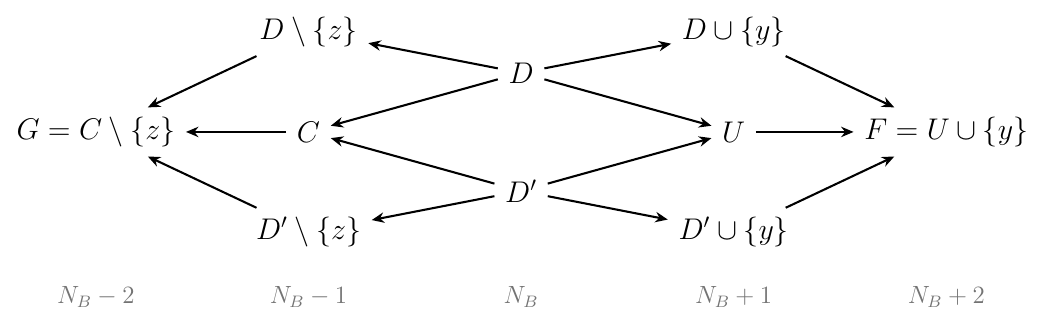}
\caption{Four-step paths connecting two diagrams $D=C\cup\{x\}$ and
$D'=C\cup\{x'\}$ of the layer of volume $N_B$, which differ by the displacement
$x\to x'$ of a single cube. A path from $D$ to $D'$ follows the arrows from $D$
to one of the turning points $F$ and $G$, and then the arrows backwards to $D'$.
Right: excursions above the layer, through $F=U\cup\{y\}$ with
$y\in\mathrm{Add}(U)$; $F$ is reached from $D$ either through $U=D\cup D'$,
which is always possible, or through $D\cup\{y\}$, which is possible only if
$y\in\mathrm{Add}(D)$, and similarly from $D'$, so that there are
$[1+\alpha_y(D)][1+\alpha_y(D')]$ such paths. Left: excursions below the layer,
through $G=C\setminus\{z\}$, reached through $C=D\cap D'$ or, if $z$ can be
removed from $D$ (from $D'$), through $D\setminus\{z\}$ ($D'\setminus\{z\}$).}
\label{fig:app_fourthorderpaths}
\end{figure}

The same considerations as above apply to the second term in Eq.~\eqref{eq:app_grouping} involving the excursion below the layer. All the possible fourth order excursions are summarized in Fig.~\ref{fig:app_fourthorderpaths}. This leads to the conclusion that 
\begin{equation}
(\hat\Lambda_L)_{DD'} - 2[r(D)+r(D')] = |Z| - 4,
\label{app:eq-expre-LambdaL-Z}
\end{equation} 
where
\begin{equation}
Z = \big\{ z\in\mathrm{Rem}(C)\ :\ z\notin\mathrm{Rem}(D),\
 z\notin\mathrm{Rem}(D') \big\}
\end{equation}
is the set of the cubes which can be removed from $C$ but neither from $D$ nor
from $D'$. Using Eqs.~\eqref{app:eq-Lambda-U-expr2}, \eqref{app:eq-def-Y}, and \eqref{app:eq-expre-LambdaL-Z} in Eq.~\eqref{eq:app_grouping} we eventually find
\begin{equation}
\hat K_{DD'} = |Y| - |Z| .
\label{eq:app_XY}
\end{equation}
It turns out that both sets $Y$ and $Z$ actually contain at most one element, which we now identify.

%
If $y\in Y$, then the set $U\cup\{y\}$ is a diagram, whereas $D\cup\{y\} = (U\cup\{y\})
\setminus\{x'\}$ is not. 
This means that removing $x'$ from $U\cup\{y\}$ leaves some
cube unsupported, i.e., $x'$ is not maximal in $U\cup\{y\}$. 
Since $x'$ is
maximal in $U$ by point (iii) in App.~\ref{app:subsec-ideals}, no element of $U$ can lie above it, and the
offending element can only be $y$ itself: hence $x'<y$.
Moreover, as $y$ can be added to $U$, 
each of its lower neighbours $x_i=y-e_i$, with $i\in\{1,2,3\}$ and $x_i>0$, 
belongs to $U$. Since $x'<y$, the
cube $x'$ lies below at least one of them, say the $j$-th one: $x'\le y-e_j$; but $x'$ is maximal
in $U$ while $y-e_j$ belongs to $U$, so that the only possibility is that $x' = y-e_j$; similarly, exchanging $D$ and $D'$, one concludes that
$x = y-e_i$ for some $i\neq j$. The set $Y$ is thus empty unless the two positions
of $x$ and $x'$ satisfy
\begin{equation}
x-x' = e_i-e_j , \quad\mbox{with}\quad i\neq j,
\label{eq:app_diagonal}
\end{equation}
i.e., the two cubes $x$ and $x'$ share only one edge, see Fig.~\ref{fig12}(a). 
In this case, the only possible element of $Y$ is the cube $y^*$ which has both $x$
and $x'$ among its lower neighbours, and $Y=\{y^*\}$ precisely when $y^*$ can be
added to $U$.

The dual argument applies to $Z$. An element $z\in Z$ is maximal in $C$ but
neither in $D$ nor in $D'$, so that $z<x$ and $z<x'$. Since $z<x$, some upper
neighbour of $z$ satisfies $z+e_i\le x$; were the inequality strict, $z+e_i$
would belong to $C$ and contradict the maximality of $z$ in $C$, so that
$x = z+e_i$ and likewise $x' = z+e_j$. The two positions again satisfy
Eq.~\eqref{eq:app_diagonal}, and the only possible element of $Z$ is the
position $z^*$ which has both $x$ and $x'$ among its upper neighbours, $Z=\{z^*\}$
precisely when $z^*$ can be removed from $C$.

Equation~\eqref{eq:app_diagonal} is the selection rule: the initial and
final position of the center of the displaced cube are located at the two opposite corners of a unit square parallel to one of the three lattice planes, while the cubes $z^*$ and $y^*$ are located at the remaining two corners, the inner and the outer corner of the main text. 
Accordongly, Eq.~\eqref{eq:app_XY} can be cast in the form
\begin{equation}
\hat K_{DD'} = \mathbb{1}\big[\, y^* \in \mathrm{Add}(U) \,\big]
 - \mathbb{1}\big[\, z^* \in \mathrm{Rem}(C) \,\big] ,
\label{eq:app_rulefinal}
\end{equation}
where $\mathbb{1}[\,\cdot\,]$ equals 1 if the statement holds and 0 otherwise, and
both brackets vanish unless $y^*$ and $z^*$ satisfy the selection rule above.

\begin{figure}[t]
\centering
	\includegraphics [width=0.8\columnwidth]{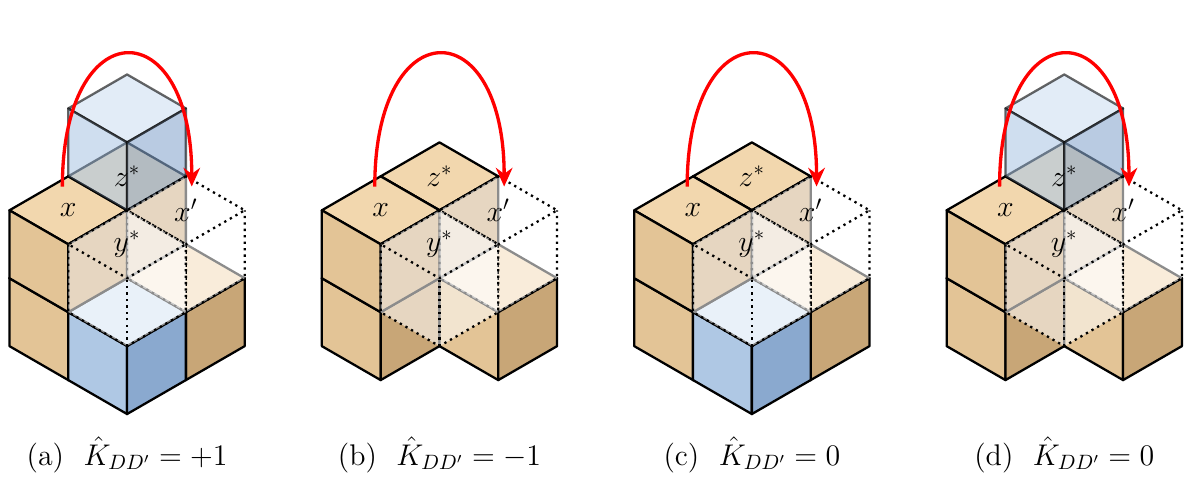}
\caption{The four possible neighbourhoods of a single-cube move $x\to x'$ at fourth order. The two positions share one edge, and $z^*$ and $y^*$ are the inner and outer corners of the square they span. The red arrow shows the displacement, and dotted outlines mark empty sites. The amplitude depends only on the two blue sites along the direction $e_k$ orthogonal to the square. One is below the outer corner, $y^*-e_k$. The other is on top of the inner corner, $z^*+e_k$, and is drawn translucent so that $z^*$ stays visible.
(a)~Both sites occupied: $y^*\in\mathrm{Add}(U)$ and $z^*\notin\mathrm{Rem}(C)$, so $\hat K_{DD'}=+1$.
(b)~Both empty: $y^*\notin\mathrm{Add}(U)$ and $z^*\in\mathrm{Rem}(C)$, so $\hat K_{DD'}=-1$.
(c)~Only $y^*-e_k$ occupied: both indicators in Eq.~\eqref{eq:app_rulefinal} equal 1, so $\hat K_{DD'}=0$.
(d)~Only $z^*+e_k$ occupied: both indicators vanish, so $\hat K_{DD'}=0$.}
\label{fig:app_selectionrules}
\end{figure}

Equation~\eqref{eq:app_rulefinal} involves only the immediate neighbourhood of
the square formed by $x$, $x'$, $y^*$, and $z^*$. Indeed, the lower neighbours of $y^*$ along the two spatial directions of the
square 
are $x$ and $x'$, which belong to $U$ by construction, so that the first
bracket needs only to test along the remaining, third spatial direction; 
similarly, the upper neighbours of $z^*$ along
the two spatial directions of the square are $x$ and $x'$, which do not belong to $C$, so that the
second bracket needs only to test along the third spatial direction. 
Denoting by $k$ the direction orthogonal
to the square, Eq.~\eqref{eq:app_rulefinal} can therefore be conveniently written as
\begin{equation}
\hat K_{DD'} = \mathbb{1}\big[\, y^*_k = 0 \ \text{or}\ y^* - e_k \in C \,\big]
 - \mathbb{1}\big[\, z^* + e_k \notin C \,\big].
\end{equation}
Figure~\ref{fig12}(a) depicts a particular case in which the amplitude is $+1$, since the
site below the outer corner is occupied while a cube sits on top of the inner
corner. Instead, the amplitude is  $-1$ if both sites are occupied, and the cube in the inner corner $z^*$ does not support any other cube. In any other case it is $0$. All these cases are illustrated in Fig.~\ref{fig:app_selectionrules}.  
%

%
For a square lying in
the horizontal plane this condition can be written in terms of the heights $a_{ij}$ of
the plane partition: if the cube moves from the top of the column $(i{+}1,j)$
to the top of the column $(i,j{+}1)$, both at the height level $l$ (due to the constraint that $x$ and $x'$ share an edge), i.e., $a_{i+1,j}=l+1$ in $D$ and $a_{i,j+1}=l+1$ 
in $D'$, then
\begin{equation}
\hat K_{DD'} = \mathbb{1}\big[\,a_{i+1,j+1} =\ell\,\big] - \mathbb{1}\big[\,a_{i,j}=\ell+1\,\big];
\label{eq:app_heights}
\end{equation}
the other two orientations
are obtained by permuting the axes.

We have checked Eq.~\eqref{eq:app_rulefinal} numerically by generating all the
plane partitions of a given volume and enumerating explicitly, for each of
them, the four-step paths of the Young lattice with the weights listed below
Eq.~\eqref{eq:app_Kdef}, comparing the result with the rule for every pair of
diagrams related by the displacement of one cube, and with zero for all the
remaining pairs. No exception was found for any volume up to $N_B = 29$, the
largest one involving $3{,}759{,}612$ diagrams.

\clearpage
\twocolumngrid
\bibliography{biblio}
\bibliographystyle{apsrev4-2}

\end{document}